\documentclass[11pt]{amsart}

\usepackage{graphicx}
\usepackage{subcaption} 
\usepackage{amssymb,amsmath,amsthm}
\usepackage{placeins} 
\usepackage{booktabs} 
\usepackage{makecell} 
\usepackage[table]{xcolor} 
\usepackage{hyperref} 
\hypersetup{
  pdftitle={Information Matching for Optimal Experiment Design of Pre-Therapeutic Scans},
  pdfauthor={Jackson Pond, Christian N. K. Anderson, Tahir Yusufaly, Mark K. Transtrum}
}
\graphicspath{ {./figures/} }

\begin{document}

\title[Information Matching for Pre-Therapeutic Scans]{Information Matching for Optimal Experiment Design of Pre-Therapeutic Scans}
\author[J. Pond]{Jackson Pond$^{1,2}$}
\author[C. N. K. Anderson]{Christian N.K. Anderson$^{1,3}$}
\author[T. Yusufaly]{Tahir Yusufaly$^{4}$}
\author[M. K. Transtrum]{Mark K. Transtrum$^{1,3}$}
\thanks{$^{1}$Cross-Stream Bioanalytics. $^{2}$Brigham Young University (current affiliation of J. Pond; work performed while at Cross-Stream Bioanalytics). $^{3}$Cross-Stream Consulting. $^{4}$Johns Hopkins University.}

\begin{abstract}
Patient-specific dosimetry for radiopharmaceutical therapy fits a model to burdensome pre-therapeutic scans and serum draws, but whether those data constrain the predicted doses is rarely checked.
Standard optimal experiment design minimizes parameter uncertainty, yet in sloppy biological models most parameter directions barely affect clinical predictions.
Information matching instead selects measurements, and their required precisions, whose Fisher information just meets what a target prediction precision demands.
Using a re-implementation of Kletting et al.'s $^{111}$In/$^{90}$Y-DOTATATE model and eleven published datasets from eight patients, we design for a nominal 10\% uncertainty in kidney, red marrow, and tumor time-integrated activities.
Even with every measurement at its best realistic precision, the published clinical protocol cannot reach this target, although it fits every patient's data well; information matching traces the gap to tumor perfusion and, with metastases, to metastatic volume.
Near-continuous sampling closes the gap for patients without metastases, but no schedule we tested constrains dose to unimaged metastases.
Budget-matched A- and E-optimal designs, by contrast, leave dose uncertainties 7--9 times the target.
At each patient's fitted parameters, information-matching designs exceeded the target or slipped modestly to 12--13\%, so designing for about 8\% would have sufficed.
One patient shows what genuine failure looks like: with almost no information about unimaged metastases, the fit drifted to zero metastatic volume, where metastatic dose became practically unidentifiable.
Information matching thus supports a practical cycle of design, measurement, fitting, and uncertainty propagation, and shows before scanning whether a protocol can support treatment planning.
\end{abstract}

\maketitle

\section{Introduction}
\label{sec:intro}
Radiopharmaceutical therapy (RPT) is a promising emerging cancer treatment paradigm for systemic disseminated disease, including neuroendocrine tumors, metastatic castration-resistant prostate cancer, and meningioma \cite{capala2021dosimetry, strosberg2017netter1, sartor2021vision},
built around the theranostic principle of ``see what you treat and treat what you see'' \cite{kelkar2011bioconjugate}.
Patients can be imaged with a diagnostic imaging radiotracer to confirm receptor expression in the target tissues and assess biodistribution.
Subsequently, the same ligand, or a chemically similar surrogate, can be paired with a therapeutic radionuclide for personalized dosimetry and treatment planning.
Concretely, a pre-specified radiopharmacokinetic (RPK) model can be fit to the patient-specific data collected from the diagnostic scans and/or serum draws.
Prospective simulations of this patient-specific model for different treatment regimens can then be used to identify the combination of administered activity, peptide mass, timing, and number of cycles that maximizes dose to the tumor while keeping dose to the normal organs within toxicity constraints \cite{kletting2016optimized}.
Dosimetry-driven treatment planning in RPT serves as a classic example of the more general paradigm of biomedical digital twins: patient-specific computational models constructed and calibrated using a patient's baseline input (physiological measurements, tumor burden, and diagnostic imaging), with numerical experiments on the digital twin used to simulate treatment outcomes and prospectively optimize treatment \cite{brosch-lenz2023theranostic, abdollahi2024theranostic, yusufaly2025computational, strigari2025computational}.

However, while the digital twin paradigm promises significant potential for RPT, and personalized medicine more generally, parameterization and calibration of these models poses significant challenges in relation to verification, validation, and uncertainty quantification of the underlying models \cite{zaid2025vvuq}.
Additionally, collection of the required diagnostic measurements can be expensive, time-consuming, and inconvenient for the patient, with scans scheduled hours or days after the initial administration, requiring the patient to return to the clinic several times over the course of a few days.
Both clinicians and patients are therefore strongly motivated to ensure that any measurements required for robust and reliable decision making are collected as efficiently as possible.

Together, these challenges pose an optimal experimental design (OED) problem: what is the smallest set of measurements that provides the data necessary to fit a predictive model able to make accurate predictions?
The standard approach to OED in many settings is to use the so-called alphabet optimality criteria, also called Fisher information matrix (FIM)-based criteria.
Common criteria include A-optimality (average-based) \cite{jacroux1989aoptimality, butler2008approximate, jones2021aoptimal}, D-optimality (determinant-based) \cite{anderendon1997design, balsacanto2008computing, jones2021aoptimal}, and E-optimality (eigenvalue-based) \cite{chow1997eoptimality, balsacanto2008computing, morgan2011eoptimality}.
Such FIM-based optimization criteria exploit the fact that the FIM's inverse provides a lower bound on parameter covariance, called the Cramér--Rao bound \cite{cramer1999mathematical, vandenbos2007parameter}, and thus aim to choose experiments that minimize uncertainty in the fit \textit{parameters} \cite{casey2007optimal, transtrum2012optimal, balsacanto2008computing}.

However, biological models, such as RPK models for RPT dosimetry, often exhibit sloppiness \cite{transtrum2011geometry, transtrum2015perspective}, with FIM eigenvalues distributed roughly uniformly on a log scale over many orders of magnitude.
As a result, when FIM-based optimization criteria aim to minimize parameter uncertainty in such models, they often select experiments that maximize uncertainty reduction in the \textit{sloppiest} parameter directions, which have the smallest effect on the model's actual predictions for therapeutic dose or outcomes, the actual clinical quantities of interest (QoIs).
Constraining every parameter is not necessary to constrain these QoIs: sloppy models may have practically unidentifiable parameter directions yet still make precise predictions \cite{transtrum2011geometry, transtrum2015perspective, brouwer2018underlying, quinn2022information}.
Furthermore, since the FIM evaluated at any parameter set is a local, linearized quantity, FIM-based protocols may select experiments that are not optimally informative at the fit parameters of the individual patient.

Here, we instead consider information matching, an approach to OED that directly targets prediction uncertainty for any QoIs rather than parameter uncertainty.
Because QoI predictions are highly sensitive to a relatively low-dimensional subset of parameter directions and less sensitive to others, we aim to select experiments that give us just enough information in the \textit{needed} parameter directions \cite{kurniawan2026information}.
For instance, if the QoI predictions are only weakly sensitive to a given parameter direction, then our experimental data need only barely constrain that parameter direction.
This approach is cheaper experimentally, as it allows unneeded parameter directions to remain unconstrained, thus reducing the required number of measurements.

The crucial insight behind information matching is that the FIM, which can be computed before any patient data are collected, also specifies how much uncertainty can be tolerated in each parameter direction while still achieving a target precision in predictions.
Thus we may first compute the FIM for QoI predictions at representative parameters, and then collect experimental data that align the data FIM with that of the QoI predictions.
This way, we ensure that the training data constrain each parameter direction at least as much as required by the QoI FIM.
The required constraints may be very stiff in some parameter directions and remain very sloppy in others.

In this work, we apply information matching to the problem of OED for patient-specific RPK model calibration and dose regimen optimization using pre-therapeutic data.
We validate it via retrospective analysis of eleven published datasets from eight patients reported by Kletting et al.~\cite{kletting2016optimized}.
After re-implementing Kletting et al.'s model, we show that information matching identifies sparse subsets of measurements that constrain QoI predictions to target precision, and also reveals when no feasible protocol can: at realistic measurement precision, the original Kletting schedule cannot constrain dose predictions to within 10\%, and for patients with metastatic disease no denser schedule can either.
Finally, we show that standard FIM-based optimality criteria spend experimental precision on reducing uncertainty in the parameters rather than in the QoI predictions.

\section{Methods}
\label{sec:methods}
\subsection{Experiment description}
\label{sec:experiment-description}
The clinical setup reported in Kletting et al.~\cite{kletting2016optimized} includes $N = 11$ published datasets, labeled N1--N7 and N9--N12 (Table~\ref{tab:patient_groups}), across eight patients with meningioma and neuroendocrine tumors (NET) that overexpressed somatostatin receptor subtype 2 (sst2) and who were treated with RPT using the sst2-binding peptide DOTATATE.
Patient 1 contributed three datasets (N1--N3), patient 2 contributed two (N4 and N5), and each remaining patient contributed one.
Kletting et al. collected a twelfth dataset (N8) but did not publish its data, so it is not included in our analysis.
Of the 11 datasets, three correspond to patients with two tumors and metastasis, one corresponds to a patient with two tumors, metastasis, and no spleen, four correspond to patients with just two tumors and no metastasis, and three correspond to patients with just one tumor and no metastasis.

Patients were administered a small dose of the diagnostic radiotracer $^{111}$In-DOTATATE (a surrogate for $^{90}$Y-DOTATATE: the same peptide, with a similar physical half-life), with serum draws and body scans at fixed intervals post-administration.
Each diagnostic dataset consists of 9 serum draws and 5 planar gamma images.
The serum draws were collected 5 min, 15 min, 30 min, 1 h, 2 h, 4 h, 1 day, 2 days, and 3 days after infusion, and planar gamma images were collected at the last five of these time points: 2 h, 4 h, 1 day, 2 days, and 3 days.
From each image, the activities in the liver, kidneys, spleen, tumor 1, tumor 2 (if present), and total body were recorded; for the kidney activity quantification, a single kidney was imaged and scaled to account for both kidneys prior to reporting.

The resulting pre-therapeutic data for each patient included up to 39 data points (9 serum draws plus 5 images $\times$ 6 regions), which were used to fit the parameters of a patient-specific RPK model, which was then used to predict the biodistribution of the paired therapeutic agent $^{90}$Y-DOTATATE.
Up to 13 parameters were fit per patient (Table~\ref{tab:parameters}).
Simulations on the patient-specific model were then used to optimize the amount of \textit{cold}, or unlabeled, peptide to administer alongside \textit{hot}, or radiolabeled, peptide, so as to maximize dose to the cancer while keeping kidney and red marrow exposure below safe thresholds.

Due to physiological differences, however, not all parameters were fit for all patients.
In particular, the two patients with no visible second tumor had no tumor 2 measurements, so no tumor 2 parameters were fit.
Likewise, patients with meningioma were considered to be metastasis-free, so metastasized cancer volume was not fit for these patients.
These distinctions motivated us to split the datasets into four groups, to observe how the required information differed.

\begin{table}[htbp]
\centering
\caption{Patient dataset groupings from Kletting et al. Datasets N1--N3 come from one patient and N4--N5 from another; every other dataset is from a distinct patient.}
\label{tab:patient_groups}
\begin{tabular}{c l c c c c}
\toprule
Group & Datasets & Tumor 1 & Tumor 2 & Metastasis & Organs \\
\midrule
1 & N10, N11, N12   & \checkmark & \checkmark & \checkmark &            \\
2 & N1, N2, N3, N6  & \checkmark & \checkmark &            &            \\
3 & N4, N5, N7      & \checkmark &            &            &            \\
4 & N9              & \checkmark & \checkmark & \checkmark & No spleen  \\
\bottomrule
\end{tabular}
\end{table}

\begin{table}[htbp]
\centering
\caption{Fit parameters of the model and the groups in which each is fit. Parameters of compartments a group lacks are removed from that group's model (Section~\ref{sec:model-implementation}).}
\label{tab:parameters}
\small
\begin{tabular}{l l c c c c}
\toprule
Symbol & Description & \multicolumn{4}{c}{Group} \\
\cmidrule(lr){3-6}
 & & 1 & 2 & 3 & 4 \\
\midrule
$R_{\mathrm{K}}$ & Kidney receptor density & \checkmark & \checkmark & \checkmark & \checkmark \\
$R_{\mathrm{S}}$ & Spleen receptor density & \checkmark & \checkmark & \checkmark &  \\
$R_{\mathrm{L}}$ & Liver receptor density & \checkmark & \checkmark & \checkmark & \checkmark \\
$R_{\mathrm{TU1}}$ & Tumor 1 receptor density & \checkmark & \checkmark & \checkmark & \checkmark \\
$R_{\mathrm{TU2}}$ & Tumor 2 receptor density & \checkmark & \checkmark &  & \checkmark \\
$R_{\mathrm{REST}}$ & Rest-of-body receptor density & \checkmark & \checkmark & \checkmark & \checkmark \\
$\lambda_{\mathrm{TU1}}$ & Tumor 1 release rate & \checkmark & \checkmark & \checkmark & \checkmark \\
$\lambda_{\mathrm{TU2}}$ & Tumor 2 release rate & \checkmark & \checkmark &  & \checkmark \\
$\lambda_{\mathrm{NT}}$ & Normal tissue release rate & \checkmark & \checkmark & \checkmark & \checkmark \\
$k_{\mathrm{PR}}$ & Serum-protein binding rate & \checkmark & \checkmark & \checkmark & \checkmark \\
$f_{\mathrm{TU1}}$ & Tumor 1 blood perfusion & \checkmark & \checkmark & \checkmark & \checkmark \\
$f_{\mathrm{TU2}}$ & Tumor 2 blood perfusion & \checkmark & \checkmark &  & \checkmark \\
$V_{\mathrm{TURE,total}}$ & Metastasized cancer (tumor rest) volume & \checkmark &  &  & \checkmark \\
\midrule
 & Number fit & 13 & 12 & 9 & 12 \\
\bottomrule
\end{tabular}
\end{table}

\subsection{Model implementation}
\label{sec:model-implementation}
The original model of Kletting et al. was constructed in Systems Biology Markup Language (SBML) and implemented in MATLAB; because neither was publicly available, we re-implemented it by hand in Python from the description in their supplement.
The model is a compartmental model, including several sub-compartments within each organ.

The liver, spleen, tumors, red marrow, gastrointestinal tract, muscle, prostate or uterus, adrenals, and rest of body are each split into vascular, interstitial, bound, and cell-internalized compartments.
The kidney, uniquely, has the same structure plus an intra compartment.
Adipose, bone, skin, lung, and heart tissue are split into vascular and interstitial compartments (no binding), and brain tissue is modeled by only a vascular compartment.

Ligands ``flow'' from the venous compartment to the lungs, then to the arterial compartment, then to each of the organs' vascular compartments.
Within each organ, ligands flow from vascular to interstitial to bound to cell-internalized.
Each of those flows is reversible except the flow from bound to cell-internalized.
Uniquely, the liver vascular compartment is connected to the vascular compartments of two other organs, the gastrointestinal tract and spleen.
The reverse flow from kidney interstitial to kidney vascular is intermediated by kidney intra.
There are irreversible flows out of the system from each cell-internalized compartment ($\lambda_{\text{release}}$) and from kidney interstitial.

Additionally, there is a serum-protein compartment to capture ligand binding to serum proteins.

To capture both hot and cold ligands, there is a mirror system of compartments capturing the flow of cold ligands.
An irreversible flow representing decay connects each hot compartment to the corresponding cold compartment.

In addition, our re-implementation includes choices on several modeling details not directly reported by Kletting et al.
For instance, the observation functions that connect the model's internal states to what is observed by serum draws and organ scans were not specified.
Thus, for the observation function, we simply summed all hot compartments within each scanned organ.
Because Kletting et al. imaged only one kidney and scaled its activity to both kidneys according to the ratio of the scanned kidney volume to the total kidney volume, we compare the reported kidney activities with the summed hot activity of the whole-kidney compartments.
For the serum draw concentration observation, we summed the hot venous and serum-protein compartments and divided by the venous compartment volume, computed from population values (Sec.~\ref{sec:supp-model}).
Likewise, the initial conditions used in the computational model were not specified.
However, Kletting et al. reported that the infusion took an average of 51 minutes, so we model a constant flow of dose into the venous compartments (hot and cold) over the first 51 minutes, amounting to the full dose.

In total, the model tracks 128 states, with the 13 fit parameters listed in Table~\ref{tab:parameters}.
In addition to these fit parameters, the model takes as input the following measured patient-specific quantities: sex, cancer type, glomerular filtration rate (GFR), volumes of tumor 1, tumor 2, liver, spleen, and kidneys, doses of hot and cold ligand, body weight, body surface area (BSA), and hematocrit, as well as the decay rate of the radionuclide.
Kletting et al. measured all of these quantities, but did not publish body weight or hematocrit, so for these two we used population-typical values (Sec.~\ref{sec:supp-model}).

For group 2 (no metastasized cancer) datasets, we set the volume of metastasized cancer to zero; for group 3 (no metastasized cancer and no second tumor) datasets we also set the parameters associated with tumor 2 (its fit parameters and volume) to zero, effectively cutting tumor 2 from the system; for the group 4 (no spleen) dataset, we set spleen volume to zero.

The predictions of our re-implementation mostly match the predictions of Kletting et al. for the same parameter values (Sec.~\ref{sec:supp-kletting-params}).
The two largest discrepancies are for the kidney and serum observations.
Our kidney predictions are consistently about a factor of 2 smaller than those of Kletting et al.
Our serum predictions match more closely, but their differences from Kletting et al.'s predictions have heavier tails than those of the other observations.
As noted previously, the kidney and serum observation functions are the least straightforward of the measured quantities, and we believe these discrepancies stem from differences in the observation functions rather than in the underlying dynamics.

These discrepancies notwithstanding, our implementation achieves a good fit to the data (Sec.~\ref{sec:supp-our-fits}), at a level that is sufficient for OED.

To this end, the model is used in two different ways.
First, it is used to predict diagnostic measurements, starting from a small diagnostic dose of $^{111}$In, at time points corresponding to serum draws and organ scans, and is fit to the data reported by Kletting et al.
Second, the model is used to predict the clinical QoIs, namely time-integrated activities (TIAs) for the therapeutic administration of $^{90}$Y, at times late enough to approximate total organ radiation exposure.
We compute the prediction query FIM (defined in Section~\ref{sec:info-matching}) using these predictions.

\subsection{FIM-based optimality criteria and their limitations}
Traditional optimal experiment design methods typically select experiments to optimize one of a family of FIM-based criteria, each of which is a scalar function of the FIM.
We consider A-, D-, and E-optimality.
Each is a function of the data FIM $\mathcal I = \sum_m w_m \mathbf a_m \mathbf a_m^T$, where $\mathbf a_m$ is the gradient of experiment $m$'s prediction with respect to the parameters and $w_m$ is its precision (Section~\ref{sec:info-matching}); we write $\lambda_i$ and $\mathbf v_i$ for the eigenvalues and eigenvectors of $\mathcal I$.
We first show that each steers experiment selection towards informing parameter directions that correspond to small eigenvalues.

\textbf{E-optimality} selects experiments to maximize $\lambda_{\min}(\mathcal I)$.
It depends only on the single smallest eigenvalue.

\textbf{A-optimality} selects experiments to minimize $\operatorname{tr}\mathcal I^{-1} = \sum_i 1/\lambda_i$.
This sum is dominated by the smallest eigenvalues, and its gradient with respect to one experiment's weight is $-\sum_i (\mathbf v_i^T\mathbf a_m)^2/\lambda_i^2$, so it weights by $1/\lambda^2$.

\textbf{D-optimality} maximizes $\log\det\mathcal I = \sum_i \log\lambda_i$.
It is not dominated by small eigenvalues the way A-optimality is, because every eigenvalue counts equally on a log scale.
Its gradient is $\mathbf a_m^T\mathcal I^{-1}\mathbf a_m = \sum_i (\mathbf v_i^T\mathbf a_m)^2/\lambda_i$.
Since doubling a small eigenvalue is worth as much as doubling a huge one, and small eigenvalues are cheaper to double, the experiments selected by D-optimality are also steered towards small-eigenvalue directions.

Each of these criteria reduces parameter uncertainty without prioritizing any direction.
Most small-eigenvalue directions barely affect the QoIs that are the real objects of prediction, but alphabet criteria weight every direction by $1/\lambda$ or $1/\lambda^2$ regardless of what the QoIs require for precise prediction.
Information matching, discussed in the following section, instead selects experiments to inform each parameter direction only where required to make precise QoI predictions.

Another key shortcoming of alphabet optimality criteria is their fragility under reparameterization.
A- and E-optimal designs both change under reparameterization, e.g.\ log versus linear parameters, a change of units, or rewriting in terms of parameter combinations.
D-optimal designs are invariant under linear reparameterizations.
Since the FIM is a local, linearized quantity, this is an important weakness.
One advantage of the FIM for OED is that it can be calculated without labels, but in order to do so, a practitioner must choose a parameter set that estimates the best-fit parameters.
Because a fit will wander away from the representative parameters used for the OED step, the local FIM-based decisions from OED may not hold at the new fit parameters.

From a clinical standpoint, these limitations mean that standard OED criteria may design scanning protocols that are both wasteful and misaligned with the actual dosimetry goal.
In our own comparison for patients without metastases (Sec.~\ref{sec:results-alphabet}), A- and E-optimal protocols using the same number of measurements and the same total precision as information matching left the predicted kidney, red marrow, and tumor doses with uncertainties roughly 7--9 times the target, because their precision was spent on parameter directions those doses barely depend on.
Moreover, because the ``optimal'' protocol can change simply because the modeler chose to fit a parameter on a logarithmic rather than a linear scale (a modeling convention unrelated to the underlying biology), different implementations of the same OED criterion could recommend different imaging schedules for the same patient.
These shortcomings motivate an approach that optimizes directly for the clinical predictions of interest rather than for parameter precision.

\subsection{Information Matching Approach}
\label{sec:info-matching}
The information matching approach and its justification are discussed in more detail in Ref.~\cite{kurniawan2026information}; we summarize them here.
Throughout, an \textit{experiment} is one scalar measurement at one time: a single serum draw, or the activity of a single organ in a single scan.
We use a model parameterized by $\theta$ to make two kinds of predictions: predictions of experiments, with $\mathbf{f}$, and predictions of QoIs, with $\mathbf{g}$.
Given $M$ candidate experiments with inputs $\mathbf{x}_m$ (measurement type and time) and measured values $y_m$, $m = 1, \dots, M$, we first fit $\theta$ to the measured values using $f(\theta; \mathbf{x}_m)$, and then use $\theta$ to make QoI predictions via $\mathbf{g}(\theta)$.

Each candidate experiment $m$ has a \textit{data query FIM}
\begin{equation}
\mathcal{I}_m(\theta) = J^T_{f}(\theta;\mathbf{x}_m)\, J_{f}(\theta;\mathbf{x}_m),
\end{equation}
where $J_{f}(\theta; \mathbf{x}_m)$ is the Jacobian (here a row vector) of the prediction of experiment $m$ with respect to the parameters $\theta$.
$\mathcal{I}_m$ is the information that experiment $m$ carries about $\theta$ when measured with unit variance; it has rank one, because a scalar measurement informs only one parameter direction.
Assuming weighted least-squares regression, where the weight $w_m = 1/\sigma_m^2$ is the inverse variance (precision) of measurement $m$, a set of experiments has the data FIM
\begin{equation}
\mathcal{I}(\theta) = \sum_{m=1}^M w_m\, \mathcal{I}_m(\theta).
\end{equation}

Let the target precision of the QoI predictions $\mathbf{g}(\theta)$ be given by a covariance matrix $\Sigma$.
The \textit{prediction query FIM} is
\begin{equation}
\mathcal{J}(\theta) = J^T_{\mathbf{g}}(\theta)\,\Sigma^{-1} J_{\mathbf{g}}(\theta),
\end{equation}
where $J_{\mathbf{g}}(\theta)$ is the Jacobian of the QoI predictions with respect to $\theta$.
$\mathcal{J}$ is the minimum information about $\theta$ that the data must supply for the QoI predictions to reach the target precision $\Sigma$.

Then, in order to guarantee that the information in the training data is sufficient to achieve the target precision in the QoI prediction, we select the minimal set of training data that achieves this minimal information bound, formulated here as a convex optimization problem for the weight vector $\mathbf{w} = \begin{bmatrix} w_1 & w_2 & \dots & w_M \end{bmatrix}^T$:

\begin{equation}\label{eq:info-match}
\begin{aligned}
\text{minimize}\quad & \|\mathbf{w}\|_1 \\
\text{subject to}\quad & w_m \geq 0, \\
&\mathcal{I} = \sum_{m=1}^M w_m \mathcal{I}_m \succeq \mathcal{J}.
\end{aligned}
\end{equation}
 
Here $A \succeq B$ means that $A - B$ is positive semidefinite, i.e.\ $\mathbf{v}^T A \mathbf{v} \geq \mathbf{v}^T B \mathbf{v}$ for every direction $\mathbf{v}$.
The constraint in \eqref{eq:info-match} therefore ensures that the data constrain each parameter direction by at least as much as required to achieve target precision for QoI predictions.
The objective $\|\mathbf{w}\|_1 = \sum_m w_m$, which we call the \textit{precision budget}, is the total precision the design demands; minimizing it enforces experimental sparsity, which is conjectured to be practical for many problems.

In clinical terms, each candidate experiment in this optimization corresponds to a specific element of the pre-therapeutic protocol: a blood draw at a particular time, or the activity of a particular organ read from a scan at a particular time.
The weight assigned to each selected experiment specifies how precisely that measurement must be made.
Minimizing the total precision budget therefore seeks the protocol that demands the least total measurement precision, and in practice tends to be sparse, while still achieving the target precision in the dose predictions that inform treatment planning.
The output of the optimization is, in effect, a proposed clinical protocol: which organs to image, when to draw blood, and how precisely each measurement needs to be made.

A major advantage of information matching over other FIM-based methods is that its optimality depends on the inequality $\mathcal{I} \succeq \mathcal{J}$, which is congruent under reparameterization, meaning that the inequality holds under any smooth reparameterization of the model, as both sides transform by the same Jacobian.
Therefore the inequality holds in parameterizations that are essentially linear for large regimes around the linearized point.

\subsection{Validation with Clinical Data}
\label{sec:validation}
Kletting et al. collected 34--39 data points for each patient.
We select as our QoIs the TIAs for the kidney, red marrow, tumor 1, tumor 2, and metastasized cancer time curves, which serve as the necessary patient-specific input to absorbed dose calculations via the MIRD formalism \cite{bolch2009mird21, siegel1999mird16}.
Our ultimate goal is to fit a model in order to predict these quantities of interest with $<10\%$ uncertainty.
Our intermediate goal is to strategically select a subset of the 34--39 measurements and associated uncertainties that provides the minimally required information to constrain prediction uncertainty to within the acceptable threshold.
We do so by constructing the convex optimization problem given by \eqref{eq:info-match}.

To construct the information matching optimization problem, we compute data query FIMs and the prediction query FIM.
We used generic representative parameters to perform the information matching OED step for each distinct group.
Representative parameters were set to rounded population-typical values of the per-patient fits reported by Kletting et al.\ in their Supplemental Data~\cite{kletting2016optimized}.
Tumor perfusion was set midway between the literature value \cite{guyennon2010perfusion, kimura2006perfusion} and the 10-fold-reduced value also considered by Kletting et al.
We altered each group's parameter values according to its characteristics.
For instance, for group 2, which is assumed to have no metastasized cancer, we set the representative metastasized cancer volume to numerical zero.

The data query FIMs $\mathcal{I}_m(\theta)$ and the prediction query FIM $\mathcal{J}(\theta)$ were calculated at these representative parameter sets.
Each data query FIM is the rank-one FIM of a single experiment.
The candidate experiments are observations of the summed serum-protein and venous compartments at the nine serum time points, and of the summed compartments of the liver, kidney, spleen, tumor 1, tumor 2, and total body at the five imaging time points.
Each is computed with unit variance (the identity covariance).
The prediction query FIM is for the prediction of QoIs.
For groups 1 and 4, the QoIs were the TIAs of the therapeutic $^{90}$Y-DOTATATE dose in the kidney, red marrow, tumor 1, tumor 2, and metastasized cancer, integrated to 38{,}520 minutes (about 27 days, or ten $^{90}$Y half-lives) after dose administration.
Group 2 drops metastasized cancer and group 3 additionally drops tumor 2.
Note that the same underlying model is used to compute both data query and prediction query FIMs.
The only differences are the time points, the observation functions, the doses, and the decay rate of the radionuclide.

Once the data query and prediction query FIMs are computed, the optimization problem is simple to assemble.
The nonzero entries in the optimal weights vector correspond to ``active'' experiments, and their values give the precision required of each active experiment to constrain QoI predictions to within the prescribed uncertainty threshold.

We solved two optimization problems per group.
The \textit{unreasonable} problem is \eqref{eq:info-match} as written: each weight need only satisfy $w_m \geq 0$, so a design may demand any measurement precision, however far beyond what is experimentally achievable.
The \textit{reasonable} problem adds an upper bound on each weight, corresponding to a lower bound on each measurement's standard deviation.
For scans, counting statistics give a standard deviation of at least $\sqrt{y_m}$, where $y_m$ is the activity predicted for experiment $m$ at the representative parameters; for serum draws, we take a standard deviation of at least $0.1\,y_m$ (a 10\% coefficient of variation).
Because we fit log measurements, these become log-scale standard deviations of at least $y_m^{-1/2}$ and approximately $0.1$, i.e.\ maximum weights $w_m^{\max} = y_m$ for scans and $w_m^{\max} = 1/\ln(1 + 0.1^2) \approx 100.5$ for serum draws.
Every candidate experiment measured at its maximum reasonable precision gives the FIM
\begin{equation}
H = \sum_{m=1}^M w_m^{\max}\, \mathcal{I}_m ,
\end{equation}
the most information any reasonable design can contain.
The reasonable problem is feasible if and only if $H \succeq \mathcal{J}$.
For each feasible problem, we found the optimal subset of active experiments and the precisions necessary to constrain QoI prediction uncertainty to within the target.

Finally, to test whether a denser measurement schedule could supply the missing information, we repeated both problems on an expanded design space in which a serum draw and a scan of each organ were candidates every 15 minutes from the end of infusion to one week after the start of infusion (669 time points; 4{,}014 to 4{,}683 candidate experiments per group, Sec.~\ref{sec:supp-dense-schedule}).

In order to validate this information matching approach, we used the eleven calibration datasets (scans and serum draws) collected by Kletting et al.
For each dataset and each feasible design for its group on the Kletting schedule, we fit the model to only the design's active experiments, weighted by their design weights $w_m$.
Because the FIMs in \eqref{eq:info-match} are evaluated at representative parameters, the design is only guaranteed to meet target precision there.
Moreover, because an optimal design spends no more precision than required, its constraint binds in at least one QoI direction, so even a small shift from the representative to the fitted parameters can move some directions slightly below target.
The 10\% target is itself a conventional choice rather than a clinical threshold.
We therefore do not treat strict attainment of 10\% at the fitted parameters as the test of a design.
Instead, we ask whether the information content of the design is stable under the relaxation that occurs during fitting.
A design succeeds if the achieved precision stays near the target and the same QoI directions remain constrained; it fails if a QoI direction that the design constrained becomes practically unidentifiable at the fitted parameters, with precision falling by orders of magnitude.
The boundary between these outcomes is necessarily qualitative, but in our results the two are separated by more than ten orders of magnitude in precision.
To test this at each patient's own parameters, we re-evaluated the data FIM $\mathcal{I}(\hat\theta)$ and the QoI Jacobian $J_{\mathbf{g}}(\hat\theta)$ at each dataset's fitted parameters $\hat\theta$.
Propagating the data uncertainty to the QoIs through the linearized model gives the achieved QoI precision (inverse covariance), which we compute without inverting $\mathcal{I}$ using the generalized singular value decomposition \cite{vanloan1976generalizing, paige1981towards, golub1965numerical}
\begin{equation}
W(\hat\theta) = \left(J_{\mathbf{g}}(\hat\theta)\, \mathcal{I}(\hat\theta)^{-1} J_{\mathbf{g}}^T(\hat\theta)\right)^{-1},
\end{equation}
which we compare with the target precision $\Sigma^{-1}$ through the generalized eigenvalue problem
\begin{equation}\label{eq:gen-eig}
W \mathbf{u}_j = \lambda_j \Sigma^{-1} \mathbf{u}_j .
\end{equation}
Each eigenvector $\mathbf{u}_j$ is a direction in QoI space (a combination of QoIs), and its eigenvalue $\lambda_j$ is the ratio of achieved to target precision along that direction.
If $\lambda_j \geq 1$, the QoI uncertainty along $\mathbf{u}_j$ is within target; if $\lambda_j < 1$, its standard deviation exceeds the target by a factor of $1/\sqrt{\lambda_j}$.
The design therefore meets target precision at $\hat\theta$ exactly when $\lambda_{\min} \geq 1$, i.e.\ $W \succeq \Sigma^{-1}$, which at the representative parameters is guaranteed by the constraint in \eqref{eq:info-match}.
Allowing for solver tolerance, we call a direction \textit{lacking} if $\lambda_j < 0.98$, \textit{binding} if $|\lambda_j - 1| \leq 0.02$ (the design supplies just the required precision), and \textit{slack} if $\lambda_j > 1.02$ (the design exceeds the target).
We report each QoI direction in \textit{target-whitened} coordinates, $\tilde{\mathbf{u}}_j = \Sigma^{-1/2}\mathbf{u}_j$ normalized to unit length, which measures each QoI in units of its target standard deviation; in these coordinates the directions are orthonormal.
The parameter direction corresponding to $\mathbf{u}_j$ is $\mathbf{p}_j = \mathcal{I}^{-1} J_{\mathbf{g}}^T \Sigma^{-1} \mathbf{u}_j$, the change in $\theta$ that produces it.
Unlike checking each QoI's variance separately, the eigenvectors show which combinations of QoIs, and through them which parameter directions, are underconstrained (Sec.~\ref{sec:supp-generalized-spectra}; numerical details in Sec.~\ref{sec:supp-numerics}).

\section{Results}
\label{sec:results}
\subsection{Information-matching OED results}
Using the Kletting et al. imaging schedule at experimentally achievable measurement precision, no combination of scans and serum draws was sufficient to constrain dose predictions to $<10\%$ uncertainty for any patient group.
To understand why, and what additional data would be needed, we first solved a relaxed version of the problem in which measurement precision is unbounded, and then reintroduced the precision constraints.

When measurement precision is left unconstrained, the information-matching problem is feasible for every group, and the solution reveals where information is needed most.
Groups with fewer QoIs, namely groups 2 and 3, require fewer experimental measurements and a smaller precision budget: 12 and 9 active experiments with budgets of 480 and 306, respectively.
Groups 1 and 4 required 19 and 13 active experiments with budgets of $9.0 \times 10^{6}$ and $6.5 \times 10^{6}$, four orders of magnitude greater (Table~\ref{tab:information-matching-weights-summary}).
This is because groups 1 and 4 require precise predictions of metastasized cancer exposure, even though the metastasized cancer volume parameter is poorly constrained and the metastasized cancer compartment radioactive activity is never directly measured (Sec.~\ref{sec:supp-metastasis}).

\begin{figure}[htbp]
\centering
\includegraphics[width=0.9\linewidth]{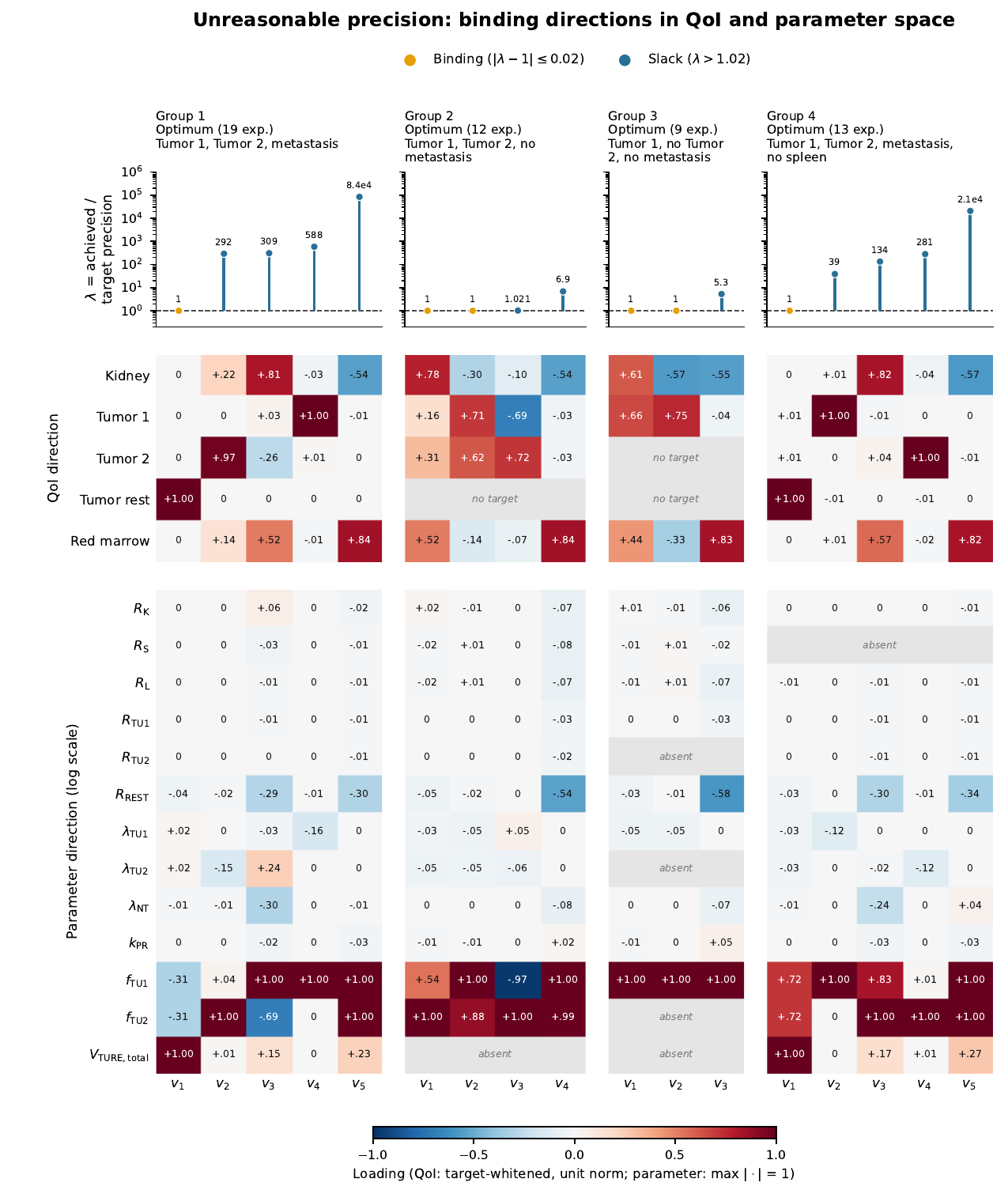}
\caption{QoI precision directions for the optimal unreasonable (unbounded-precision) information-matching design (19, 12, 9, and 13 active experiments for groups 1--4). Top: generalized eigenvalues $\lambda$ (achieved / target precision); $|\lambda - 1| \le 0.02$ marks a binding direction. Middle: QoI loadings of each eigenvector (target-whitened, unit norm). Bottom: corresponding parameter-space directions (log scale, normalized to $\max|\cdot| = 1$). All directions meet target precision. In groups 1 and 4 the only binding direction is the Tumor rest QoI; the rest have large slack.}
\label{fig:directions-unreasonable}
\end{figure}

Figure~\ref{fig:directions-unreasonable} shows the achieved QoI precision of each group's design at the representative parameters, through the generalized eigenvalues of \eqref{eq:gen-eig}.
Every direction meets target precision, as the constraint in \eqref{eq:info-match} guarantees.
In groups 1 and 4 the only binding direction is the metastasized cancer (tumor rest) QoI, and the remaining directions have large slack: the precision budget is spent almost entirely on constraining metastasized cancer exposure.

The unbounded-precision designs require many measurements to exceed what imaging hardware and serum assays can deliver, by orders of magnitude for groups 1 and 4.
When each measurement is restricted to its maximum experimentally reasonable precision, the optimization problem becomes infeasible for every group: even when every collected data point is measured as precisely as possible, the data do not contain enough information to constrain QoI predictions to the $<10\%$ target.

\begin{figure}[htbp]
\centering
\includegraphics[width=0.9\linewidth]{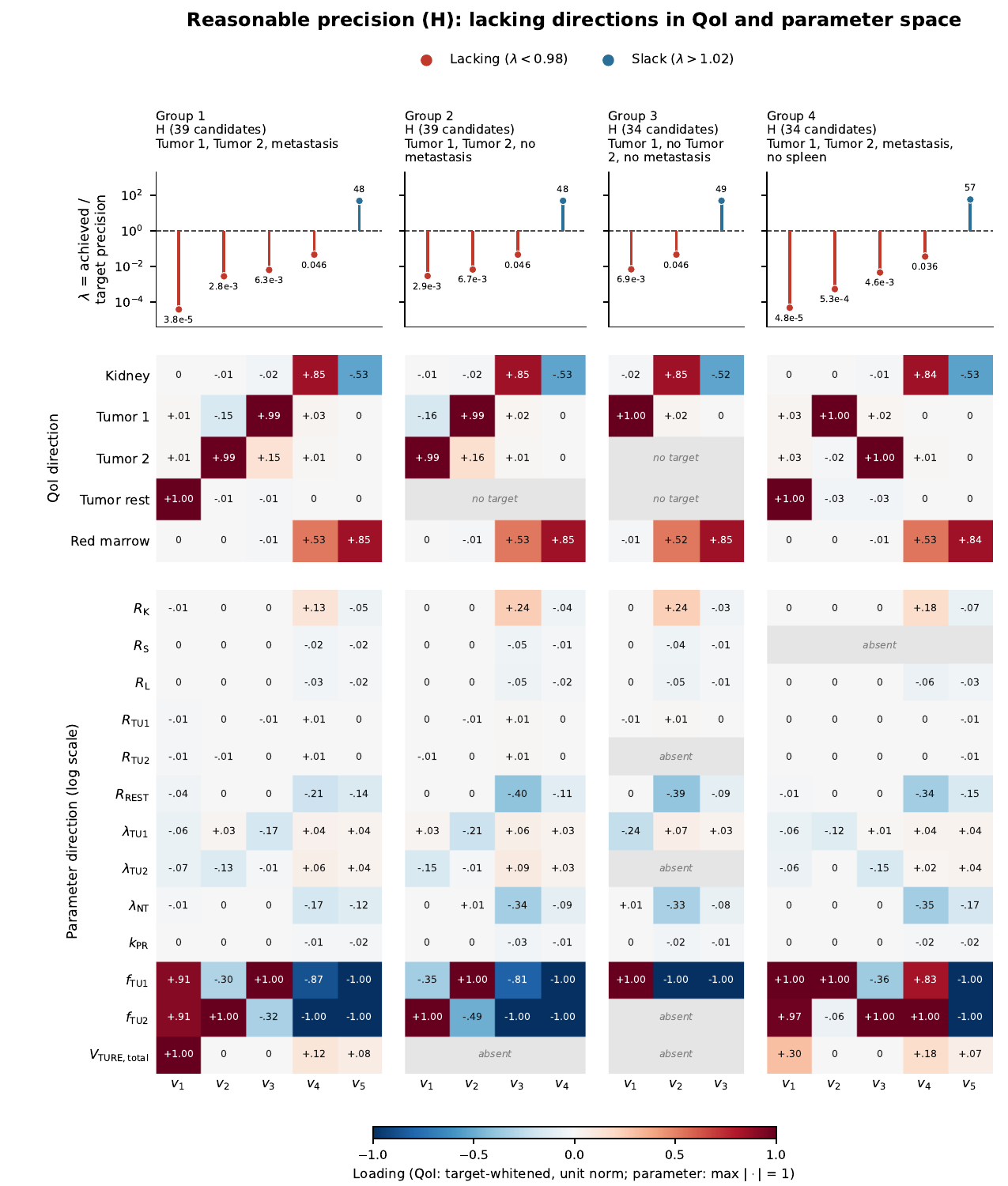}
\caption{QoI precision directions under reasonable precision, using the FIM $H$ built from all candidate Kletting experiments (39 for groups 1 and 2, 34 for groups 3 and 4) at maximum reasonable precision. Top: generalized eigenvalues $\lambda$ (achieved / target precision); $\lambda < 1$ marks a lacking direction. Middle: QoI loadings of each eigenvector (target-whitened, unit norm). Bottom: corresponding parameter-space directions (log scale, normalized to $\max|\cdot| = 1$). Every group has at least two lacking directions, so no subset of the Kletting experiments at reasonable precision reaches target precision. The lacking directions load mainly on the tumor blood perfusions $f_{\mathrm{TU1}}$, $f_{\mathrm{TU2}}$ and, for groups 1 and 4, $V_{\mathrm{TURE,total}}$.}
\label{fig:directions-H}
\end{figure}

Figure~\ref{fig:directions-H} shows the same comparison for $H$, every candidate experiment at its maximum reasonable precision.
Every group has at least two lacking directions ($\lambda < 1$), so no subset of the Kletting experiments at reasonable precision reaches target precision.
The lacking directions load mainly on the tumor blood perfusions $f_{\mathrm{TU1}}$ and $f_{\mathrm{TU2}}$ and, for groups 1 and 4, on the metastasized cancer volume $V_{\mathrm{TURE,total}}$, where the least precise direction has $\lambda \approx 4$--$5 \times 10^{-5}$, i.e.\ a QoI standard deviation about 140--160 times the target.

We redid the same experiment using an expanded design space via a denser schedule of potential experiments (Sec.~\ref{sec:supp-dense-schedule}).
With this denser, larger design space, groups 2 and 3 (no metastasized cancer) each had a subset of experiments which, measured at or below maximum experimentally feasible precision, contained enough information to constrain uncertainty of QoIs to the 10\% target.
In order to do so, almost continuous measurement was required: 1{,}157 and 740 measurements, organized as long sampling windows.
In principle, protocols approaching this sampling density could be realized with quantitative SPECT/CT imaging at short intervals (with correspondingly different precision bounds) and automated serial blood sampling, though such protocols would be substantially more burdensome than current practice.

For groups 1 and 4 the problem remained infeasible: even the full set of candidate experiments on the dense schedule, at maximum reasonable precision, does not constrain the metastasized cancer QoI to target precision (Sec.~\ref{sec:supp-dense-schedule}).
This confirms that the limitation for patients with disseminated metastatic disease is not a matter of scheduling; it is a fundamental observability gap, discussed further in Section~\ref{sec:conclusions}.

\subsection{Comparison with alphabet OED}
\label{sec:results-alphabet}
As discussed in the Methods section, alphabet optimality criteria (A-, D-, and E-optimality) optimally reduce uncertainty in parameter directions and weight parameter directions inversely to eigenvalue magnitude, without regard for which parameter directions actually inform QoI predictions.
It stands to reason that using alphabet optimality criteria would, on average, reduce uncertainty in parameters more than information matching, but would reduce uncertainty in QoIs less.

In the supplement (Sec.~\ref{sec:supp-fim-comparison}) we detail several experiments where we use the A-, D-, and E-optimality criteria to select experiments from our candidate pool, and then distribute the precision budget required by information matching among the selected experiments (Table~\ref{tab:alphabet-experiments}).
For two experiments, we use a greedy sequential algorithm to select a subset of experiments with the same cardinality as the subset selected by information matching (Sec.~\ref{sec:supp-fim-greedy}).
For the first experiment we then distribute the precision budget required for information matching evenly across the selected subset.
For the second we distribute it optimally for the objective function.
In the third experiment, we constrained only the precision budget, not the cardinality, and distributed the budget optimally for the objective function (Sec.~\ref{sec:supp-fim-relaxed}).

\begin{table}[htbp]
\centering
\caption{Alphabet-optimal comparison experiments. Each is run with the A-, D-, and E-optimality criteria for each group, using the number of experiments $N$ and the precision budget $\sum_m w_m$ of that group's unreasonable information-matching design.}
\label{tab:alphabet-experiments}
\small
\begin{tabular}{l l l l}
\toprule
Experiment & Number selected & Budget allocation & Supplement \\
\midrule
Greedy, equal split & $N$, greedily & Equal & Sec.~\ref{sec:supp-fim-greedy} \\
Greedy, optimal split & $N$, greedily & Optimal for criterion & Sec.~\ref{sec:supp-fim-greedy} \\
Relaxed & Unconstrained & Optimal for criterion & Sec.~\ref{sec:supp-fim-relaxed} \\
\bottomrule
\end{tabular}
\end{table}

We found that using alphabet optimality criteria did reduce average parameter uncertainty, $\operatorname{tr}\mathcal{I}^{-1}$, more than information matching in every group.
However, none of these approaches selected a set of experiments with corresponding precisions that dominated the prediction query FIM; therefore, none selected experiments that contained enough information to constrain QoIs to target precision.
In groups 2 and 3, the budget-matched A- and E-optimal designs left the least precise QoI direction, a combination of kidney, red marrow, and tumor exposure, with a standard deviation roughly 7--9 times the target ($\lambda_{\min} = 0.013$--$0.024$; Sec.~\ref{sec:supp-fim-greedy}).
In groups 1 and 4 the contrast is weaker.
There, with optimal weights, the greedy A- and E-optimal designs come within a factor of 1.2--1.5 of the target standard deviation along the metastasized cancer QoI ($\lambda_{\min} = 0.45$--$0.67$; Sec.~\ref{sec:supp-fim-greedy}), comparable to the slippage that information-matching designs show at the fitted parameters (Section~\ref{sec:results-validation}), although the alphabet designs fall short already at the representative parameters, before any relaxation.
In these groups the information that both approaches must supply is dominated by the poorly constrained metastasized cancer direction, which a design that reduces parameter uncertainty must also address.
The clear separation between the approaches is therefore in groups 2 and 3, where the alphabet criteria spend most of their precision on directions the QoIs barely depend on.

Finally, we calculated the precision budget required to constrain every parameter direction to $<10\%$ uncertainty, which may also be formulated as E-optimal OED.
Groups 1 and 4 require 1.58--2.3 times the precision budget that information matching requires.
Recall that information matching already requires a very large precision budget for these two groups.
Groups 2 and 3 require, respectively, 8{,}471 and 6{,}468 times as much precision as information matching (Table~\ref{tab:emin-budget}; Sec.~\ref{sec:supp-fim-emin}).
Note that information matching and E-optimality reduce uncertainty in different quantities; this experiment compares the precision each requires to reach its own 10\% goal.
Information matching minimizes the $\ell_1$ norm of the weight vector subject to the constraint that the data FIM dominate the prediction query FIM.
In this last experiment, we instead minimize the $\ell_1$ norm subject to the constraint that the smallest eigenvalue of the data FIM satisfy $\lambda_{\min}(\mathcal I) \geq 1/\ln(1+0.1^2)$, the precision corresponding to $<10\%$ uncertainty in every parameter direction.

The experiments and precisions selected by E-optimality \textit{did} dominate the prediction query FIM and constrained QoI predictions far beyond the target precision.
E-optimality spent a large precision budget to constrain parameter uncertainty, but because the model is sloppy, that expenditure was far more than necessary to constrain the QoI predictions.

\begin{table}[htbp]
\centering
\caption{Precision budget $\sum_m w_m$ required by information matching to reach 10\% uncertainty in every QoI direction, compared with the minimal budget required by E-optimality to reach 10\% uncertainty in every live parameter direction ($\lambda_{\min}(\mathcal{I}) \geq 1/\ln(1+0.1^2) \approx 100.5$), with no constraint on the number of experiments. Full results in Sec.~\ref{sec:supp-fim-emin}.}
\label{tab:emin-budget}
\begin{tabular}{c r r r}
\toprule
Group & Information matching & E-optimality & Ratio \\
\midrule
1 & $9.02 \times 10^{6}$ & $1.43 \times 10^{7}$ & 1.58 \\
2 & 480 & $4.07 \times 10^{6}$ & 8{,}471 \\
3 & 306 & $1.98 \times 10^{6}$ & 6{,}468 \\
4 & $6.47 \times 10^{6}$ & $1.49 \times 10^{7}$ & 2.30 \\
\bottomrule
\end{tabular}
\end{table}

\subsection{Validation with clinical data}
\label{sec:results-validation}
At each dataset's fitted parameters, the designs behaved as expected of designs that saturate their constraint.
For two of the three group 1 datasets (N11 and N12, $\lambda_{\min} = 32$ and $145$) and for the group 4 dataset (N9, $\lambda_{\min} = 65$), the design exceeded target precision in every QoI direction.
Every group 2 and group 3 dataset slipped slightly below target ($\lambda_{\min} = 0.62$--$0.74$), always along the same combination of the kidney and red marrow QoIs, and for two group 3 datasets also along tumor 1.
Along the least precise direction, the QoI standard deviation was 1.16--1.27 times the target, or about 12--13\% rather than 10\% (Sec.~\ref{sec:supp-generalized-spectra}).
In these datasets the fitted parameters stayed in the same regime as the representative parameters (Sec.~\ref{sec:supp-wandering}), and the slippage is of the size expected from relaxing a binding constraint: no QoI direction lost more than a modest fraction of its precision, and no prediction became practically unidentifiable.
By the criterion of Section~\ref{sec:validation}, these designs succeed.

The remaining group 1 dataset, N10, shows what a genuine failure looks like.
Its pure metastasized cancer exposure direction was severely underconstrained ($\lambda < 10^{-12}$), a QoI standard deviation more than $10^{6}$ times the target.
N10 is from a NET patient, so metastasized cancer was expected, and the group 1 representative parameters include a nonzero metastasized cancer volume.
Both our fit and that of Kletting et al., however, drive the metastasized cancer volume essentially to zero: our fit takes $V_{\mathrm{TURE,total}}$ to its lower bound (Sec.~\ref{sec:supp-wandering}).
This should not be read as evidence that the patient has no metastatic disease.
Unlike the localized tumors, whose activity is imaged directly, metastasized cancer activity is never measured; it enters the data only indirectly, through the total-body measurement, so the data carry almost no information about $V_{\mathrm{TURE,total}}$ (Sec.~\ref{sec:supp-metastasis}).
The precision budgets of order $10^{7}$ that groups 1 and 4 require reflect how weak this indirect information is.
In a sloppy model, the fitted value of such a parameter is determined largely by noise, and the fit often runs to an extreme value, a boundary of the model manifold in the language of information geometry \cite{transtrum2011geometry, transtrum2015perspective}.
A best fit with zero metastatic volume is therefore what uninformative data can be expected to produce, even for a patient with known metastases.
The same mechanism plausibly accounts for N9, whose fitted $V_{\mathrm{TURE,total}}$ moved almost three decades in the opposite direction (Sec.~\ref{sec:supp-wandering}).
At the boundary, the metastasized cancer QoI barely depends on any parameter the data inform, so no design chosen at the representative parameters can constrain it there.
The failure is thus not relaxation within the regime assumed at design but a drift of the fit to a qualitatively different region of parameter space, one with effectively no metastatic compartment.
It is a failure mode of any design computed at representative parameters, which must be chosen before the patient is measured, without knowing where that patient's fit will land, and it is most likely for QoIs, such as metastatic dose, that depend on parameters the data barely inform.
An independent constraint on metastatic burden (Section~\ref{sec:further-work}) would prevent this drift.

The modest slippage seen in groups 2 and 3, by contrast, is straightforward to absorb, because the information-matching problem is homogeneous in the weights.
Multiplying every design weight by $c > 0$ multiplies the data FIM by $c$, so that $W(\hat\theta) = c\,\bigl(J_{\mathbf{g}}\,\mathcal{I}^{-1} J_{\mathbf{g}}^T\bigr)^{-1}$ and every generalized eigenvalue $\lambda_j$ of \eqref{eq:gen-eig} are also multiplied by $c$.
Equivalently, tightening the target covariance to $\Sigma' = s^2 \Sigma$ with $s < 1$ multiplies $\mathcal{J}$ by $1/s^2$, and the solution of \eqref{eq:info-match} becomes $\mathbf{w}^*/s^2$: the same experiments, each measured $1/s$ times more precisely.
A design whose least precise direction at the fitted parameters has $\lambda_{\min} < 1$ therefore meets target there once its weights are scaled by $1/\lambda_{\min}$, i.e.\ once the target standard deviations are tightened by the factor $s = \sqrt{\lambda_{\min}}$.
For groups 2 and 3, where $\lambda_{\min} \geq 0.62$ at every dataset's fitted parameters, multiplying the precision budget by $1/0.62 \approx 1.6$, equivalent to designing for a target of about 8\% rather than 10\%, would have brought every dataset to the 10\% target.
This holds exactly, not just approximately: scaling every weight by the same factor leaves the weighted least-squares fit, and hence $\hat\theta$, unchanged.
Here the margin was chosen after the fact from the observed slippage, so it indicates the size of margin required rather than a prospective rule; in practice it would be chosen before data are collected.

\section{Discussion and Conclusions}
\label{sec:conclusions}
Patient-specific dosimetry in RPT requires fitting an RPK model to pre-therapeutic imaging data and using it to predict organ and tumor radiation exposure.
The quality of those predictions depends on whether the available data contain enough information to constrain them: a question that is rarely asked explicitly in current practice, and that standard OED methods are not well suited to answer.

It is both more direct and experimentally cheaper to use protocols that constrain prediction uncertainty rather than parameter uncertainty.
Information matching is a computationally cheap way to select experiments to constrain prediction uncertainty.
Although information matching is FIM-based, its locality is less of a disadvantage than for other FIM-based protocols, because the key inequality is congruent under reparameterization, including parameterizations that remove nonlinearity around the parameters at which the FIM is computed.
Empirically, most nonlinearity is removable under some ideal reparameterization, as demonstrated by Transtrum et al.~\cite{transtrum2011geometry}.

Information matching is effective despite the sloppiness that characterizes the biological models common in RPK modeling.
By effectively ignoring sloppy parameter directions that are unnecessary for accurate QoI predictions, this method does not select experiments to constrain especially difficult-to-constrain and unimportant parameter directions.

Retrospective validation with clinical data supports the qualitative picture behind information matching.
When the fitted parameters relax away from the representative parameters but stay in the same regime, the achieved precision slips modestly below target and no prediction becomes practically unidentifiable.
Designing for a target slightly tighter than required, here about 8\% for a 10\% goal, therefore gives a practical procedure for a full cycle of design, measurement, fitting, and uncertainty propagation.
The one genuine failure, N10, arose when the fit, informed by almost no data about metastatic volume, drifted to a boundary of parameter space with no metastatic compartment, far from the regime assumed at design.

We have demonstrated that there are sparse combinations of experiments that provide enough information to constrain prediction uncertainty, provided that measurement precision is very high.
We have also demonstrated that, for patients without metastasis, a denser scanning and serum-sampling schedule is required to constrain QoI predictions to $<10\%$ uncertainty at feasible precision.
Even with a denser sampling schedule, experimentally feasible data covering the first week are not sufficient to constrain predictions of metastasis exposure, given that metastasized cancer is not measured directly in such protocols.
This finding highlights a fundamental observability limitation: when a clinically important quantity, such as dose to disseminated metastatic disease, cannot be directly imaged, conventional pre-therapeutic scanning protocols may be unable to provide the information needed for reliable dosimetry, regardless of how many scans are acquired.
Supplementary sources of information, such as independent estimates of disease burden from anatomical or metabolic imaging, or population-derived priors on metastatic volume, may be needed to close this gap.
In our model, either fixing the metastatic volume or adding direct observations of metastatic activity reduced the required precision budget for groups 1 and 4 by orders of magnitude, to within a factor of about 8 of the non-metastatic groups (Sec.~\ref{sec:supp-metastasis}).

A broader implication of these results is that a good fit to patient data does not, by itself, guarantee that the fitted model will make reliable predictions.
Sloppiness means that many different parameter combinations can fit the data equally well, and those combinations can produce very different predictions for quantities such as organ and tumor dose.
In the protocol we studied, every patient's data could be fit, yet at realistic measurement precision the data could not constrain dose predictions to within 10\%.
Tools like information matching make it possible to verify, before the patient is scanned, whether a proposed imaging protocol will collect the data needed to constrain the specific predictions that treatment planning requires.
We therefore recommend that patient-specific dose predictions be accompanied by uncertainty estimates that account for both model sloppiness and measurement precision, and we believe prediction-focused protocol verification is a valuable complement to existing dosimetry workflows.

Importantly, these results depend on assumptions about measurement precision.
Kletting et al. did not publish precision estimates for the serum draws or organ scans, such estimates are not routinely reported in the dosimetry literature, and our assumed values (Sec.~\ref{sec:validation}) may not reflect the precision achievable at every site.
In particular, for scans we applied Poisson counting statistics to the predicted activity in MBq rather than to detected counts; because a planar acquisition records many counts per MBq, this bound is conservative with respect to counting noise, although it neglects other sources of planar quantification error such as attenuation, scatter, and background correction.
If the actual measurement precision available in a given clinical setting differs from our assumptions, the feasibility and design of the optimal protocol would change accordingly.
Standardized reporting of measurement precision would benefit not only OED analyses like this one, but any uncertainty quantification effort in RPT dosimetry.

This study has further limitations.
The analysis uses only 11 datasets from eight patients treated at a single center, so the representative parameters, and the designs computed from them, may not transfer directly to other patient populations or imaging protocols.
More fundamentally, our validation tests precision, not accuracy: it checks whether a design's data constrain each patient's QoI predictions to near the target uncertainty, but no therapeutic $^{90}$Y biodistribution was measured, so we cannot check whether those predictions are correct.
Information matching guarantees precision only conditional on the model; error in the model's structure is not captured by the FIM.

\section{Further Work}
\label{sec:further-work}
Several directions would connect information matching to active questions in RPT dosimetry.
The most immediate is reduced- and single-time-point dosimetry, where a substantial literature asks how few post-therapeutic scans suffice to estimate absorbed doses for $^{177}$Lu-labeled somatostatin-receptor and PSMA ligands \cite{hanscheid2018dose, hardiansyah2023single, sjogreengleisner2022eanm}.
These studies typically identify good sampling times empirically, by comparing estimates from reduced schedules against those from densely sampled time--activity curves.
Information matching offers a complementary, model-based answer: it identifies which measurements are needed, how precisely each must be made, and whether any schedule can reach the target at all.
Comparing its designs with published recommendations, such as the scan at 4 days proposed by H\"anscheid et al.~\cite{hanscheid2018dose}, is a natural next step.

Such a comparison would also bring the analysis up to date with current clinical practice.
We followed the original study in using $^{111}$In planar imaging as a surrogate for $^{90}$Y therapy, whereas contemporary practice centers on $^{177}$Lu-DOTATATE and $^{177}$Lu-PSMA-617 \cite{strosberg2017netter1, sartor2021vision}, often imaged with quantitative SPECT/CT, which gives more consistent dose estimates than planar imaging \cite{uribe2021snmmi}.
Pre-therapeutic imaging, meanwhile, often uses short-lived $^{68}$Ga PET tracers whose kinetics cover only the first hours after injection.
Because both query FIMs are computed before any patient is imaged, information matching can compare candidate modalities, imaging agents, and schedules, including whether a short-lived diagnostic tracer can, even in principle, constrain predictions of the therapeutic agent's biodistribution over the following weeks.

The failure for dataset N10 and the slippage in groups 2 and 3 suggest a different extension.
Both arise because designs are computed at representative parameters chosen before the patient is measured.
In practice, treatment with $^{177}$Lu-DOTATATE is increasingly individualized from cycle to cycle using dosimetry performed after each cycle \cite{sundlov2017individualised}.
Since Fisher information from independent measurements is additive, a sequential form of information matching could add the information already collected in earlier scans or cycles, re-evaluate the FIMs at the patient's current fit, and design only the measurements still needed.
Alternatively, the precision margin could be set prospectively by evaluating designs across the expected spread of patient parameters.

Closing the observability gap for disseminated metastatic disease, by contrast, will require information from outside the pre-therapeutic time series.
PBPK simulations have shown that total tumor volume strongly affects tumor and kidney doses for $^{177}$Lu-PSMA ligands \cite{begum2018effect}, and population models fitted by nonlinear mixed-effects methods are increasingly used to make dosimetry from sparse data feasible \cite{hardiansyah2023single}.
An independent estimate of disease burden, such as total tumor volume from PET, or a population prior enters information matching as an additional term, so that the constraint becomes $\mathcal{I}_{\mathrm{prior}} + \sum_m w_m \mathcal{I}_m \succeq \mathcal{J}$, and the design then states how precise that external estimate must be.
This formulation is closely related to Bayesian goal-oriented OED \cite{attia2018goal}, which also targets uncertainty in predictions rather than in parameters, and the two approaches merit direct comparison.

The target itself also deserves scrutiny.
We used a uniform 10\% target on time-integrated activities, but the precision a dose estimate needs depends on its use: comparing cumulative kidney dose with a limit, such as the biologically effective dose of 27~Gy used in dosimetry-guided $^{177}$Lu-DOTATATE treatment \cite{sundlov2017individualised}; placing a tumor dose on a dose--response curve; or choosing an administered activity and peptide amount, as in Kletting et al.~\cite{kletting2016optimized}.
Because the prediction query FIM accepts any differentiable QoI and any target covariance, the QoIs could be biologically effective doses or the treatment decision itself, with target precisions derived from dose--response and dose--toxicity models.

More broadly, information matching fits within the verification, validation, and uncertainty quantification framework proposed for theranostic digital twins \cite{abdollahi2024theranostic, zaid2025vvuq}, as the step that designs the data acquisition used for calibration.
Within that framework, noise models derived from phantom measurements and site-specific calibration, following EANM guidance on uncertainty analysis \cite{gear2018eanm}, would make our feasibility conclusions specific to a site, while virtual patient populations would test how designs transfer beyond the 11 datasets analyzed here.
Testing accuracy rather than precision will require paired pre-therapeutic and post-therapeutic quantitative imaging, for which public multi-time-point $^{177}$Lu-DOTATATE SPECT/CT datasets, such as those released with the SNMMI dosimetry challenge \cite{uribe2021snmmi}, are a starting point.

Finally, several methodological questions remain.
Quantifying the nonlinearity of this model that remains under a near-ideal reparameterization would test our argument that the congruence of the information-matching constraint makes it robust to removable nonlinearity.
A single scan yields measurements of every organ in the field of view, so patient burden scales more nearly with the number of imaging sessions than with the number of measurements; group-sparse formulations that penalize time points rather than individual measurements would reflect this better.
Other uncertainty models, such as correlated errors from a shared calibration, also merit study.

\section*{Acknowledgments}
\label{sec:acknowledgments}
We acknowledge valuable discussions with members of the BC Cancer QURIT team, including Dr. Arman Rahmim, Dr. Carlos Uribe, Maziar Sabouri and James Fowler. TY acknowledges support from NIH grants P01CA272222 and 1R01CA285588.

\FloatBarrier 
\newpage
\bibliography{refs}
\bibliographystyle{alpha}

\clearpage
\setcounter{section}{0}
\setcounter{figure}{0}
\setcounter{table}{0}
\setcounter{equation}{0}
\renewcommand{\thesection}{S\arabic{section}}
\renewcommand{\thefigure}{S\arabic{figure}}
\renewcommand{\thetable}{S\arabic{table}}
\renewcommand{\theequation}{S\arabic{equation}}
\renewcommand{\theHsection}{S\arabic{section}}
\renewcommand{\theHfigure}{S\arabic{figure}}
\renewcommand{\theHtable}{S\arabic{table}}
\renewcommand{\theHequation}{S\arabic{equation}}
\begin{center}
\large\textsc{Supplementary Material}
\end{center}

\section{Model specification and departures from Kletting et al.}
\label{sec:supp-model}

\subsection{Corrected errors in Kletting et al.}
On p.~2 of the Kletting et al.\ supplement, the equations for the vascular compartment of the lungs are written as follows:
\[
\frac{d}{dt}P_{LU, v} = PS_{LU}\left(\frac{P_{LU, int}}{V_{LU, int}} - \frac{P_{LU, v}}{V_{LU, v}}\right) + F \left(\frac{P_{VEN}}{V_{VEN}} - \frac{P_{LU,v}}{V_{LU,v}}\right) + \lambda_{phy} \cdot P_{LU,v}^*
\]
This equation has blood flowing from the veins into the lungs and from the lungs into the arteries.
The lungs are unique in this respect, as every other organ receives flow from the arteries and drains into the veins.
In Supplemental Table~1 (parameter definitions), $F$ is called the ``flow total serum,'' but it does not include serum flow to tumor 1, tumor 2, and tumor\_rest.
The sum $F_{TOTAL} = F + F_{TU,1} + F_{TU,2} + F_{TU,REST}$ represents the \textit{actual} total serum flow.

Also in Supplemental Table~1, $F_{LU}$ (although it does not appear in the equations) is defined to be equal to $F$ rather than $F_{TOTAL}$.

This is a mass-balance inconsistency: the artery equation (Eq.~8 of their supplement) pumps blood to \textit{all} organs, including tumors, so arterial flow sums to $F_{TOTAL}$, not $F$.
The inflow to the arteries comes from the lungs.
Therefore, $F_{TOTAL}$ must be used in the lung equations so that vein-to-lung flow equals lung-to-artery flow.
\subsection{Undocumented inferences}
\textbf{Tumor rest parameters.} Kletting et al.\ explicitly fit perfusion, receptor density, and release rates for tumor 1 and tumor 2, but fit only the volume of metastasized cancer (tumor\_rest).
In the supplement's per-patient fitting notes, they write the following: ``The estimated value for the receptor concentration of the remaining tissue, [$R_{REST,0}$], was then used as a fixed value for the individual fitting of the NET patients.
Thus, the additional tumor volume (other than the explicitly delineated lesions) was estimated.''

Based on that statement, we used the fitted receptor density of REST (the remaining, otherwise unmodeled tissue) as the receptor density of tumor\_rest, so that its total receptor amount is
\[
R_{0,\mathrm{TURE}} = R_{\mathrm{REST}}\, V_{\mathrm{TURE,total}}.
\]

That leaves the question of what to use as $\lambda_{release}$ and $\lambda_{intern}$ for tumor\_rest.
Since there are only two categories of release rates (normal tissue and tumor), and since tumor\_rest already borrows its receptor density from normal tissue, we used $\lambda_{NT,release}$ for tumor\_rest for consistency.
We regard this choice as strongly implied rather than explicitly documented.
Similarly, $\lambda_{NT,int}$ is defined as equal to $\lambda_{K,int}$ in the supplement, so using $\lambda_{NT,int}$ for tumor\_rest as well is consistent with treating it as a generic sst2-positive normal tissue rather than a fitted tumor lesion.

Additionally, we used the same literature value of the tumor permeability--surface-area product per unit mass ($kTU$) as Kletting et al., which is 0.2 mL$\cdot$min$^{-1}$$\cdot$g$^{-1}$ for NET metastases from Guyennon et al.~\cite{guyennon2010perfusion} and 0.31 mL$\cdot$min$^{-1}$$\cdot$g$^{-1}$ for meningioma from Ludemann et al.~\cite{ludemann2005quantitative}.
Although this is not stated in their supplement, it is strongly implied that these literature $kTU$ values should also be used for tumor\_rest.

The case for $fTU$, the serum flow density for tumor tissue, is not quite as straightforward.
When Kletting et al.\ fit their model to patient-specific data, they either fixed both $fTU_1$ and $fTU_2$ to a literature value (Model 1), fixed both to one tenth of the literature value (Model 2), or fit both.
They used fixed values out of concern for model identifiability.
Kletting et al.\ never specify what serum flow density they used for the remaining tumor tissue (tumor\_rest).
We used the first option, the literature value, for $fTU_{REST}$, and always fit both $fTU_1$ and $fTU_2$.

Thus, our best reconstruction of tumor\_rest in Kletting et al.'s model is a hybrid compartment, which shares \textit{transport} characteristics with tumor tissue and \textit{binding} characteristics with background tissue.
This is not unusual: the two axes are explicitly separated for other organs as well.
Many organs, such as prostate/uterus, adrenals, muscle, GI, and red marrow, have their own specific \textit{transport} parameters but borrow \textit{receptor/binding} parameters from the kidney.
The pattern is to match transport parameters to tissue type, but borrow receptor kinetics from one of a few categories.

\textbf{Volume normalization for serum observation.} All the dynamics described in their supplement are for the absolute amount (nmol) in each compartment, but the reported serum data are concentrations (nmol/L).
We used the volume of the entire venous compartment as the denominator when calculating serum concentration.
The venous compartment volume is computed from the hematocrit $H$, the proportion of venous serum to total serum volume, the sex-specific factor $k_P$ for converting from body surface area to total serum volume, and body surface area itself (see below):
\[
V_P = (1 - H)\, k_P\, \mathrm{BSA}, \qquad V_{\mathrm{VEN}} = 0.225\, V_P ,
\]
with $k_P = 2.8$~L\,m$^{-2}$ for men and $2.4$~L\,m$^{-2}$ for women.

\textbf{Observation function.} Kletting et al.\ did not report the observation functions they used, for serum or for any other measurement.
For organ measurements, we simply summed all hot compartments (compartments of non-decayed radionuclide) within the organ, and for the total body we summed all hot compartments in the body.
The kidney compartments are a special case because the total kidney volume is reported per patient, but only the left kidney was imaged during data collection.
However, the authors state that they scaled the single-kidney measurement to the whole-kidney volume before reporting it in their supplement.

\textbf{Population values for body weight and hematocrit.} Although Kletting et al.\ report that body weight and hematocrit were individually measured per patient, these data were not published.
Body surface area (BSA) is reported per patient, and we use the reported values when fitting each dataset; the representative values used for experiment design are given in Sec.~\ref{sec:supp-parameters}.
We assume the standard body weight of 71~kg, not least because Kletting et al.\ make the same assumption when calculating the volumes of unmeasured organs from body weight.
For hematocrit, we use 0.43 for men and 0.38 for women, from ICRP Publication 89, Table 2.12~\cite{icrp2002basic}.
Kletting et al.\ cite ICRP Publication 23~\cite{icrp1975reference} for all of their ratios of organ volume to body weight.

\textbf{Infusion timing.} The intravenous infusion of the dose is reported to take $\sim$51 minutes.
Since their model description does not include the infusion, we assume the dose flows in at a constant rate that delivers the full dose by 51 minutes and then stops.
We smooth the cutoff with a sigmoid so that the model is differentiable.

\section{Verification against Kletting et al.}
\label{sec:supp-verification}

\subsection{Predictions with Kletting et al.'s fit parameters}
\label{sec:supp-kletting-params}
\begin{figure}[htbp]
\centering
\begin{subfigure}[t]{0.49\textwidth}
\centering
\includegraphics[width=\linewidth]{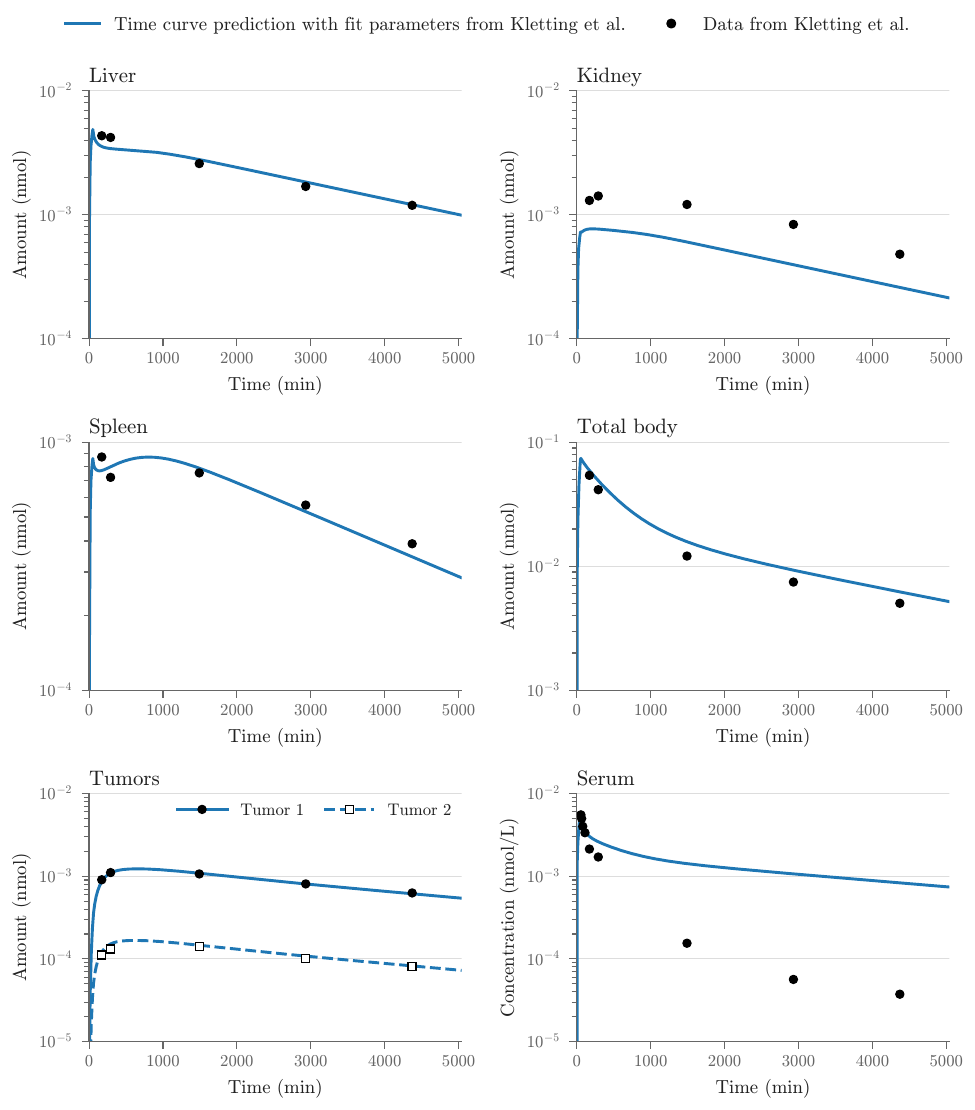}
\caption{N10 (Group~1)}
\label{fig:supp-kletting-params-N10}
\end{subfigure}
\hfill
\begin{subfigure}[t]{0.49\textwidth}
\centering
\includegraphics[width=\linewidth]{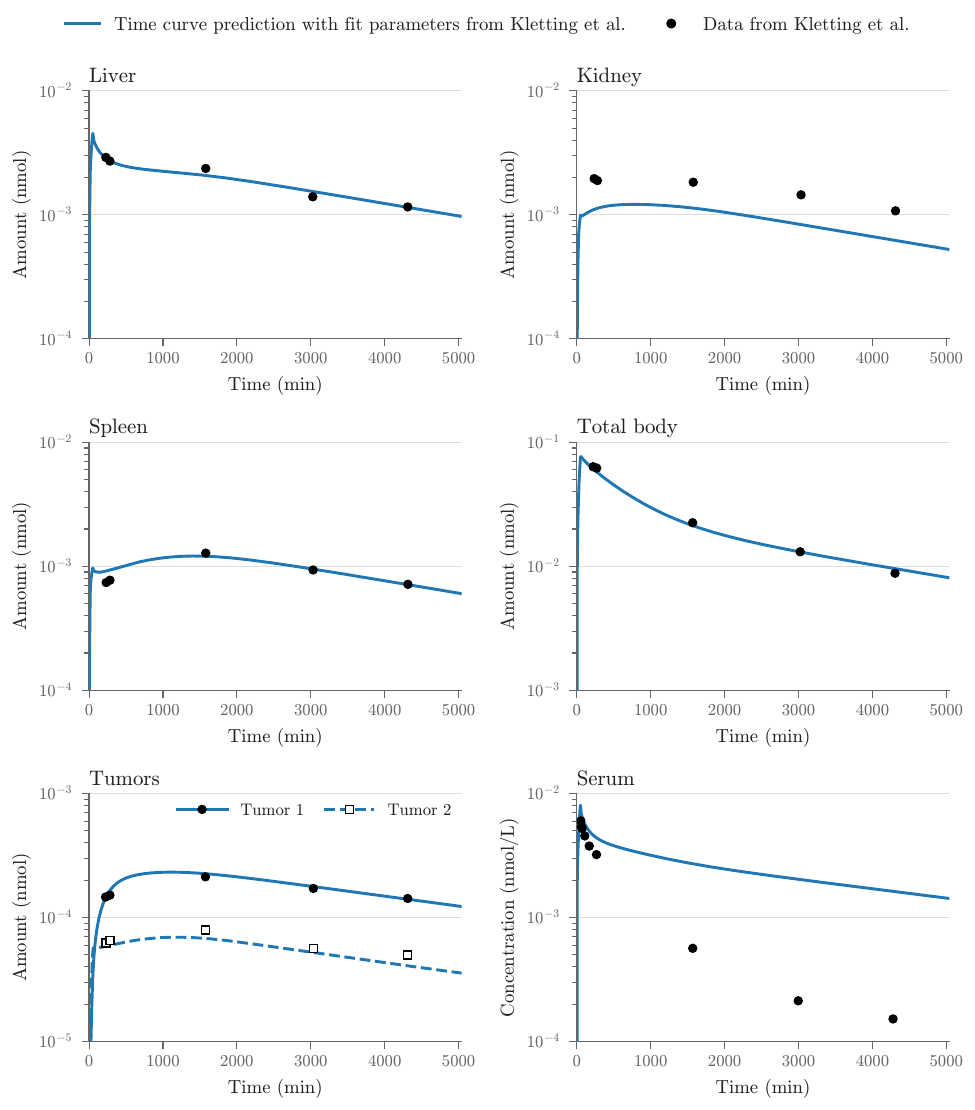}
\caption{N11 (Group~1)}
\label{fig:supp-kletting-params-N11}
\end{subfigure}

\medskip
\begin{subfigure}[t]{0.49\textwidth}
\centering
\includegraphics[width=\linewidth]{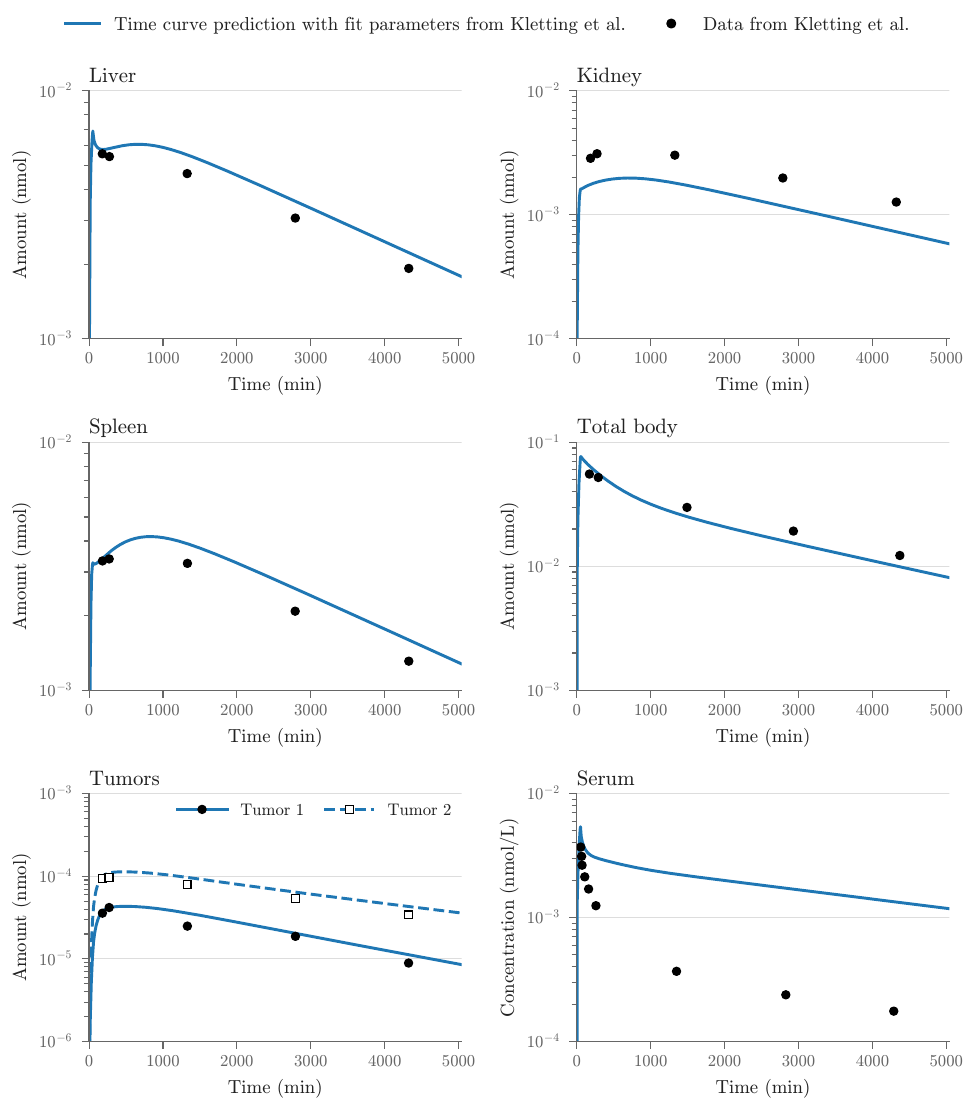}
\caption{N12 (Group~1)}
\label{fig:supp-kletting-params-N12}
\end{subfigure}
\hfill
\begin{subfigure}[t]{0.49\textwidth}
\centering
\includegraphics[width=\linewidth]{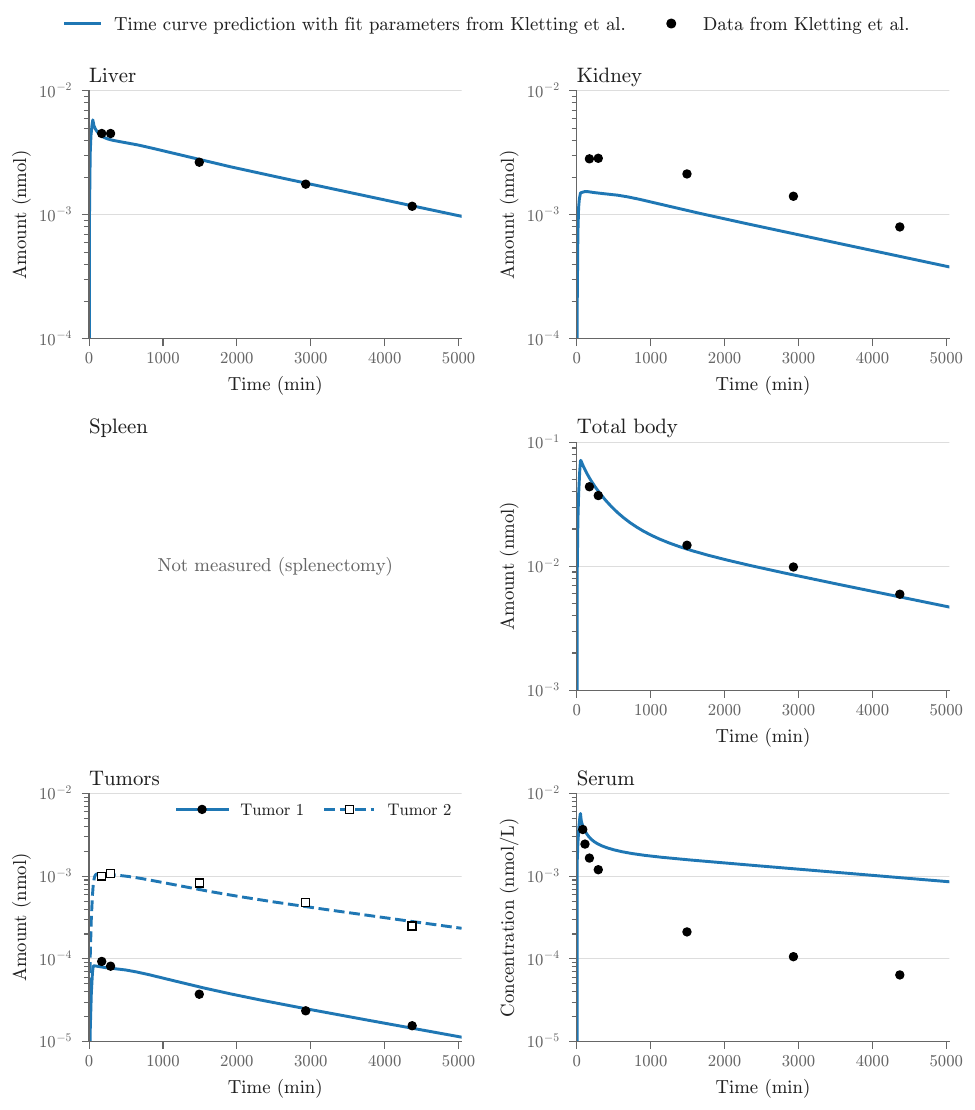}
\caption{N9 (Group~4)}
\label{fig:supp-kletting-params-N9}
\end{subfigure}
\caption{Predictions of our model implementation at Kletting et al.'s fitted parameters (lines), compared with Kletting et al.'s data (points), for the Group~1 datasets (a--c; two tumors and metastasis) and the Group~4 dataset (d; two tumors, metastasis, and no spleen).}
\label{fig:supp-kletting-params-groups14}
\end{figure}

\begin{figure}[htbp]
\centering
\begin{subfigure}[t]{0.49\textwidth}
\centering
\includegraphics[width=\linewidth]{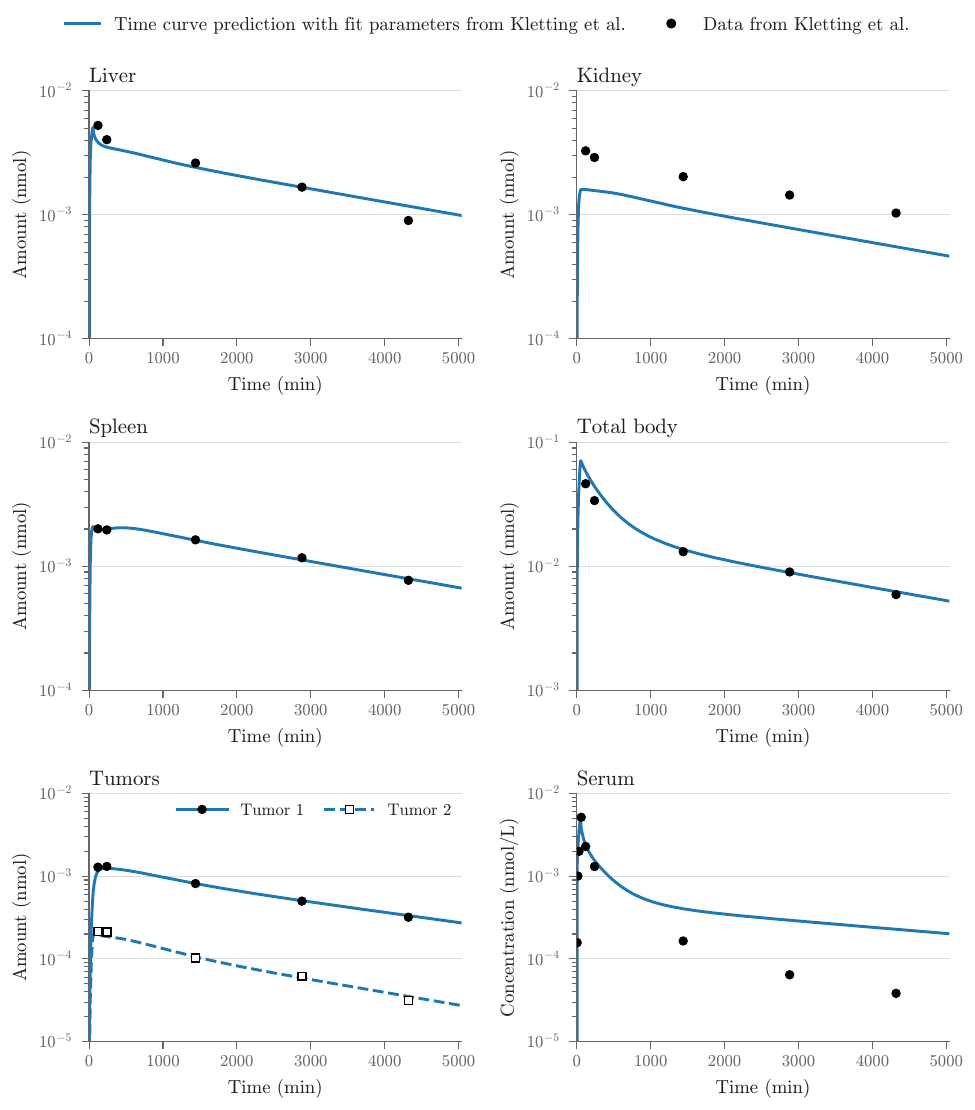}
\caption{N1 (Group~2)}
\label{fig:supp-kletting-params-N1}
\end{subfigure}
\hfill
\begin{subfigure}[t]{0.49\textwidth}
\centering
\includegraphics[width=\linewidth]{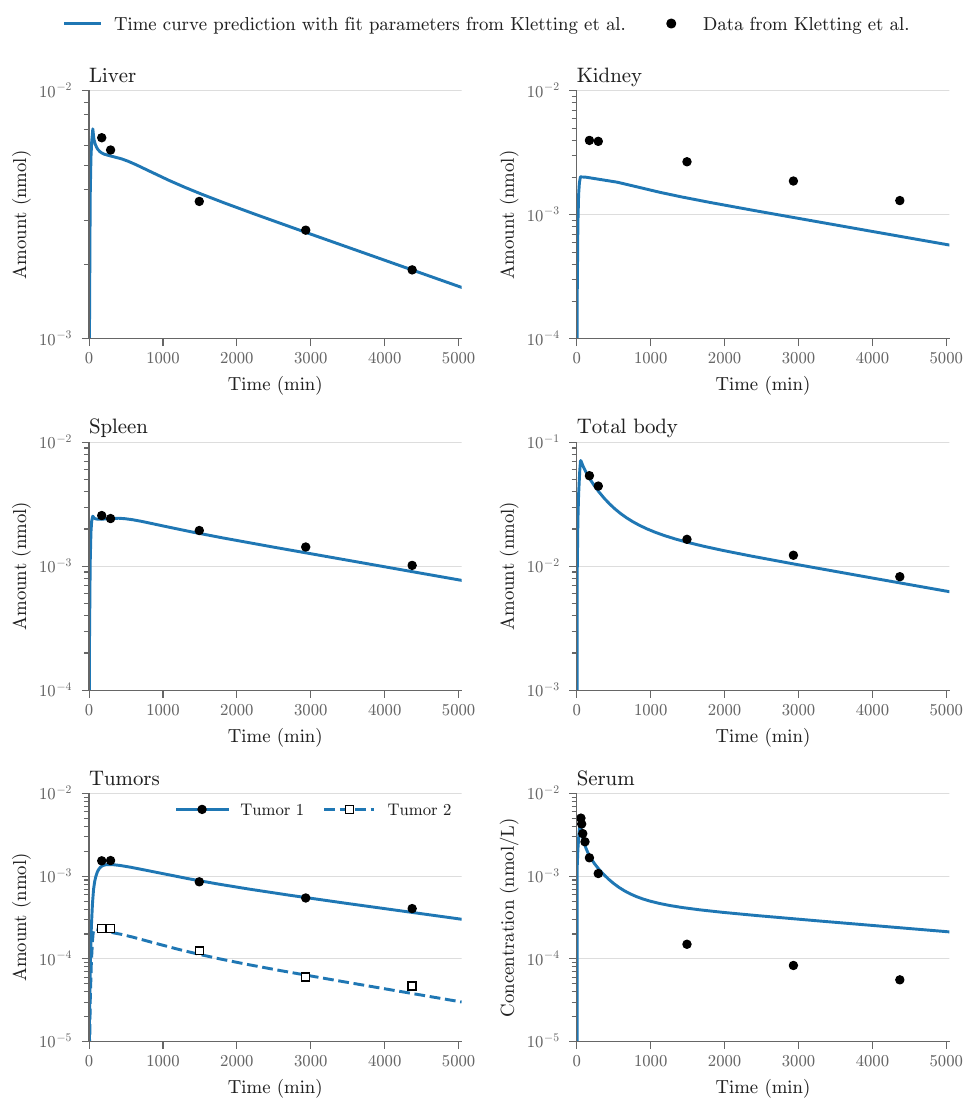}
\caption{N2 (Group~2)}
\label{fig:supp-kletting-params-N2}
\end{subfigure}

\medskip
\begin{subfigure}[t]{0.49\textwidth}
\centering
\includegraphics[width=\linewidth]{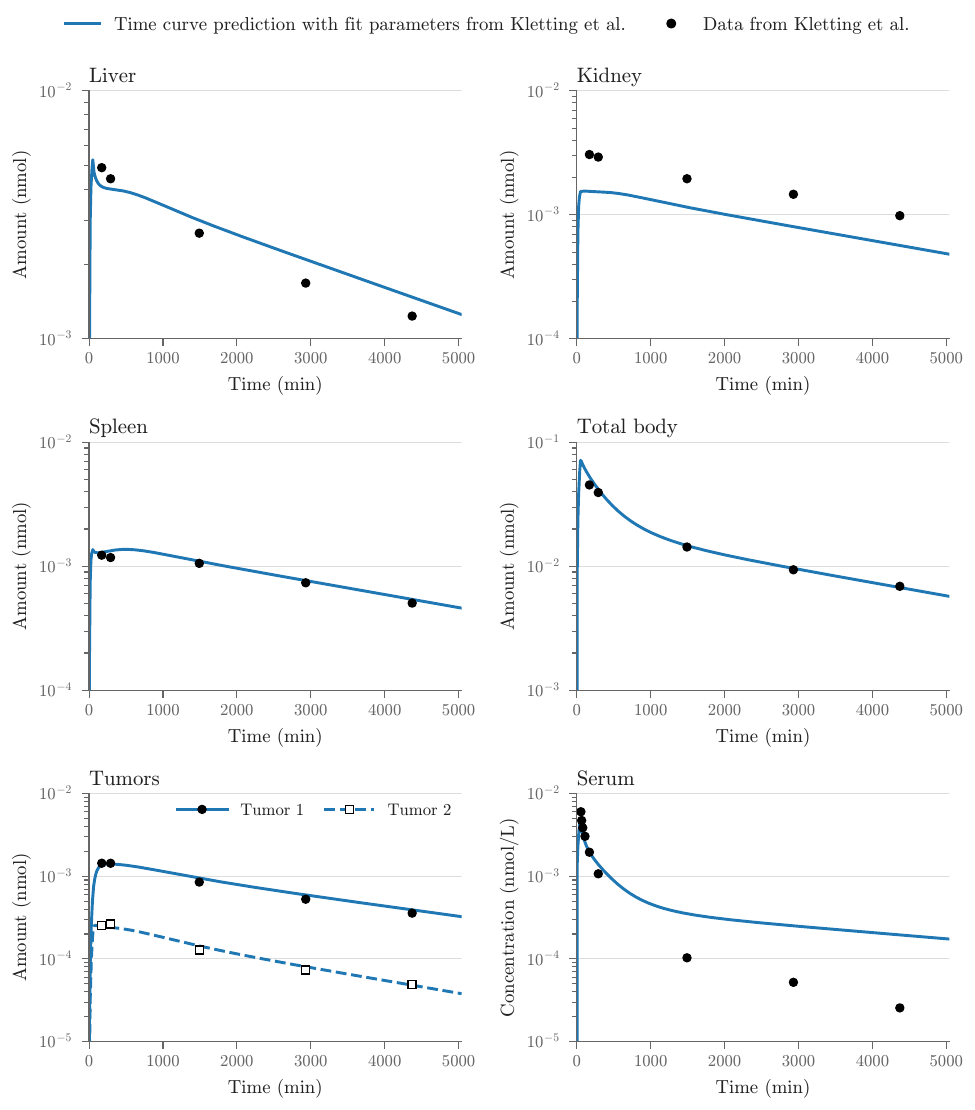}
\caption{N3 (Group~2)}
\label{fig:supp-kletting-params-N3}
\end{subfigure}
\hfill
\begin{subfigure}[t]{0.49\textwidth}
\centering
\includegraphics[width=\linewidth]{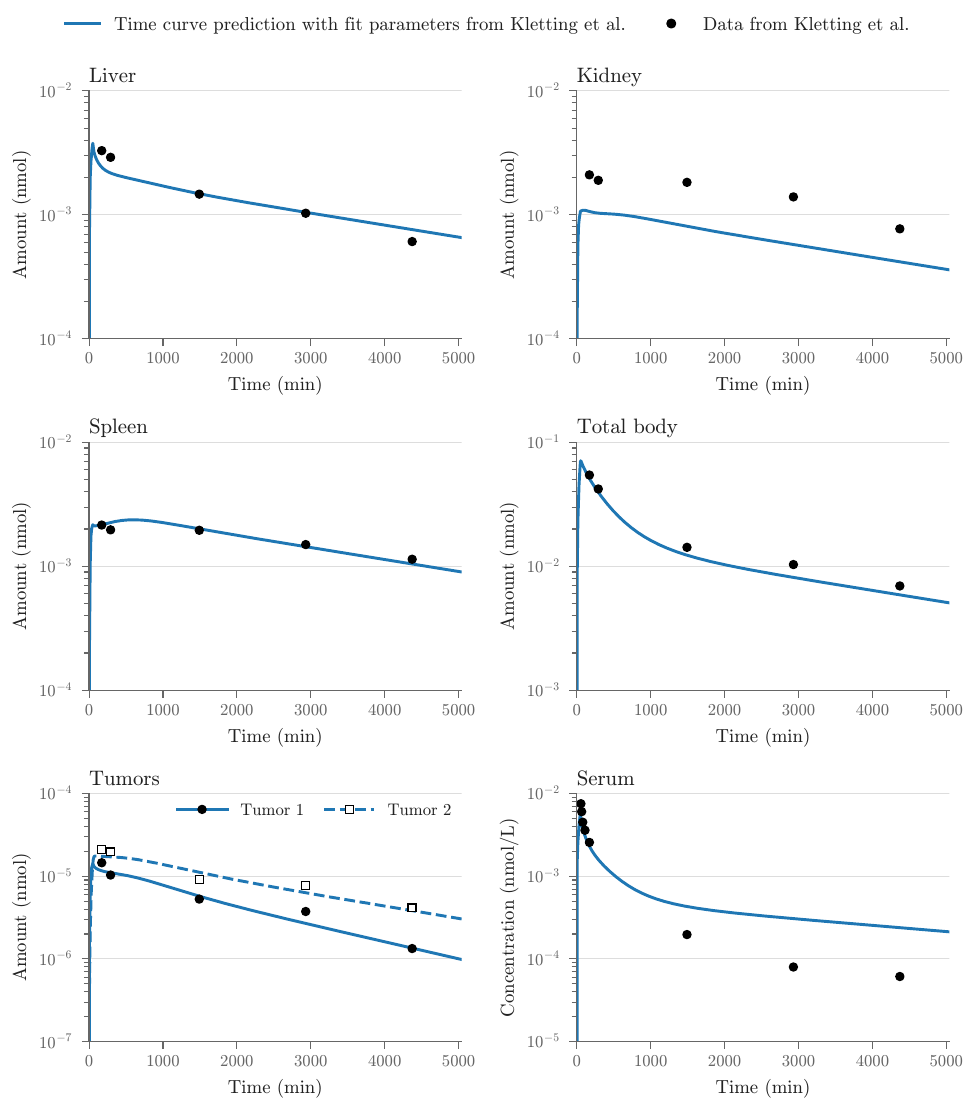}
\caption{N6 (Group~2)}
\label{fig:supp-kletting-params-N6}
\end{subfigure}
\caption{Predictions of our model implementation at Kletting et al.'s fitted parameters (lines), compared with Kletting et al.'s data (points), for the Group~2 datasets (two tumors, no metastasis).}
\label{fig:supp-kletting-params-group2}
\end{figure}

\begin{figure}[htbp]
\centering
\begin{subfigure}[t]{0.49\textwidth}
\centering
\includegraphics[width=\linewidth]{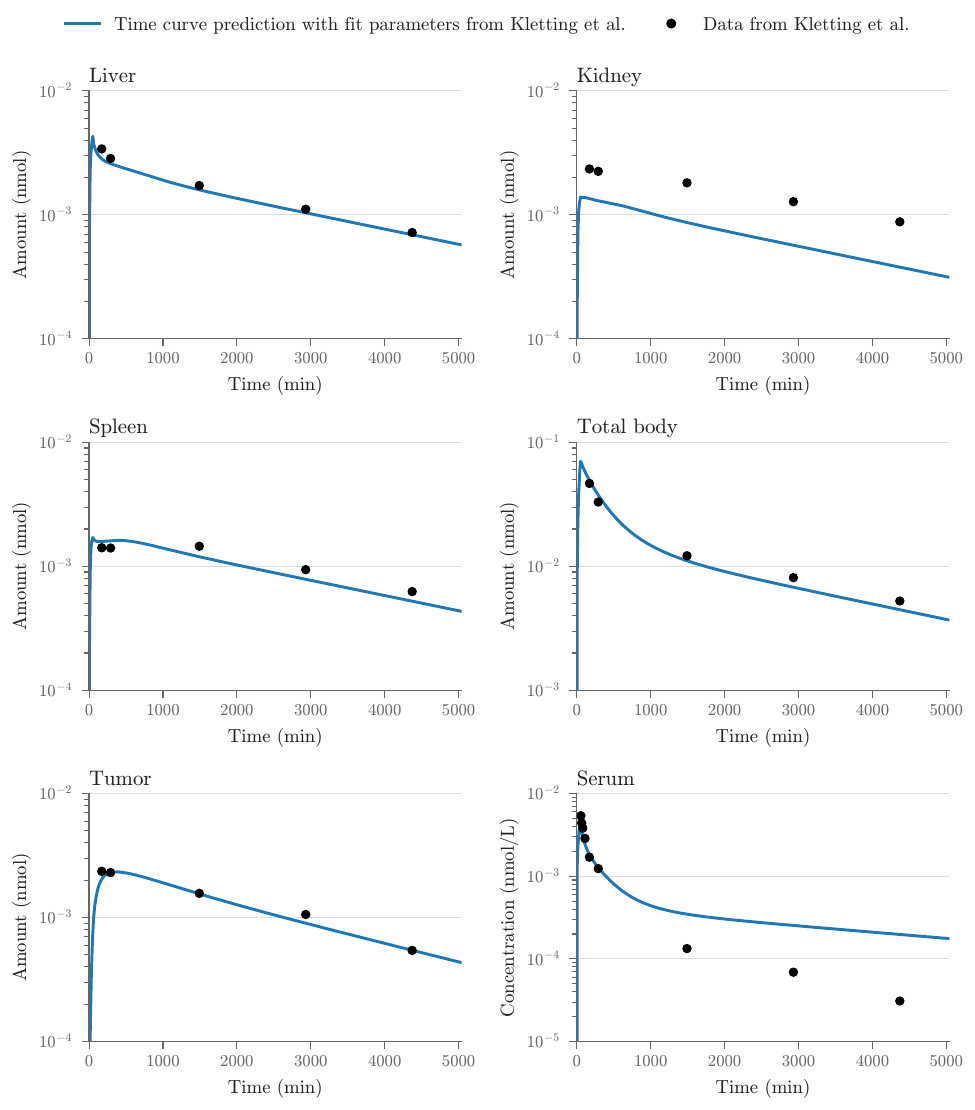}
\caption{N4 (Group~3)}
\label{fig:supp-kletting-params-N4}
\end{subfigure}
\hfill
\begin{subfigure}[t]{0.49\textwidth}
\centering
\includegraphics[width=\linewidth]{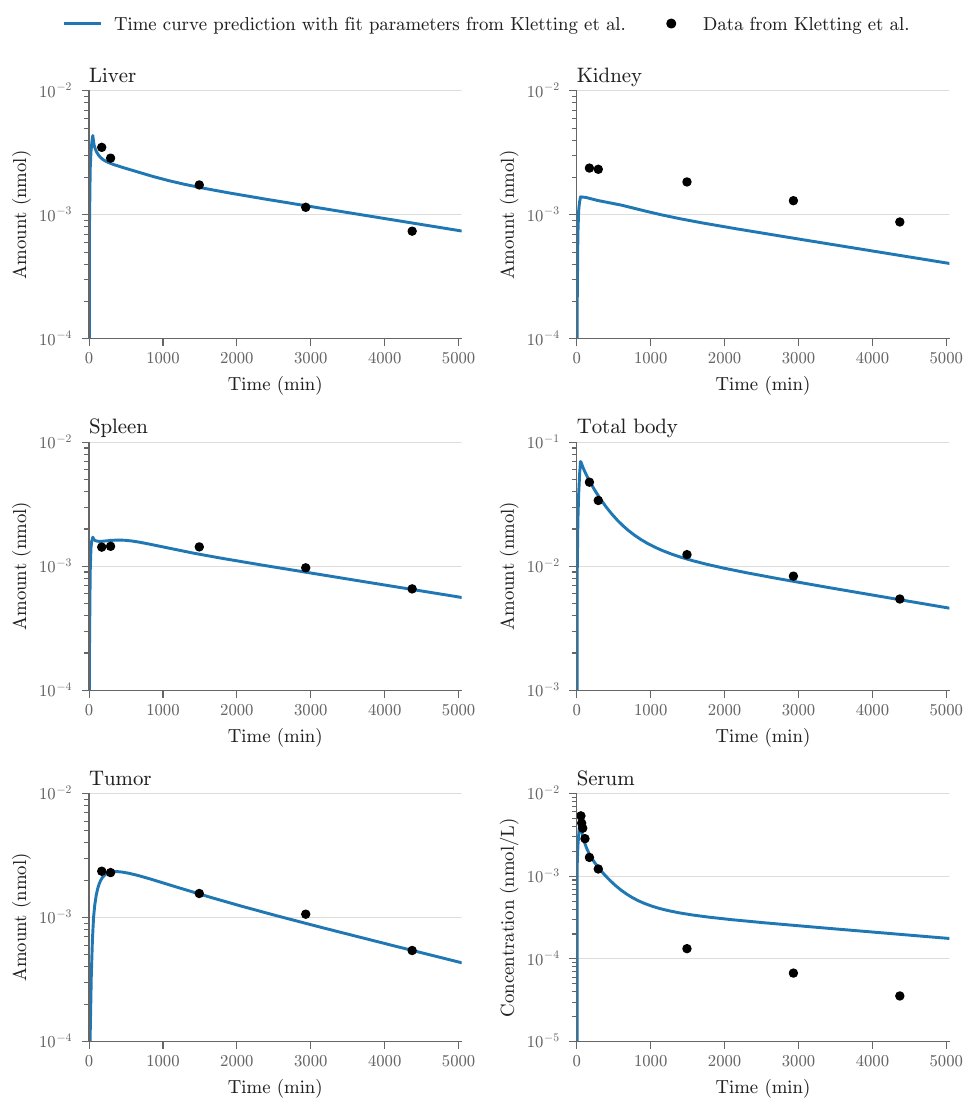}
\caption{N5 (Group~3)}
\label{fig:supp-kletting-params-N5}
\end{subfigure}

\medskip
\begin{subfigure}[t]{0.49\textwidth}
\centering
\includegraphics[width=\linewidth]{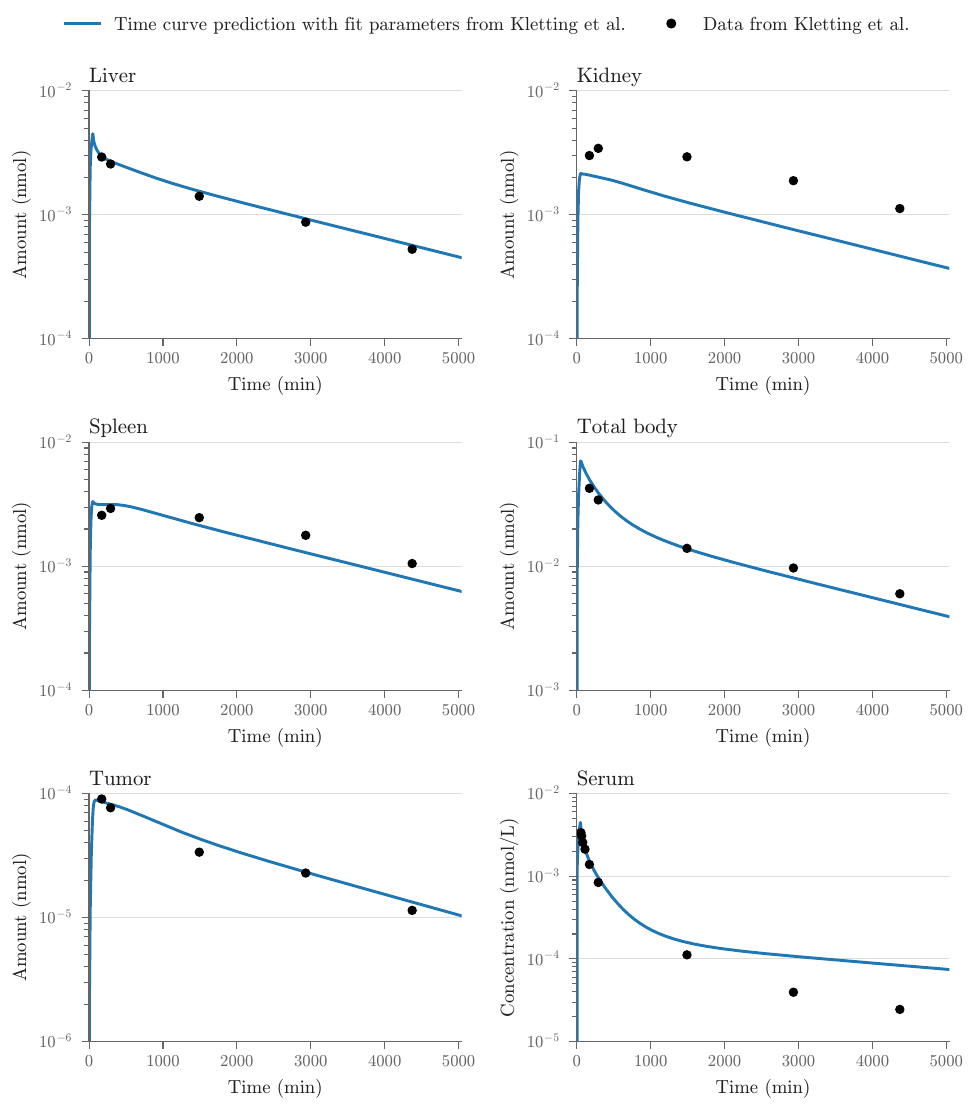}
\caption{N7 (Group~3)}
\label{fig:supp-kletting-params-N7}
\end{subfigure}
\caption{Predictions of our model implementation at Kletting et al.'s fitted parameters (lines), compared with Kletting et al.'s data (points), for the Group~3 datasets (one tumor, no metastasis).}
\label{fig:supp-kletting-params-group3}
\end{figure}

Figures~\ref{fig:supp-kletting-params-groups14}--\ref{fig:supp-kletting-params-group3} compare our model's predictions at Kletting et al.'s fitted parameters with Kletting et al.'s data for each of the 11 datasets, grouped as in Table~\ref{tab:patient_groups} of the main text.

\subsection{Fits to Kletting et al.'s data}
\label{sec:supp-our-fits}
\begin{figure}[htbp]
\centering
\begin{subfigure}[t]{0.49\textwidth}
\centering
\includegraphics[width=\linewidth]{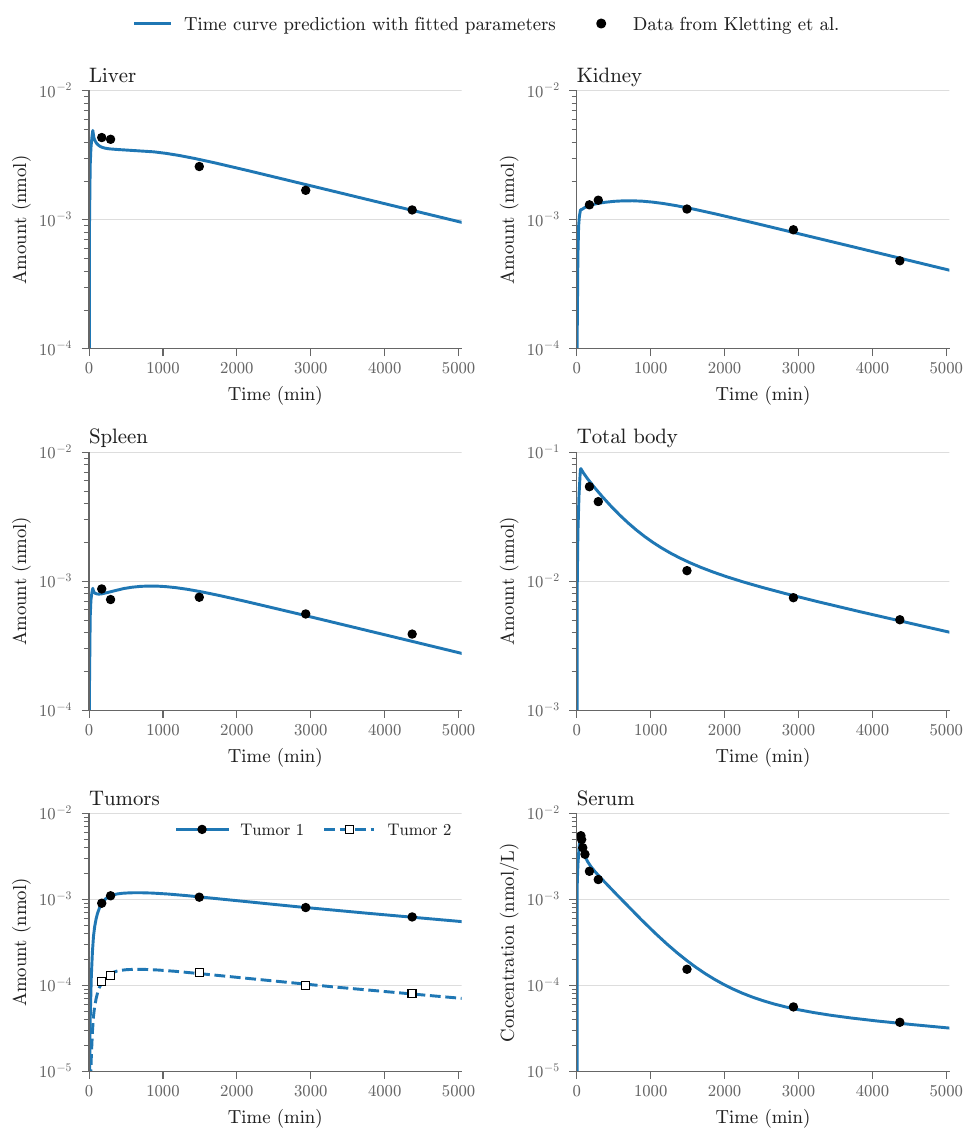}
\caption{N10 (Group~1)}
\label{fig:supp-equal-fit-N10}
\end{subfigure}
\hfill
\begin{subfigure}[t]{0.49\textwidth}
\centering
\includegraphics[width=\linewidth]{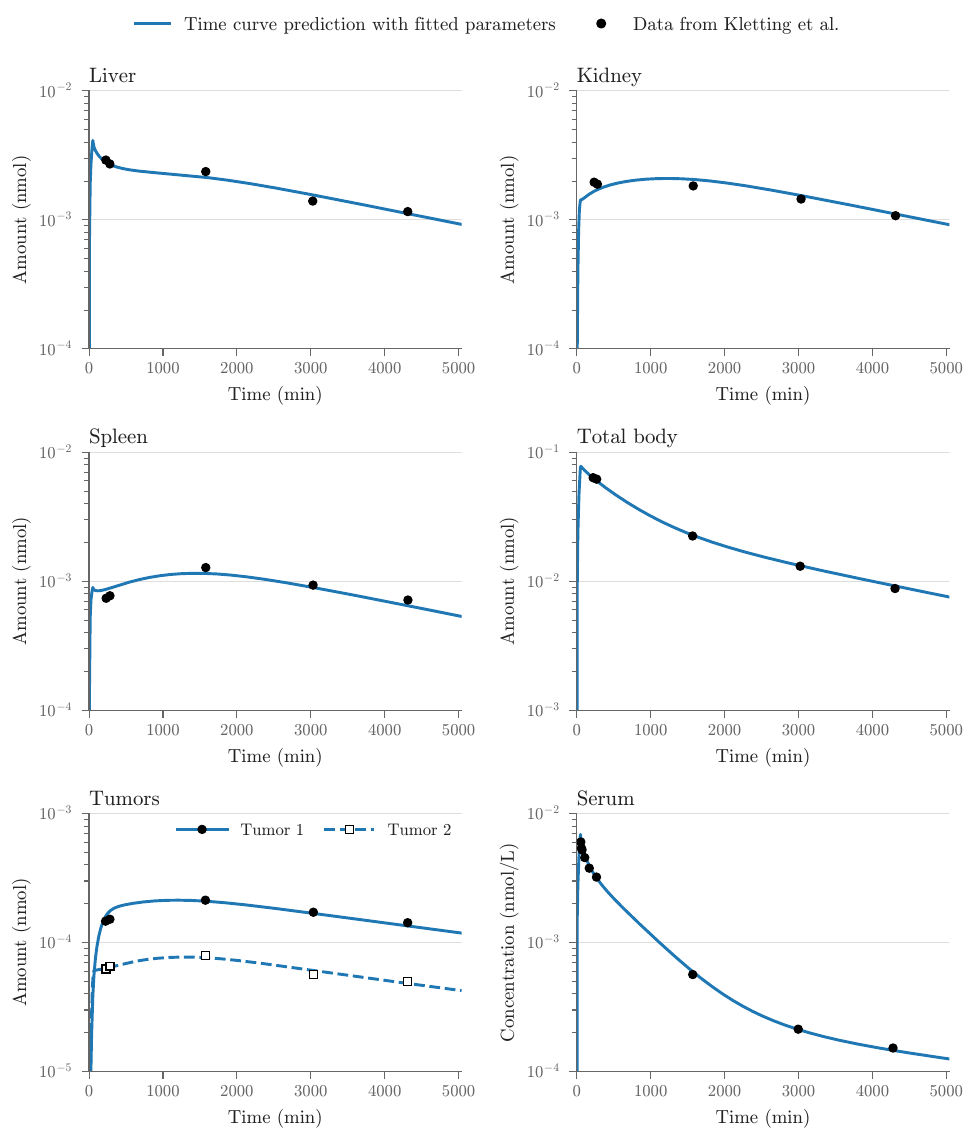}
\caption{N11 (Group~1)}
\label{fig:supp-equal-fit-N11}
\end{subfigure}

\medskip
\begin{subfigure}[t]{0.49\textwidth}
\centering
\includegraphics[width=\linewidth]{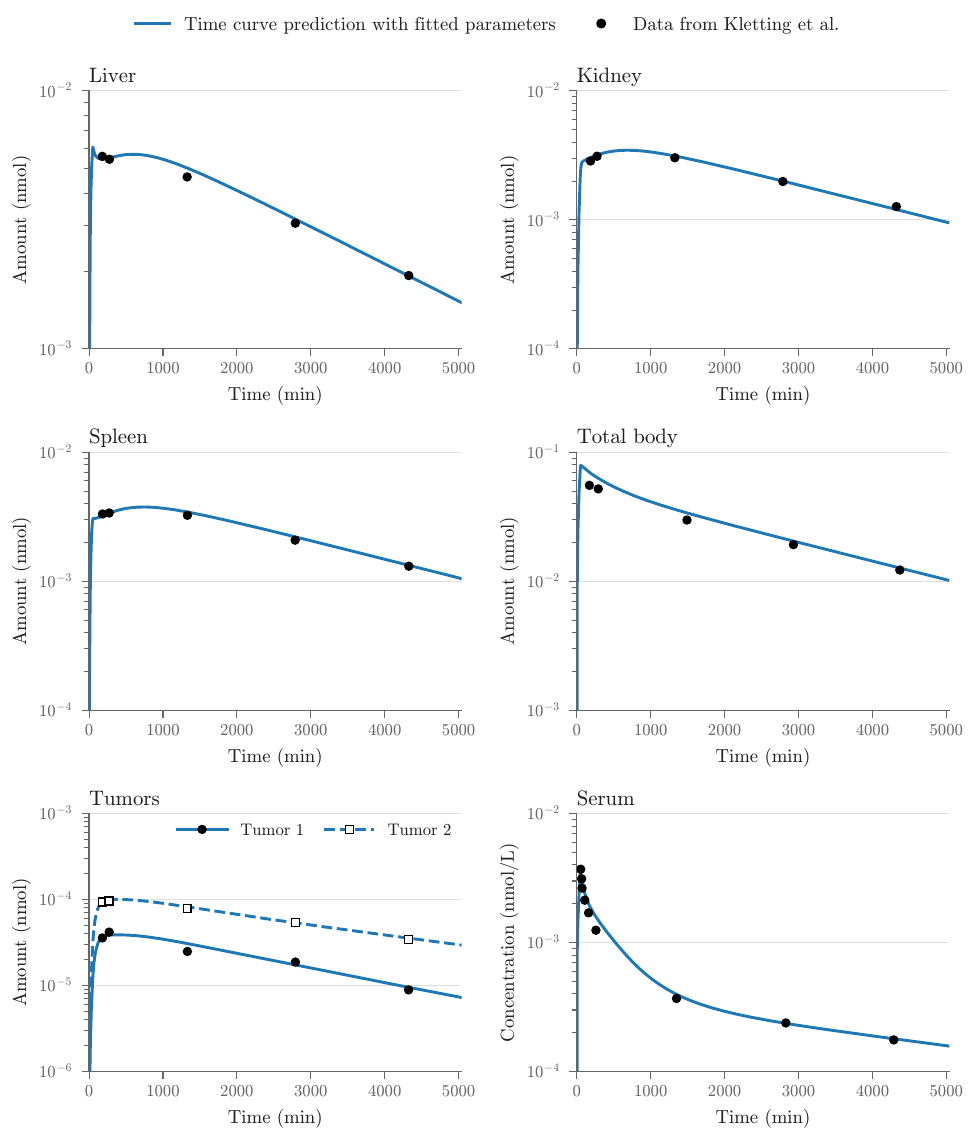}
\caption{N12 (Group~1)}
\label{fig:supp-equal-fit-N12}
\end{subfigure}
\hfill
\begin{subfigure}[t]{0.49\textwidth}
\centering
\includegraphics[width=\linewidth]{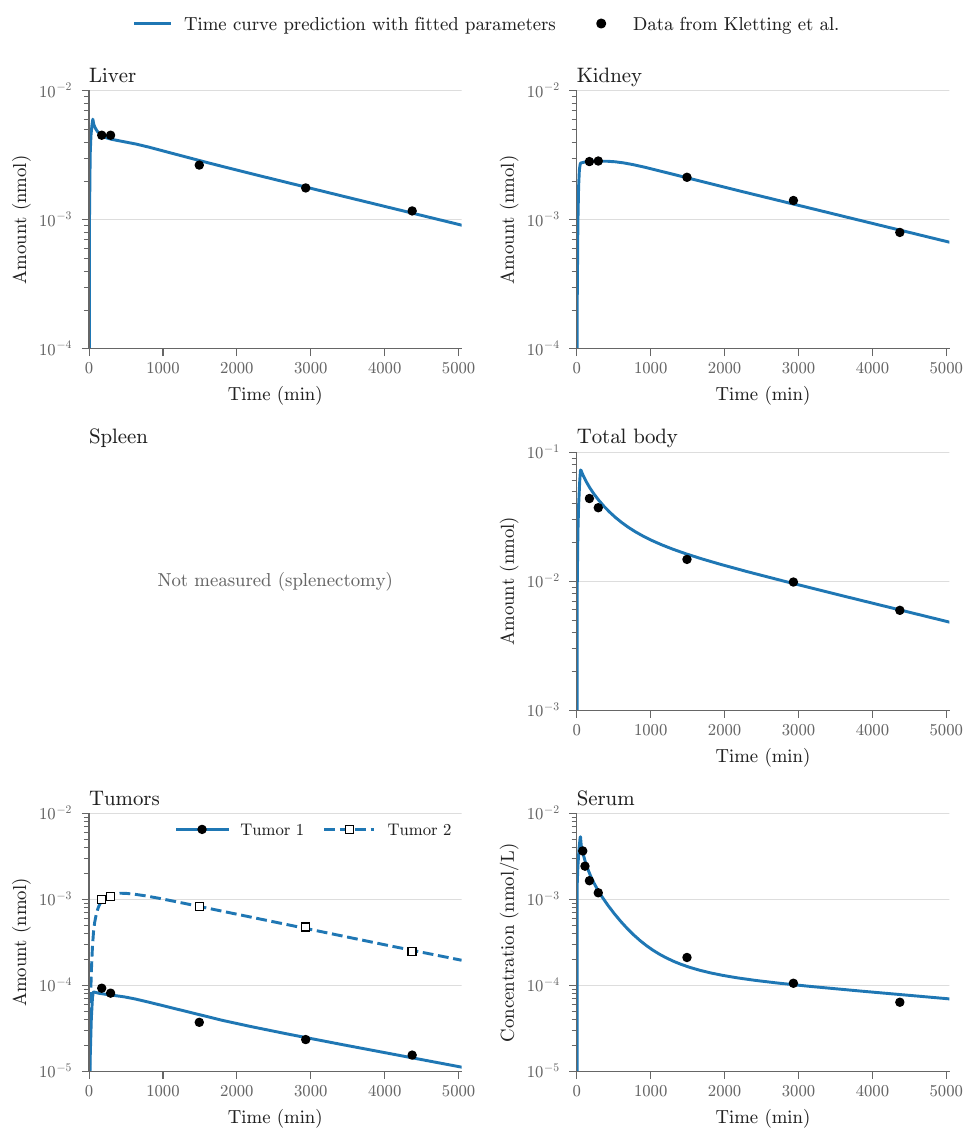}
\caption{N9 (Group~4)}
\label{fig:supp-equal-fit-N9}
\end{subfigure}
\caption{Our model fit to all of Kletting et al.'s data (lines), for the Group~1 datasets (a--c; two tumors and metastasis) and the Group~4 dataset (d; two tumors, metastasis, and no spleen). Black points are Kletting et al.'s data, all fitted at equal precision in log space.}
\label{fig:supp-equal-fit-groups14}
\end{figure}

\begin{figure}[htbp]
\centering
\begin{subfigure}[t]{0.49\textwidth}
\centering
\includegraphics[width=\linewidth]{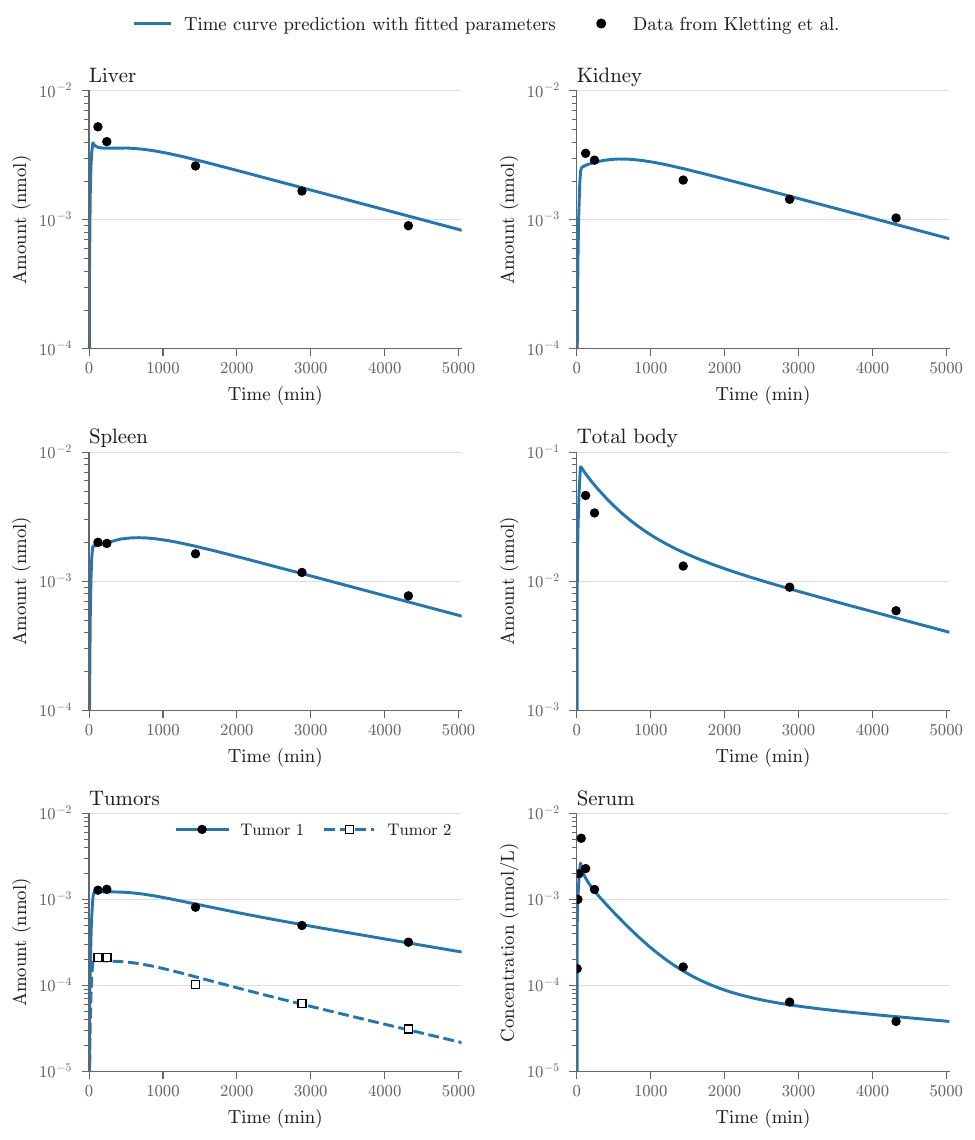}
\caption{N1 (Group~2)}
\label{fig:supp-equal-fit-N1}
\end{subfigure}
\hfill
\begin{subfigure}[t]{0.49\textwidth}
\centering
\includegraphics[width=\linewidth]{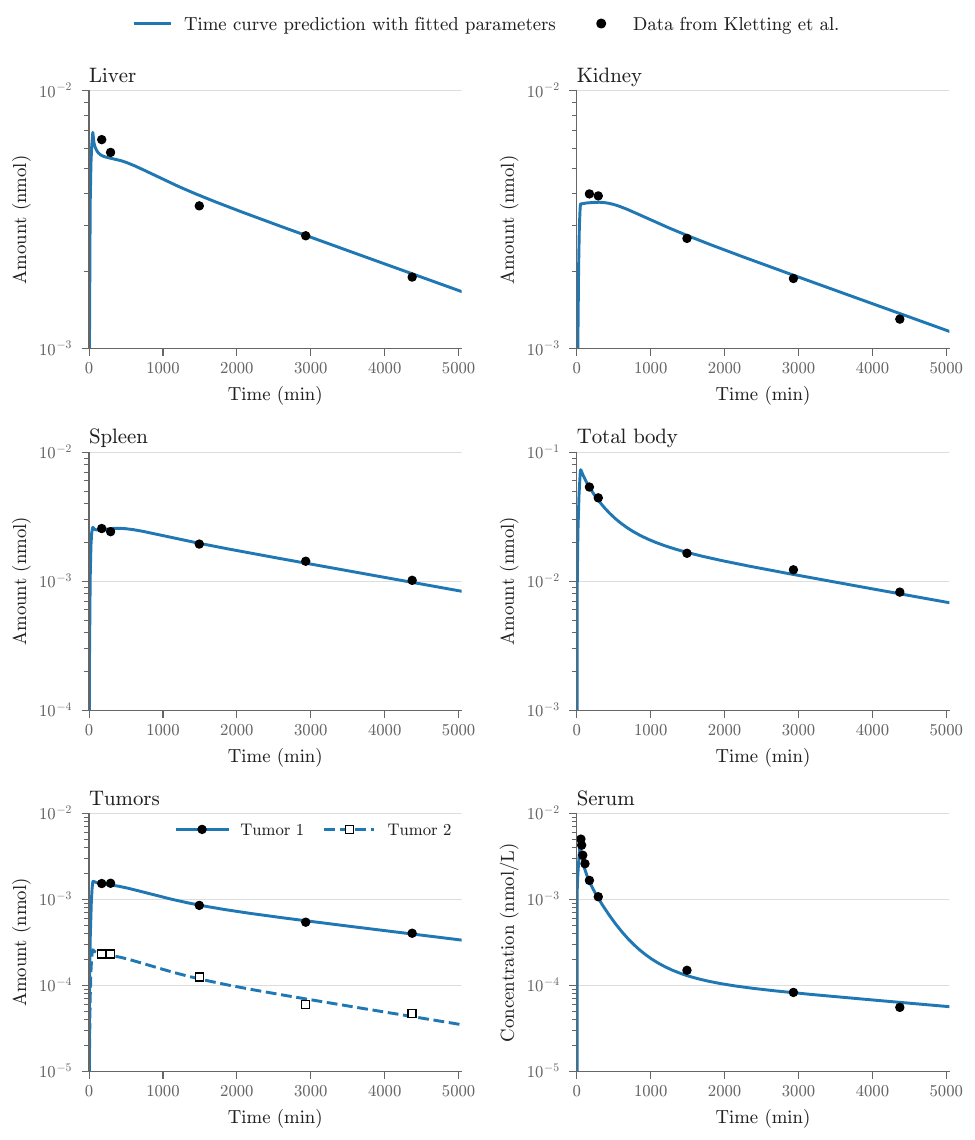}
\caption{N2 (Group~2)}
\label{fig:supp-equal-fit-N2}
\end{subfigure}

\medskip
\begin{subfigure}[t]{0.49\textwidth}
\centering
\includegraphics[width=\linewidth]{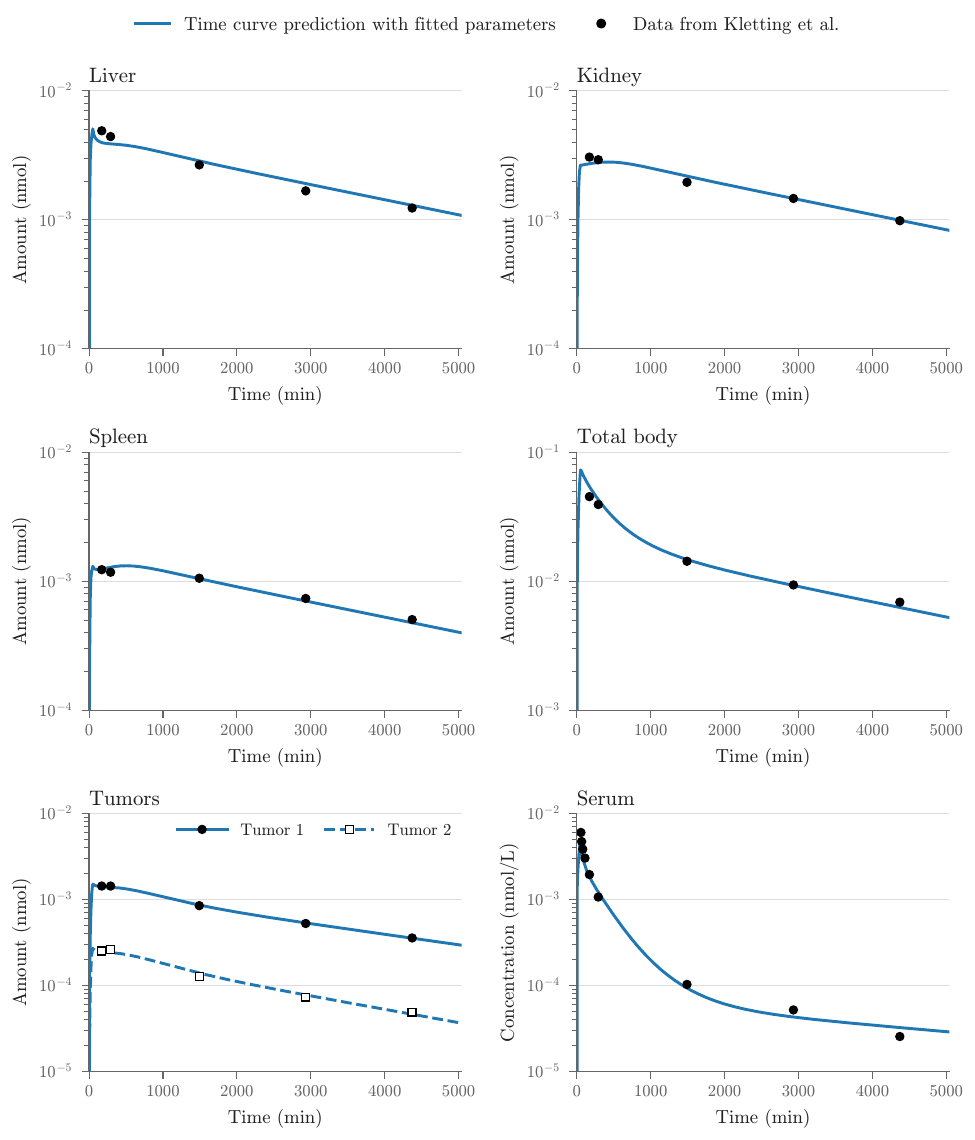}
\caption{N3 (Group~2)}
\label{fig:supp-equal-fit-N3}
\end{subfigure}
\hfill
\begin{subfigure}[t]{0.49\textwidth}
\centering
\includegraphics[width=\linewidth]{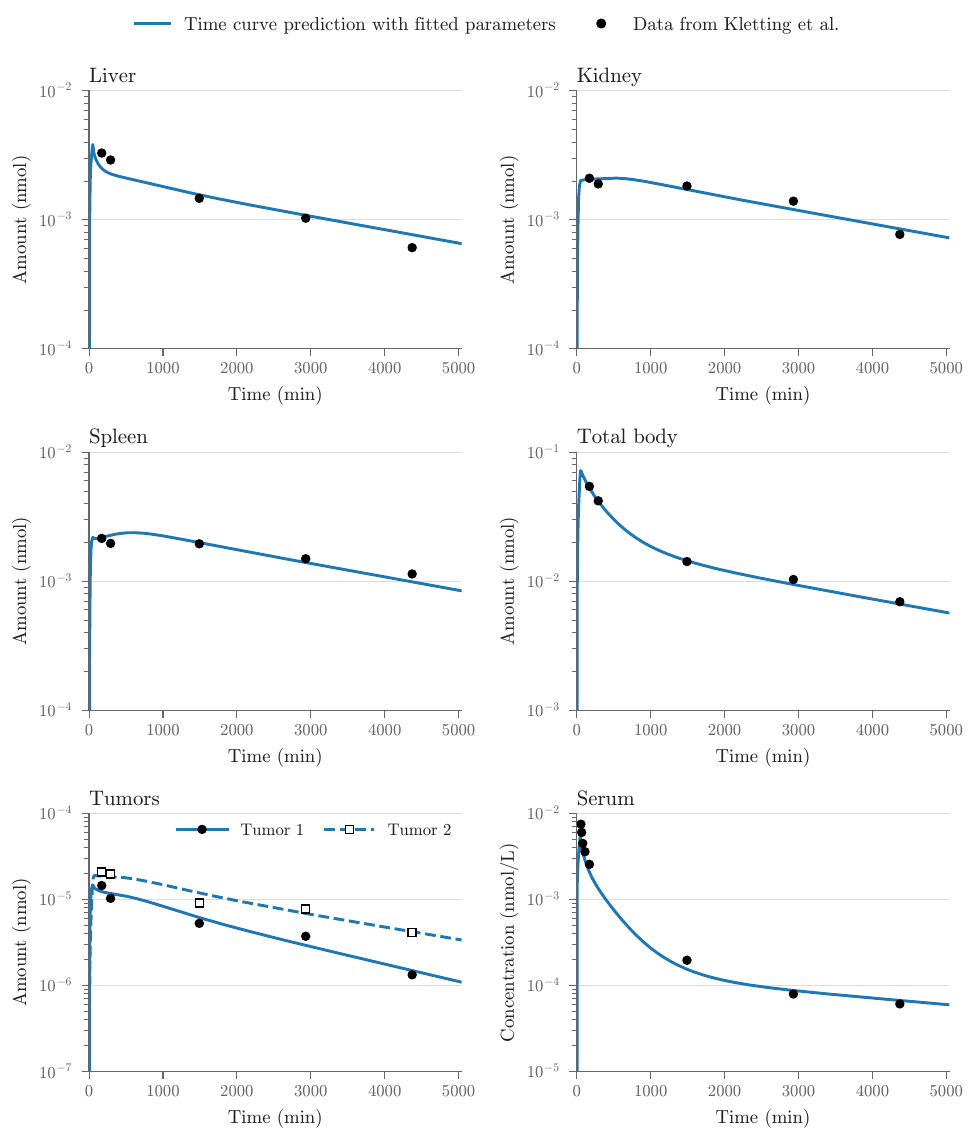}
\caption{N6 (Group~2)}
\label{fig:supp-equal-fit-N6}
\end{subfigure}
\caption{Our model fit to all of Kletting et al.'s data (lines), for the Group~2 datasets (two tumors, no metastasis). Black points are Kletting et al.'s data, all fitted at equal precision in log space.}
\label{fig:supp-equal-fit-group2}
\end{figure}

\begin{figure}[htbp]
\centering
\begin{subfigure}[t]{0.49\textwidth}
\centering
\includegraphics[width=\linewidth]{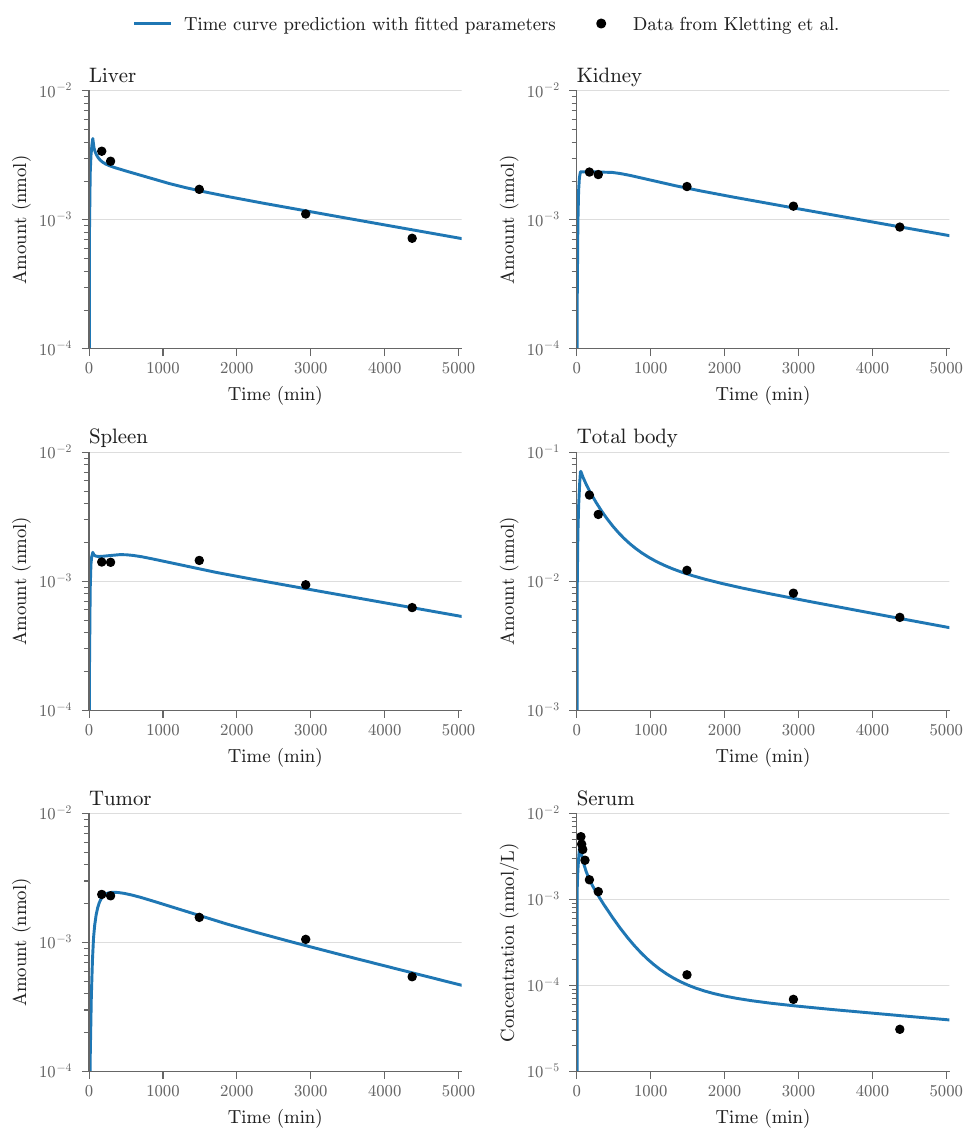}
\caption{N4 (Group~3)}
\label{fig:supp-equal-fit-N4}
\end{subfigure}
\hfill
\begin{subfigure}[t]{0.49\textwidth}
\centering
\includegraphics[width=\linewidth]{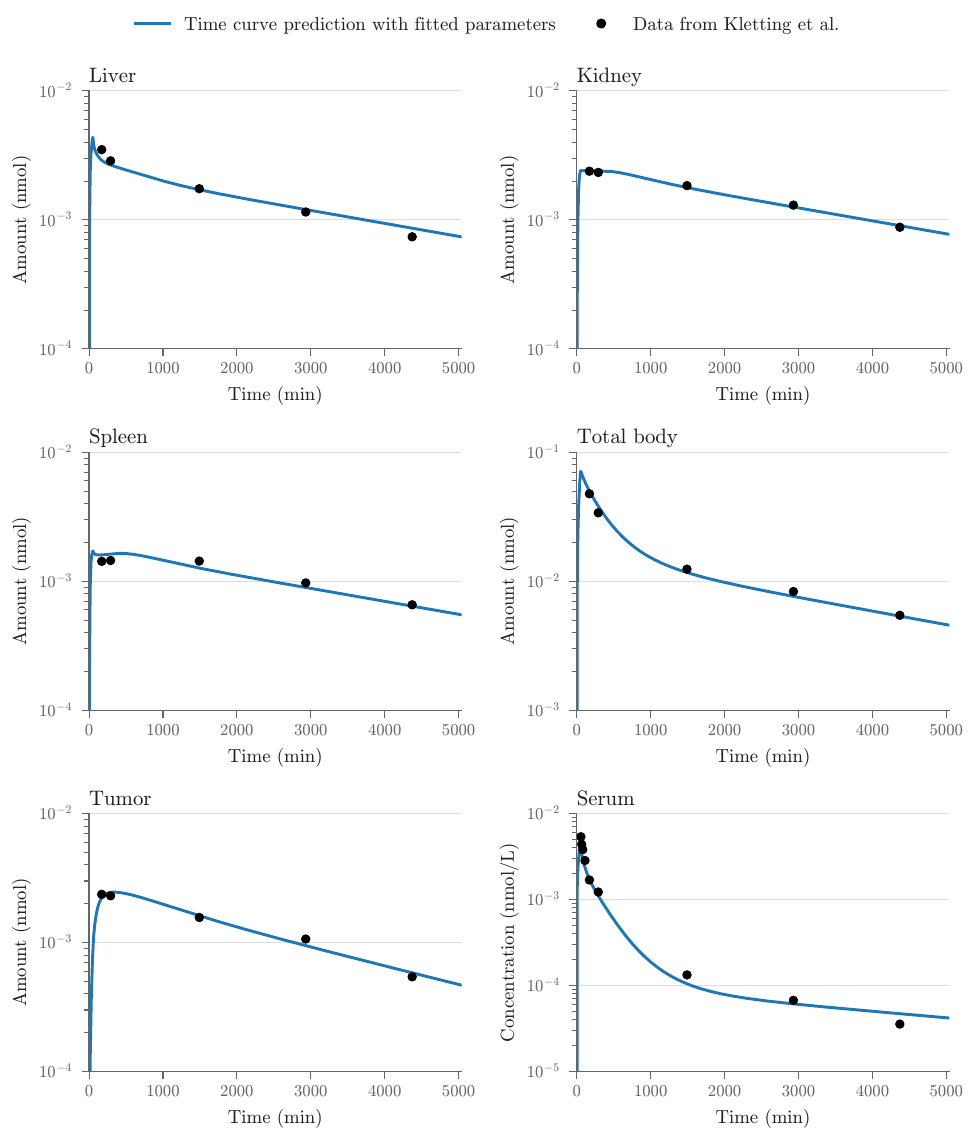}
\caption{N5 (Group~3)}
\label{fig:supp-equal-fit-N5}
\end{subfigure}

\medskip
\begin{subfigure}[t]{0.49\textwidth}
\centering
\includegraphics[width=\linewidth]{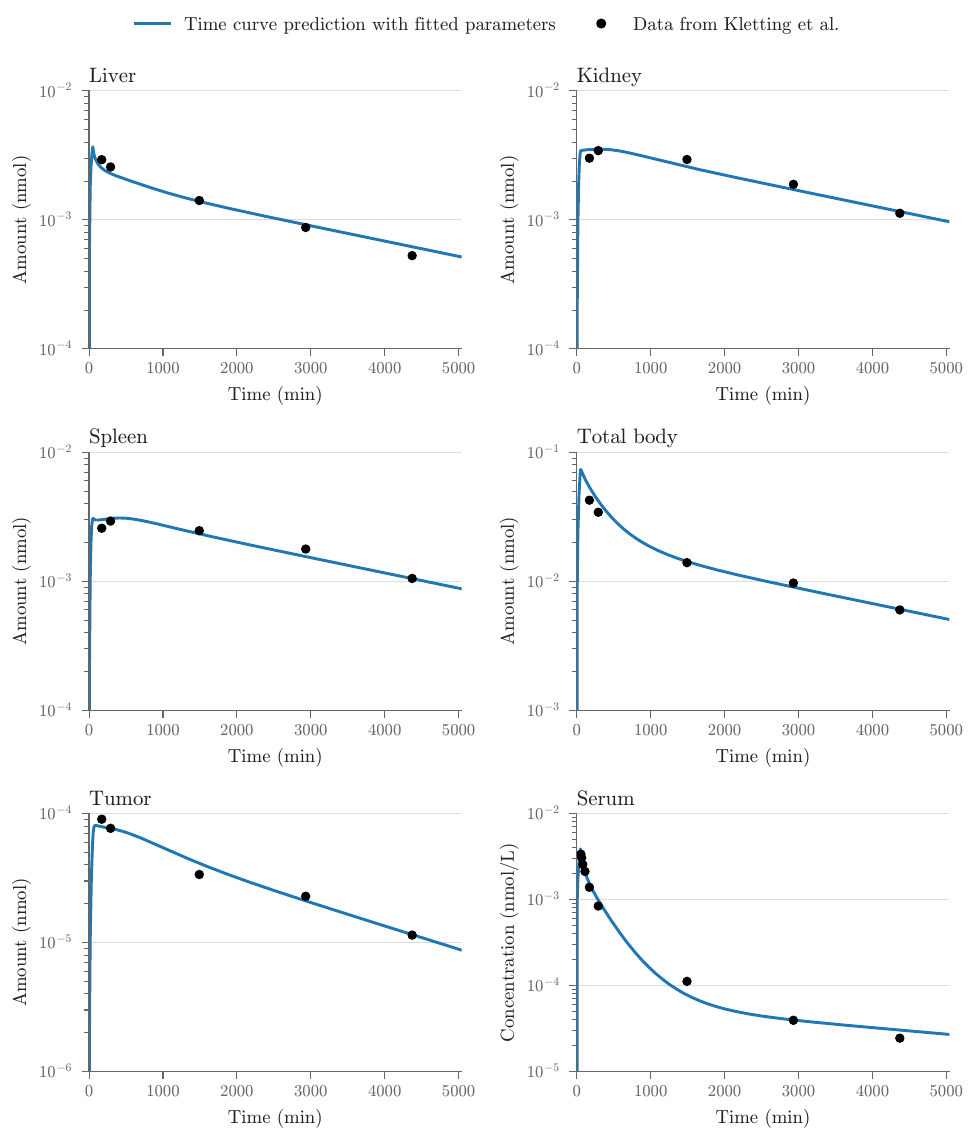}
\caption{N7 (Group~3)}
\label{fig:supp-equal-fit-N7}
\end{subfigure}
\caption{Our model fit to all of Kletting et al.'s data (lines), for the Group~3 datasets (one tumor, no metastasis). Black points are Kletting et al.'s data, all fitted at equal precision in log space.}
\label{fig:supp-equal-fit-group3}
\end{figure}

Figures~\ref{fig:supp-equal-fit-groups14}--\ref{fig:supp-equal-fit-group3} show our model fit to each of the 11 datasets, with every recorded measurement weighted equally in log space (i.e., equal relative precision).

\FloatBarrier

\section{Patient inputs and representative parameters}
\label{sec:supp-parameters}
The information-matching design must be computed before any patient is measured, so each group's FIMs are evaluated at a single representative parameter set and a single set of representative patient inputs.
Population reference values for most of these quantities are not available for this model, so we instead used rounded averages of the per-patient fits and patient characteristics reported by Kletting et al.~\cite{kletting2016optimized}.
Parameters of compartments a group lacks are set to numerical zero ($10^{-5}$), which removes the compartment from the dynamics without making the log parameterization singular.

\textit{Fit parameters.}
Table~\ref{tab:supp-representative-params} lists the representative values of the 13 fit parameters.
Receptor densities, release rates, and the serum-protein binding rate are rounded averages of Kletting et al.'s per-patient fits, with values that are effectively zero in their fits raised so that they remain visible to the gradient.
Tumor blood perfusion was set midway between the literature value and the 10-fold-reduced value also considered by Kletting et al.
For groups 1 and 4, which are expected to have metastasized cancer, $V_{\mathrm{TURE,total}}$ was set to a representative nonzero value of 0.2~L.

\begin{table}[htbp]
\centering
\caption{Representative fit-parameter values at which each group's data query and prediction query FIMs are evaluated. Units are as in Kletting et al. Entries of $10^{-5}$ mark compartments the group lacks; these parameters have zero sensitivity and are removed from the analysis (Sec.~\ref{sec:supp-oed-setup}).}
\label{tab:supp-representative-params}
\begin{tabular}{l c c c c}
\toprule
Parameter & Group 1 & Group 2 & Group 3 & Group 4 \\
\midrule
$R_{\mathrm{K}}$ & 6.0 & 6.0 & 6.0 & 6.0 \\
$R_{\mathrm{S}}$ & 10 & 10 & 10 & $10^{-5}$ \\
$R_{\mathrm{L}}$ & 1.2 & 1.2 & 1.2 & 1.2 \\
$R_{\mathrm{TU1}}$ & 15 & 15 & 15 & 15 \\
$R_{\mathrm{TU2}}$ & 15 & 15 & $10^{-5}$ & 15 \\
$R_{\mathrm{REST}}$ & 0.5 & 0.5 & 0.5 & 0.5 \\
$\lambda_{\mathrm{TU1}}$ & $10^{-4}$ & $10^{-4}$ & $10^{-4}$ & $10^{-4}$ \\
$\lambda_{\mathrm{TU2}}$ & $10^{-4}$ & $10^{-4}$ & $10^{-5}$ & $10^{-4}$ \\
$\lambda_{\mathrm{NT}}$ & $1.1\times10^{-4}$ & $1.1\times10^{-4}$ & $1.1\times10^{-4}$ & $1.1\times10^{-4}$ \\
$k_{\mathrm{PR}}$ & $10^{-3}$ & $10^{-3}$ & $10^{-3}$ & $10^{-3}$ \\
$f_{\mathrm{TU1}}$ & 0.5 & 0.5 & 0.5 & 0.5 \\
$f_{\mathrm{TU2}}$ & 0.5 & 0.5 & $10^{-5}$ & 0.5 \\
$V_{\mathrm{TURE,total}}$ (L) & 0.2 & $10^{-5}$ & $10^{-5}$ & 0.2 \\
\bottomrule
\end{tabular}
\end{table}

\textit{Patient inputs.}
Table~\ref{tab:supp-representative-inputs} lists the representative patient inputs.
For groups 1--3, BSA, GFR, and liver, spleen, and kidney volumes are rounded averages over the Kletting et al.\ cohort, and tumor volumes are representative values of 40~mL and 20~mL; the groups differ only in cancer type and in which compartments are present.
Group 4 consists of a single dataset (N9), so its inputs are that patient's reported values.
Body weight is the 71~kg reference value used throughout the model, and hematocrit takes the sex-specific values of Sec.~\ref{sec:supp-model}.
The data query FIMs use the diagnostic administration of $^{111}$In-DOTATATE (0.0811~nmol labeled and 74.92~nmol unlabeled peptide), and the prediction query FIMs use the therapeutic administration of $^{90}$Y-DOTATATE (2.82~nmol labeled and 84.18~nmol unlabeled peptide).

\begin{table}[htbp]
\centering
\caption{Representative patient inputs at which each group's FIMs are evaluated.}
\label{tab:supp-representative-inputs}
\begin{tabular}{l c c c c}
\toprule
Input & Group 1 & Group 2 & Group 3 & Group 4 \\
\midrule
Sex & Male & Male & Male & Female \\
Cancer type & NET & Meningioma & Meningioma & NET \\
Body weight (kg) & 71 & 71 & 71 & 71 \\
BSA (m$^2$) & 1.9 & 1.9 & 1.9 & 1.81 \\
Hematocrit & 0.43 & 0.43 & 0.43 & 0.38 \\
GFR (L/min) & 0.09 & 0.09 & 0.09 & 0.092 \\
Tumor 1 volume (mL) & 40 & 40 & 40 & 4 \\
Tumor 2 volume (mL) & 20 & 20 & 0 & 30 \\
Liver volume (mL) & 1800 & 1800 & 1800 & 1897 \\
Spleen volume (mL) & 170 & 170 & 170 & 0 \\
Kidney volume (mL) & 180 & 180 & 180 & 156 \\
\bottomrule
\end{tabular}
\end{table}

\section{QoI and OED setup}
\label{sec:supp-oed-setup}
\textit{Quantities of interest.} The QoIs are the time-integrated activities (TIAs) of the therapeutic $^{90}$Y-DOTATATE administration in the kidney, tumor~1, tumor~2, metastasized cancer (tumor rest), and red marrow.
They are predicted under therapeutic dosing (2.82~nmol labeled and 84.18~nmol unlabeled peptide, decay rate $1.8\times10^{-4}$~min$^{-1}$) and integrated to 38{,}520~min, about ten half-lives of $^{90}$Y. A group is not asked to predict a QoI its physiology lacks: group~2 has no tumor-rest QoI, and group~3 has neither tumor-2 nor tumor-rest QoIs.

\textit{Target precision.} Each QoI's target is a 10\% coefficient of variation.
Because predictions are made on a log scale, this is converted to a log-scale standard deviation $\sigma_T = \sqrt{\ln(1 + 0.1^2)} \approx 0.0998$, giving the diagonal target covariance $\Sigma = \sigma_T^{2} I$, i.e.\ target precision $\Sigma^{-1} \approx 100.5\, I$, and the prediction query FIM $\mathcal{J} = J_{\mathbf{g}}^\top \Sigma^{-1} J_{\mathbf{g}}$, where $J_{\mathbf{g}}$ is the Jacobian of the log QoIs with respect to the log parameters.

\textit{Candidate experiments.} Data predictions are log activities (MBq) under the diagnostic $^{111}$In-DOTATATE administration (0.0811~nmol labeled and 74.92~nmol unlabeled peptide, decay rate $1.72\times10^{-4}$~min$^{-1}$), at the nine Kletting et al.\ time points: 5, 15, and 30~min; 1, 2, and 4~h; and 1, 2, and 3~d after the end of the 51-minute infusion.
Serum is a candidate at all nine times; liver, kidney, spleen, tumor~1, tumor~2, and total-body scans are candidates at the last five.
This gives 39 candidates for groups~1 and~2, and 34 for groups~3 (no tumor~2) and~4 (no spleen).
Candidate $m$ contributes the rank-one FIM $\mathcal{I}_m = \mathbf{a}_m \mathbf{a}_m^\top$, where $\mathbf{a}_m$ is the gradient of its log prediction with respect to the 13 log parameters, so a design with weights $w_m = 1/\sigma_m^2$ has FIM $\mathcal{I} = \sum_m w_m \mathcal{I}_m$.
All FIMs are evaluated at each group's representative parameters (Section~\ref{sec:supp-parameters}).

\textit{Reasonable precision.} The \textit{reasonable} problem bounds each weight by that measurement's maximum reasonable precision.
Serum draws are bounded at a 10\% coefficient of variation ($w_m \le 100.5$).
Scans are bounded by counting statistics: a predicted activity of $A_m$~MBq gives a log-scale standard deviation of at least $A_m^{-1/2}$, so $w_m \le A_m$.
The \textit{unreasonable} problem drops these bounds and keeps only $w_m \ge 0$.

\textit{Live parameters.} Parameters belonging to compartments a group lacks (tumor-rest volume for groups~2 and~3, tumor-2 parameters for group~3, spleen receptor density for group~4) have zero sensitivity and are removed before computing achieved precision.

\section{Sloppiness and comparison with FIM-based criteria}
\label{sec:supp-fim-comparison}
We compare information matching with typical FIM-based methods to show the consequences of optimizing to constrain parameters rather than predictions.
We do this from several angles.
First, for each group, we take the number of experiments and total weight budget used by the unreasonable information-matching design, and greedily build a design of the same size and budget using classical A-, D-, and E-optimality instead.
We compare the design's parameter uncertainties with those of information matching, and check whether the design produces a data FIM that dominates the QoI target FIM.
This comparison has three variants: (1) the greedily selected experiments share the total weight budget equally; (2) the same experiments share the budget optimally; and (3) the cardinality requirement is dropped and the weight budget is distributed optimally over all candidate measurements (39 for groups 1 and 2, 34 for groups 3 and 4).

\subsection{Greedy \textit{n}-selection}
\label{sec:supp-fim-greedy}
For each patient group (Table~\ref{tab:fim-groups}), information matching selected a sparse subset of available experiments with an unreasonable precision budget.
We used each of the A-, D-, and E-optimality criteria to greedily select the same number of experiments for each group, and then distributed the same weight budget over the greedily selected measurements.

Each greedy selection starts from an empty design and repeatedly adds the experiment that most improves the criterion at unit weight.
The criteria in Table~\ref{tab:fim-criteria} are not usable until the data FIM is full rank on the live parameters: A- and D-optimality are undefined, and $\lambda_{\min}(\mathcal{I})$ is zero for every candidate.
Until full rank is reached, every criterion therefore scores candidates by the rank of $M$ and then by its log pseudo-determinant, the sum of the logarithms of its nonzero eigenvalues.
Each criterion's own objective applies from that point on.

\begin{table}[htbp]
\centering
\caption{Design size and precision budget matched by the greedy FIM-based designs, taken from each group's unreasonable information-matching solution. ``Experiments'' counts every experiment selected by information matching; ``weight budget'' is the sum of their weights.}
\label{tab:fim-groups}
\begin{tabular}{c l r r}
\toprule
\textbf{Group} & \textbf{Description} & \textbf{Experiments} & \textbf{Weight budget} \\
\midrule
1 & Two tumors, metastasis & 19 & $9.022\times10^{6}$ \\
2 & Two tumors & 12 & $480.0$ \\
3 & One tumor & 9 & $305.5$ \\
4 & Two tumors, metastasis, & 13 & $6.474\times10^{6}$ \\
 & no spleen & & \\
\bottomrule
\end{tabular}
\end{table}

\begin{table}[htbp]
\centering
\caption{FIM-based optimization criteria compared to information matching. Each objective is evaluated on $\mathcal{I} = \sum_m w_m \mathcal{I}_m$, restricted to the group's live parameters (those with nonzero sensitivity; 13, 12, 9, and 12 parameters for Groups 1--4), over weights $w_m \geq 0$ within the total weight budget.}
\label{tab:fim-criteria}
\begin{tabular}{l l l}
\toprule
\textbf{Criterion} & \textbf{Objective} & \textbf{What it targets} \\
\midrule
A-optimality & $\min \operatorname{tr}(\mathcal{I}^{-1})$ & Average parameter variance \\
D-optimality & $\max \log\det \mathcal{I}$ & Confidence ellipsoid volume \\
E-optimality & $\max \lambda_{\min}(\mathcal{I})$ & Least-constrained parameter direction \\
\bottomrule
\end{tabular}
\end{table}

After constructing each selection, we distribute the precision budget in two ways.
We first distribute it uniformly, giving each experiment an equal weight.
We next distribute it over the fixed selection to optimize the given criterion.
We then compare each resulting data FIM with the information-matching data FIM.

\begin{table}[htbp]
\centering
\footnotesize
\setlength{\tabcolsep}{4pt}
\caption{Greedy FIM-based designs compared to information matching, using the experiment counts and weight budgets of Table~\ref{tab:fim-groups}. IM denotes information matching. \textit{Equal} splits the budget uniformly over the greedily selected experiments; \textit{optimal} distributes it over the same experiments to optimize the criterion. $\mathcal{I}$ is the data FIM on the live parameters. $\lambda_{\min}(\mathcal{I}-\mathcal{J})$ is the smallest eigenvalue of the data FIM minus the QoI target FIM on the live parameters; a design dominates $\mathcal{J}$ when it is at least $-10^{-5}$. $^{\dagger}$Equal-split values repeated; with as many rank-one experiments as live parameters, $\det \mathcal{I} \propto \prod_m w_m$, so the equal split is the D-optimal allocation.}
\label{tab:fim-greedy}
\begin{tabular}{c l r r r r}
\toprule
\textbf{Group} & \textbf{Design} & $\operatorname{tr}(\mathcal{I}^{-1})$ & $\max_i\,(\mathcal{I}^{-1})_{ii}$ & $\operatorname{cond}(\mathcal{I})$ & $\lambda_{\min}(\mathcal{I}-\mathcal{J})$ \\
\midrule
1 & IM & $0.167$ & $0.102$ & $4.8\times10^{4}$ & $-9.6\times10^{-6}$ \\
 & A, equal & $0.0812$ & $0.0447$ & $8.8\times10^{4}$ & $-72.4$ \\
 & A, optimal & $0.0415$ & $0.0201$ & $4.4\times10^{4}$ & $-46.3$ \\
 & D, equal & $0.148$ & $0.113$ & $2.2\times10^{5}$ & $-86.3$ \\
 & D, optimal & $0.120$ & $0.0924$ & $2.0\times10^{5}$ & $-84.7$ \\
 & E, equal & $0.0813$ & $0.0423$ & $6.5\times10^{4}$ & $-71.3$ \\
 & E, optimal & $0.0451$ & $0.0154$ & $2.6\times10^{4}$ & $-31.6$ \\
\midrule
2 & IM & $586$ & $283$ & $5.5\times10^{4}$ & $-9.1\times10^{-7}$ \\
 & A, equal & $363$ & $182$ & $2.3\times10^{4}$ & $-85.2$ \\
 & A, optimal & $177$ & $86.2$ & $2.0\times10^{4}$ & $-127.4$ \\
 & D, equal & $363$ & $182$ & $2.3\times10^{4}$ & $-85.2$ \\
 & D, optimal$^{\dagger}$ & $363$ & $182$ & $2.3\times10^{4}$ & $-85.2$ \\
 & E, equal & $363$ & $182$ & $2.3\times10^{4}$ & $-85.2$ \\
 & E, optimal & $181$ & $86.3$ & $2.0\times10^{4}$ & $-127.2$ \\
\midrule
3 & IM & $322$ & $290$ & $5.3\times10^{4}$ & $1.4\times10^{-8}$ \\
 & A, equal & $213$ & $211$ & $2.2\times10^{4}$ & $-92.0$ \\
 & A, optimal & $77.0$ & $72.4$ & $1.9\times10^{4}$ & $-127.3$ \\
 & D, equal & $213$ & $211$ & $2.2\times10^{4}$ & $-92.0$ \\
 & D, optimal$^{\dagger}$ & $213$ & $211$ & $2.2\times10^{4}$ & $-92.0$ \\
 & E, equal & $213$ & $211$ & $2.2\times10^{4}$ & $-92.0$ \\
 & E, optimal & $82.1$ & $71.4$ & $1.9\times10^{4}$ & $-128.9$ \\
\midrule
4 & IM & $1.28$ & $1.09$ & $2.4\times10^{5}$ & $-7.6\times10^{-6}$ \\
 & A, equal & $0.0957$ & $0.0563$ & $9.3\times10^{4}$ & $-77.6$ \\
 & A, optimal & $0.0534$ & $0.0232$ & $4.4\times10^{4}$ & $-51.8$ \\
 & D, equal & $0.142$ & $0.101$ & $1.6\times10^{5}$ & $-85.7$ \\
 & D, optimal & $0.137$ & $0.0995$ & $1.7\times10^{5}$ & $-85.4$ \\
 & E, equal & $0.0957$ & $0.0563$ & $9.3\times10^{4}$ & $-77.6$ \\
 & E, optimal & $0.0561$ & $0.0193$ & $3.2\times10^{4}$ & $-43.5$ \\
\bottomrule
\end{tabular}
\end{table}

Greedy selection reduced average parameter variance, $\operatorname{tr}(\mathcal{I}^{-1})$, more than information matching in every group, even with the budget split equally, but no design dominated the QoI FIM.
The reduction is not uniform across every parameter: in group 1 the equal-split D-optimal design has a larger maximum parameter variance than information matching ($0.113$ versus $0.102$).
In groups 2 and 3, where the number of experiments equals the number of live parameters, full rank is reached only at the final selection, so all three criteria selected the same experiments and differ only in weight allocation.

\begin{figure}[htbp]
\centering
\includegraphics[width=\linewidth]{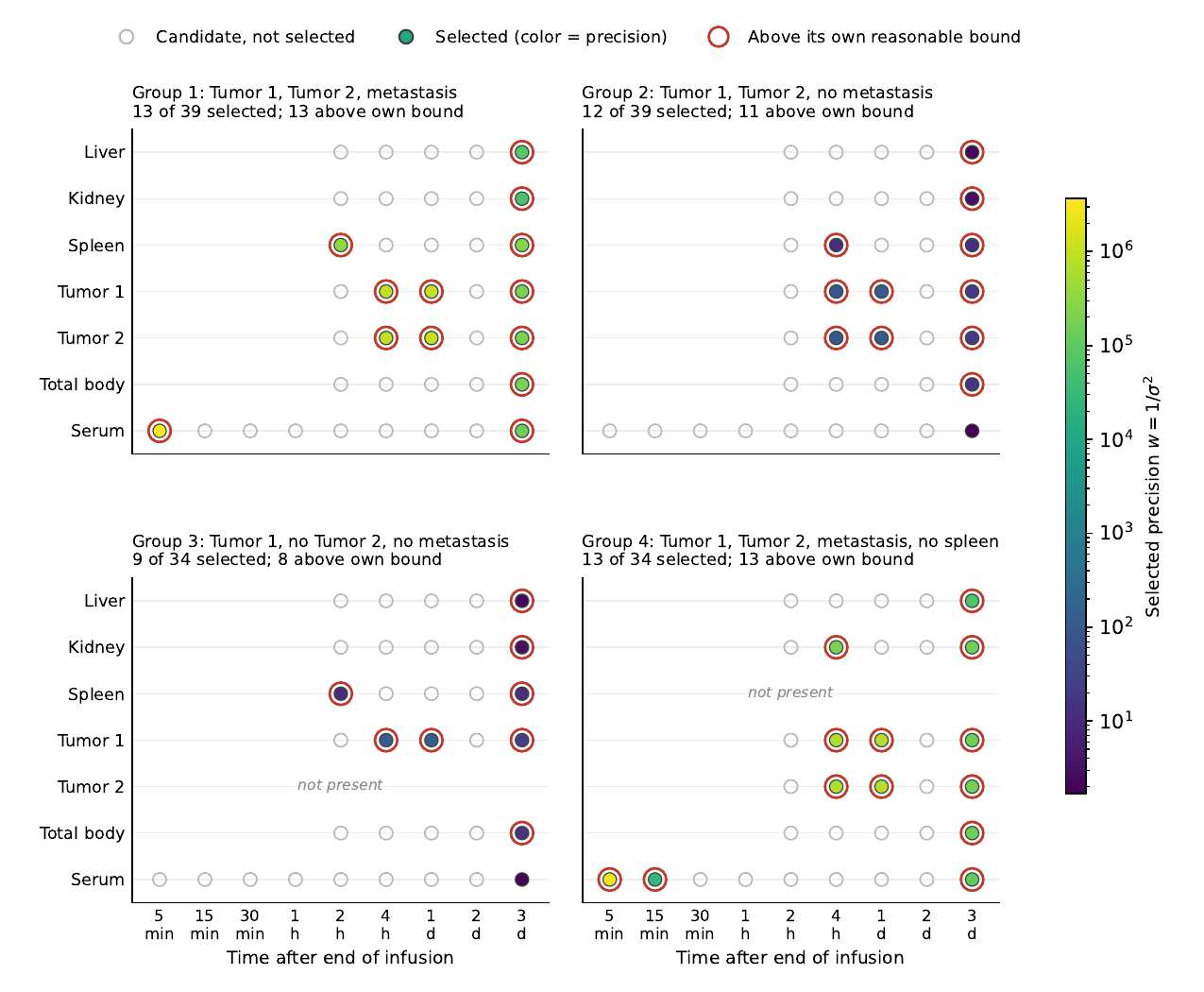}
\caption{Experiments selected by the greedy A-optimal design with optimal weights (Table~\ref{tab:fim-greedy}), drawn as in Figure~\ref{fig:supp-unreasonable-selection}. Experiments carrying less than $10^{-6}$ of the design's total weight are omitted.}
\label{fig:supp-alphabet-A-selection}
\end{figure}

\begin{figure}[htbp]
\centering
\includegraphics[width=\linewidth]{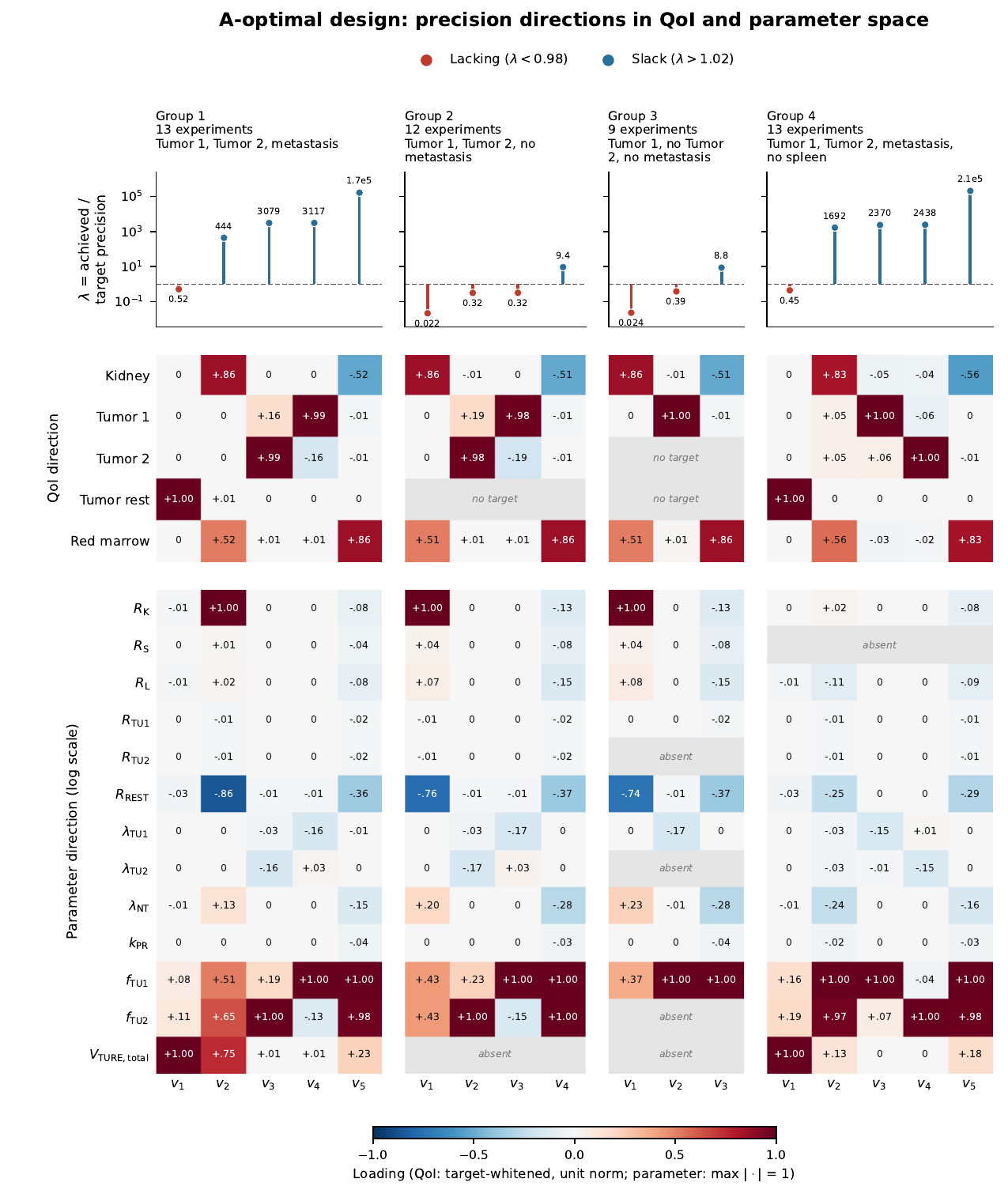}
\caption{QoI and parameter precision directions for the greedy A-optimal design with optimal weights, drawn as in Figure~\ref{fig:directions-H}. The design falls short of target precision in every group: along Tumor rest ($V_{\mathrm{TURE,total}}$) in groups 1 and 4 ($\lambda_{\min} = 0.52$ and $0.45$), and along a Kidney--Red marrow direction and the tumor QoIs in groups 2 and 3 ($\lambda_{\min} = 0.022$ and $0.024$).}
\label{fig:supp-alphabet-A-directions}
\end{figure}

\begin{figure}[htbp]
\centering
\includegraphics[width=\linewidth]{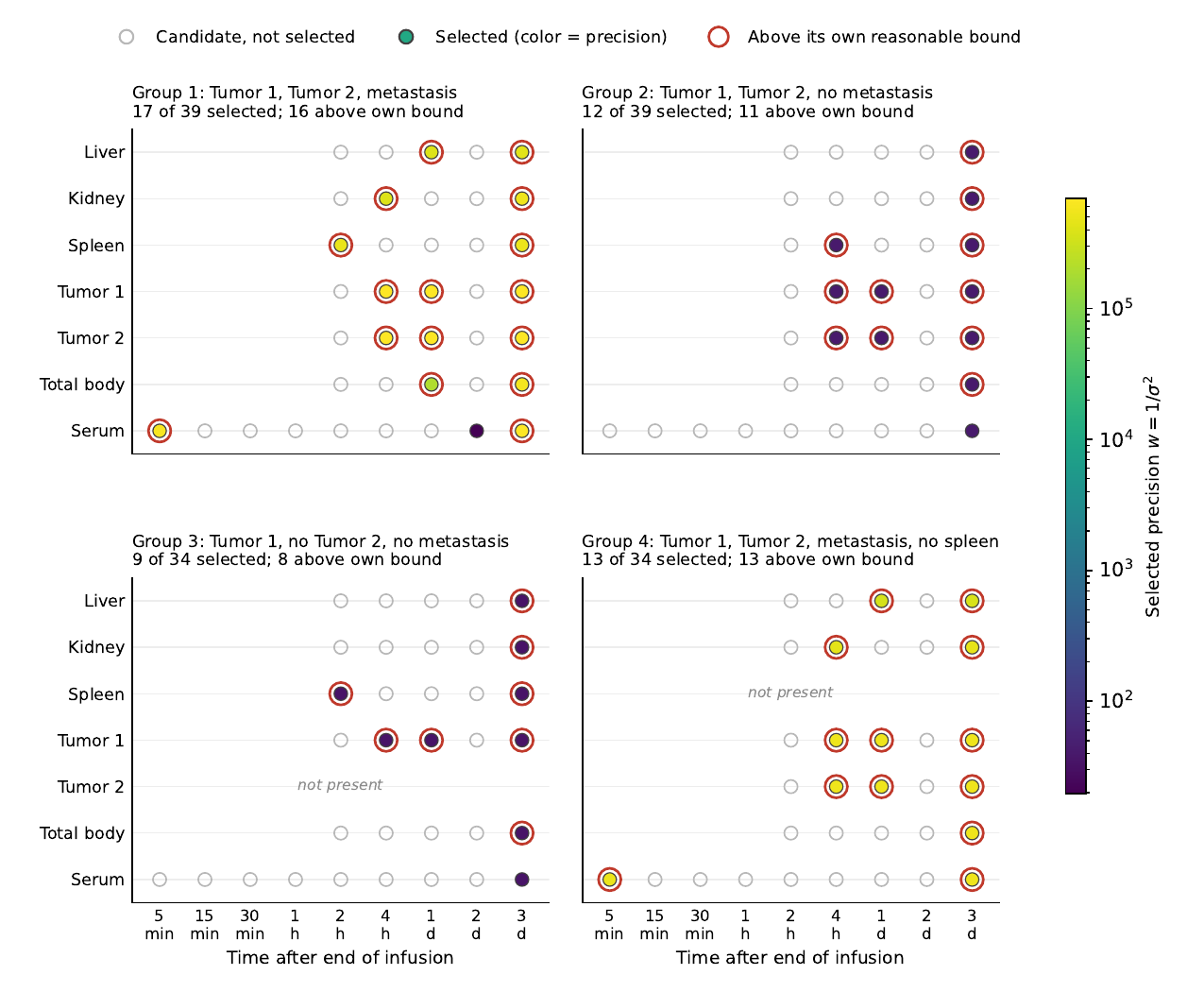}
\caption{Experiments selected by the greedy D-optimal design with optimal weights (Table~\ref{tab:fim-greedy}), drawn as in Figure~\ref{fig:supp-unreasonable-selection}. Experiments carrying less than $10^{-6}$ of the design's total weight are omitted.}
\label{fig:supp-alphabet-D-selection}
\end{figure}

\begin{figure}[htbp]
\centering
\includegraphics[width=\linewidth]{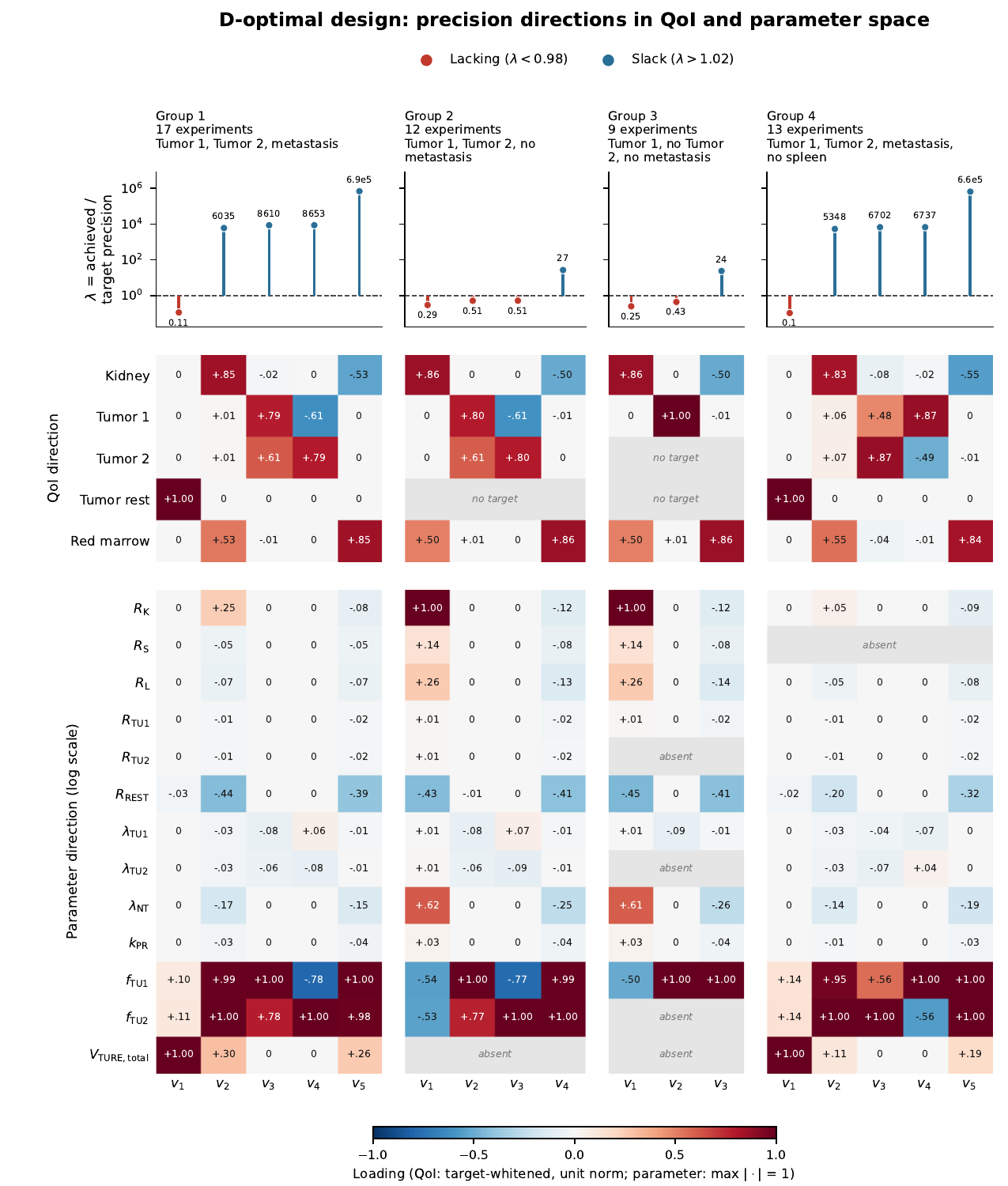}
\caption{QoI and parameter precision directions for the greedy D-optimal design with optimal weights, drawn as in Figure~\ref{fig:directions-H}. The design falls short of target precision in every group: along Tumor rest in groups 1 and 4 ($\lambda_{\min} = 0.11$ and $0.10$), and along a Kidney--Red marrow direction and the tumor QoIs in groups 2 and 3 ($\lambda_{\min} = 0.29$ and $0.25$).}
\label{fig:supp-alphabet-D-directions}
\end{figure}

\begin{figure}[htbp]
\centering
\includegraphics[width=\linewidth]{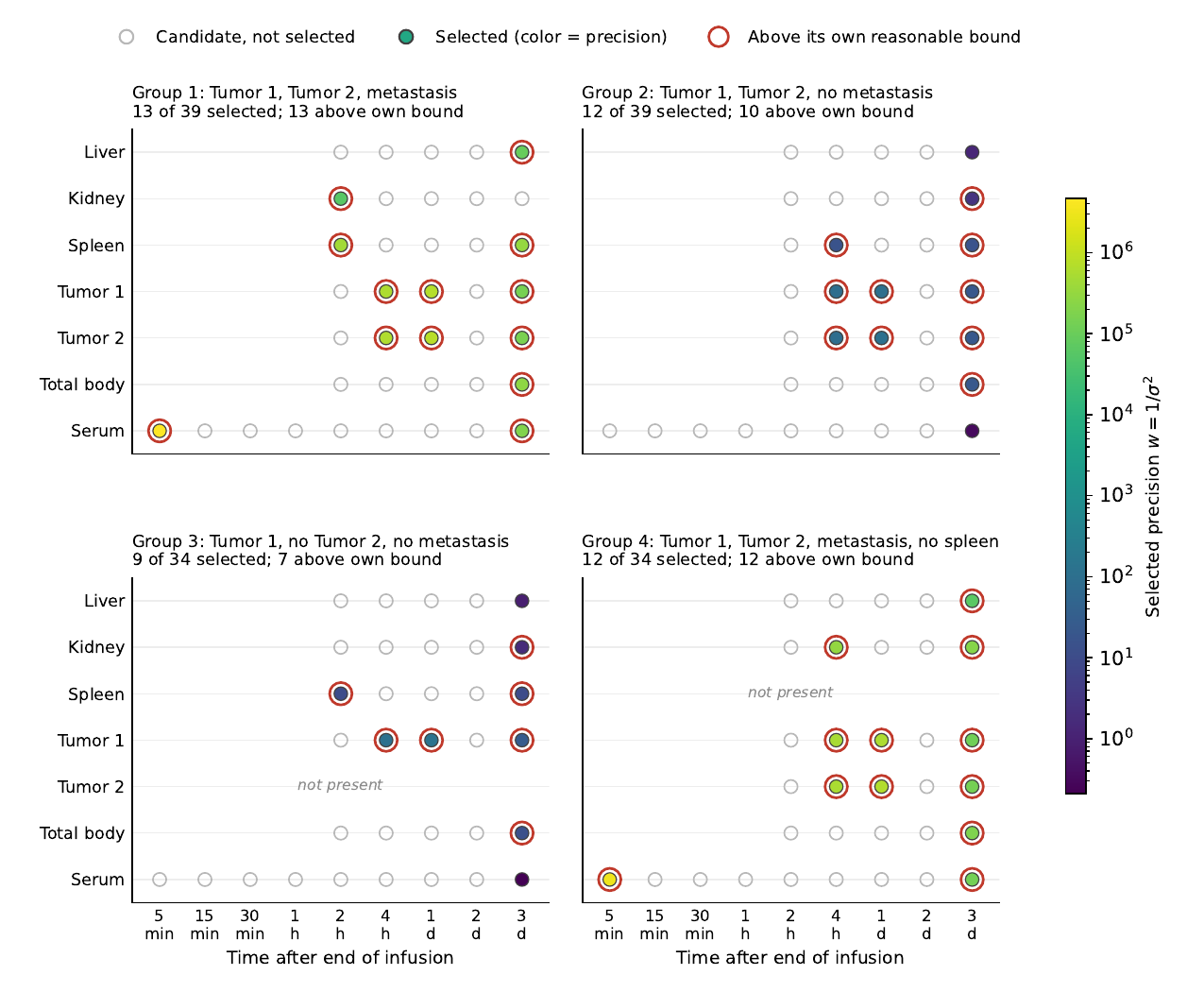}
\caption{Experiments selected by the greedy E-optimal design with optimal weights (Table~\ref{tab:fim-greedy}), drawn as in Figure~\ref{fig:supp-unreasonable-selection}. Experiments carrying less than $10^{-6}$ of the design's total weight are omitted.}
\label{fig:supp-alphabet-E-selection}
\end{figure}

\begin{figure}[htbp]
\centering
\includegraphics[width=\linewidth]{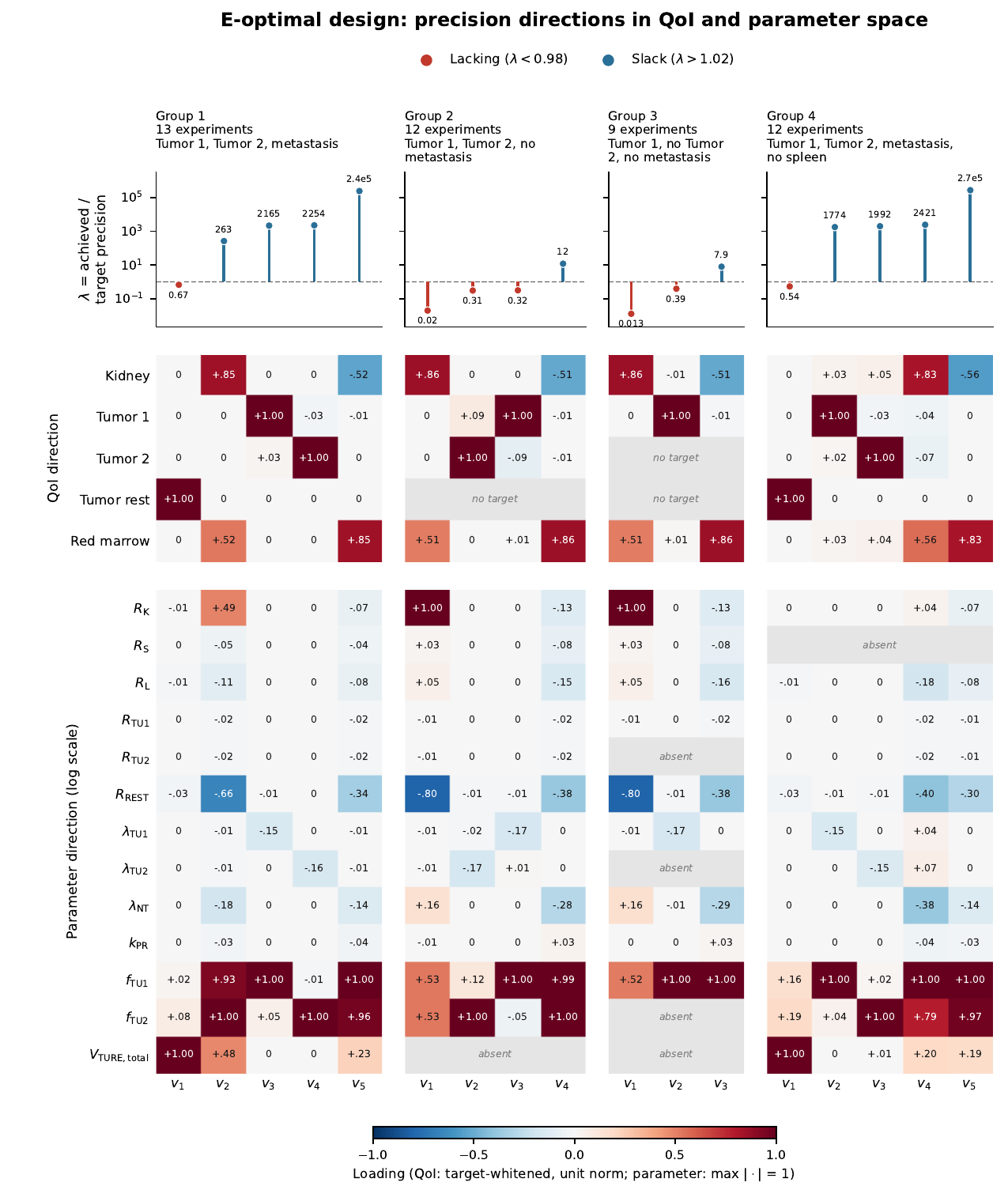}
\caption{QoI and parameter precision directions for the greedy E-optimal design with optimal weights, drawn as in Figure~\ref{fig:directions-H}. The design falls short of target precision in every group: along Tumor rest in groups 1 and 4 ($\lambda_{\min} = 0.67$ and $0.54$), and along a Kidney--Red marrow direction and the tumor QoIs in groups 2 and 3 ($\lambda_{\min} = 0.020$ and $0.013$).}
\label{fig:supp-alphabet-E-directions}
\end{figure}

\subsection{Relaxed FIM-based OED}
\label{sec:supp-fim-relaxed}
We next forgo greedy selection in favor of convex optimization over the available experiments.
We use the same three FIM-based criteria as objectives for each group, but constrain only the total precision budget.
We report the same points of comparison, in addition to the cardinality of each criterion's selected subset.

\begin{table}[htbp]
\centering
\footnotesize
\setlength{\tabcolsep}{4pt}
\caption{Relaxed FIM-based designs compared to information matching. Each criterion is optimized over all candidate experiments with only the weight budget of Table~\ref{tab:fim-groups} as a constraint. Columns are as in Table~\ref{tab:fim-greedy}. $n_{\mathrm{eff}}$ counts experiments carrying at least 0.1\% of the design's total weight, for information matching as well; information matching selected 19, 12, 9, and 13 experiments in total for Groups 1--4. Designs also place smaller weights on further experiments, so $n_{\mathrm{eff}}$ can fall below the number of live parameters.}
\label{tab:fim-relaxed}
\begin{tabular}{c l r r r r r}
\toprule
\textbf{Group} & \textbf{Design} & $\operatorname{tr}(\mathcal{I}^{-1})$ & $\max_i\,(\mathcal{I}^{-1})_{ii}$ & $\operatorname{cond}(\mathcal{I})$ & $\lambda_{\min}(\mathcal{I}-\mathcal{J})$ & $n_{\mathrm{eff}}$ \\
\midrule
1 & IM & $0.167$ & $0.102$ & $4.8\times10^{4}$ & $-9.6\times10^{-6}$ & 13 \\
 & A, relaxed & $0.0390$ & $0.0184$ & $4.1\times10^{4}$ & $-41.1$ & 15 \\
 & D, relaxed & $0.121$ & $0.0931$ & $2.0\times10^{5}$ & $-84.8$ & 17 \\
 & E, relaxed & $0.0429$ & $0.0145$ & $2.5\times10^{4}$ & $-27.5$ & 13 \\
\midrule
2 & IM & $586$ & $283$ & $5.5\times10^{4}$ & $-9.1\times10^{-7}$ & 9 \\
 & A, relaxed & $166$ & $80.5$ & $1.9\times10^{4}$ & $-126.6$ & 15 \\
 & D, relaxed & $361$ & $181$ & $2.3\times10^{4}$ & $-80.3$ & 16 \\
 & E, relaxed & $228$ & $79.2$ & $1.9\times10^{4}$ & $-127.5$ & 11 \\
\midrule
3 & IM & $322$ & $290$ & $5.3\times10^{4}$ & $1.4\times10^{-8}$ & 6 \\
 & A, relaxed & $71.3$ & $66.6$ & $1.8\times10^{4}$ & $-126.2$ & 12 \\
 & D, relaxed & $212$ & $210$ & $2.2\times10^{4}$ & $-88.0$ & 13 \\
 & E, relaxed & $142$ & $64.1$ & $1.8\times10^{4}$ & $-129.1$ & 8 \\
\midrule
4 & IM & $1.28$ & $1.09$ & $2.4\times10^{5}$ & $-7.6\times10^{-6}$ & 10 \\
 & A, relaxed & $0.0506$ & $0.0217$ & $4.2\times10^{4}$ & $-49.1$ & 14 \\
 & D, relaxed & $0.139$ & $0.101$ & $1.8\times10^{5}$ & $-85.1$ & 15 \\
 & E, relaxed & $0.0531$ & $0.0181$ & $3.2\times10^{4}$ & $-40.5$ & 12 \\
\bottomrule
\end{tabular}
\end{table}

\subsection{Minimal weight for E-optimality}
\label{sec:supp-fim-emin}
Finally, we dropped the weight constraint and asked how much weight E-optimality would require to constrain every parameter direction to a target 10\% uncertainty.
E-optimality minimizes the worst-case (largest) eigenvalue of the covariance matrix, or the inverse FIM, so it is a natural fit for this experiment.

\begin{table}[htbp]
\centering
\scriptsize
\setlength{\tabcolsep}{3pt}
\caption{Minimal total weight (Weight) for E-optimality to reach $\lambda_{\min}(\mathcal{I}) \geq 1/\ln(1+0.1^2) \approx 100.5$, corresponding to 10\% uncertainty in every live parameter direction, with no budget or cardinality constraint, compared to information matching's total weight (IM wt.). $n_{\mathrm{eff}}$ is defined as in Table~\ref{tab:fim-relaxed}. All four designs dominate $\mathcal{J}$ on the live parameters.}
\label{tab:fim-emin}
\begin{tabular}{c r r r r r r r r}
\toprule
\textbf{Group} & \textbf{Weight} & \textbf{IM wt.} & \textbf{Ratio} & $n_{\mathrm{eff}}$ & IM $n_{\mathrm{eff}}$ & $\operatorname{tr}(\mathcal{I}^{-1})$ & $\max_i\,(\mathcal{I}^{-1})_{ii}$ & $\lambda_{\min}(\mathcal{I}-\mathcal{J})$ \\
\midrule
1 & $1.43\times10^{7}$ & $9.02\times10^{6}$ & $1.58$ & 13 & 13 & $0.0271$ & $0.00919$ & $+12.5$ \\
2 & $4.07\times10^{6}$ & $480.0$ & $8{,}471$ & 11 & 9 & $0.0270$ & $0.00935$ & $+100.5$ \\
3 & $1.98\times10^{6}$ & $305.5$ & $6{,}468$ & 8 & 6 & $0.0220$ & $0.00991$ & $+100.0$ \\
4 & $1.49\times10^{7}$ & $6.47\times10^{6}$ & $2.30$ & 12 & 10 & $0.0231$ & $0.00789$ & $+28.2$ \\
\bottomrule
\end{tabular}
\end{table}

\begin{figure}[htbp]
\centering
\includegraphics[width=\linewidth]{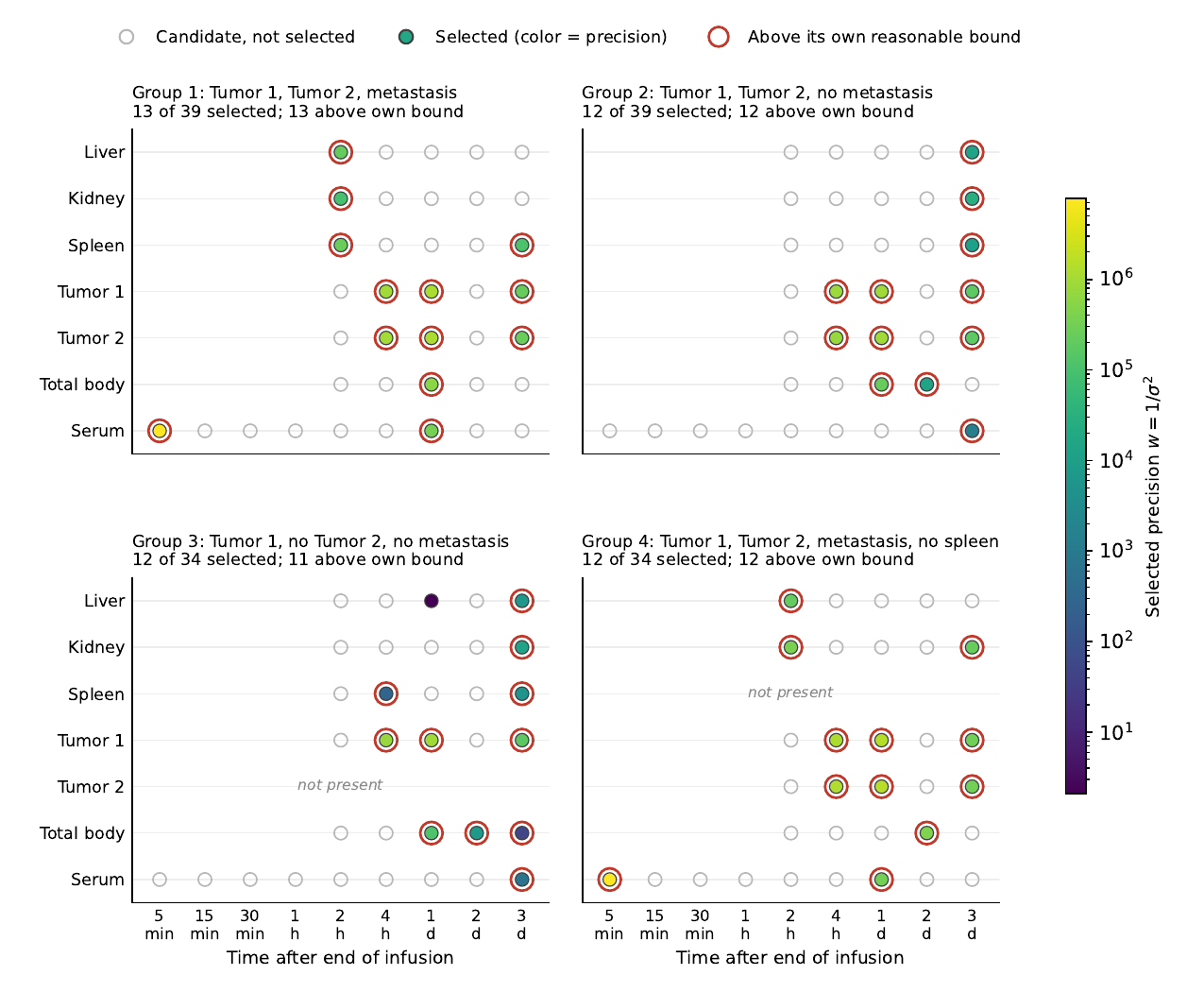}
\caption{Experiments selected by the minimal-weight E-optimal design (Table~\ref{tab:fim-emin}), drawn as in Figure~\ref{fig:supp-unreasonable-selection}. Experiments carrying at least $10^{-6}$ of the design's total weight are shown, so groups 2 and 3 include low-weight experiments below the $n_{\mathrm{eff}}$ cutoff; these carry the only information on some parameter directions. Nearly every selection exceeds its reasonable precision.}
\label{fig:supp-alphabet-emin-selection}
\end{figure}

\begin{figure}[htbp]
\centering
\includegraphics[width=\linewidth]{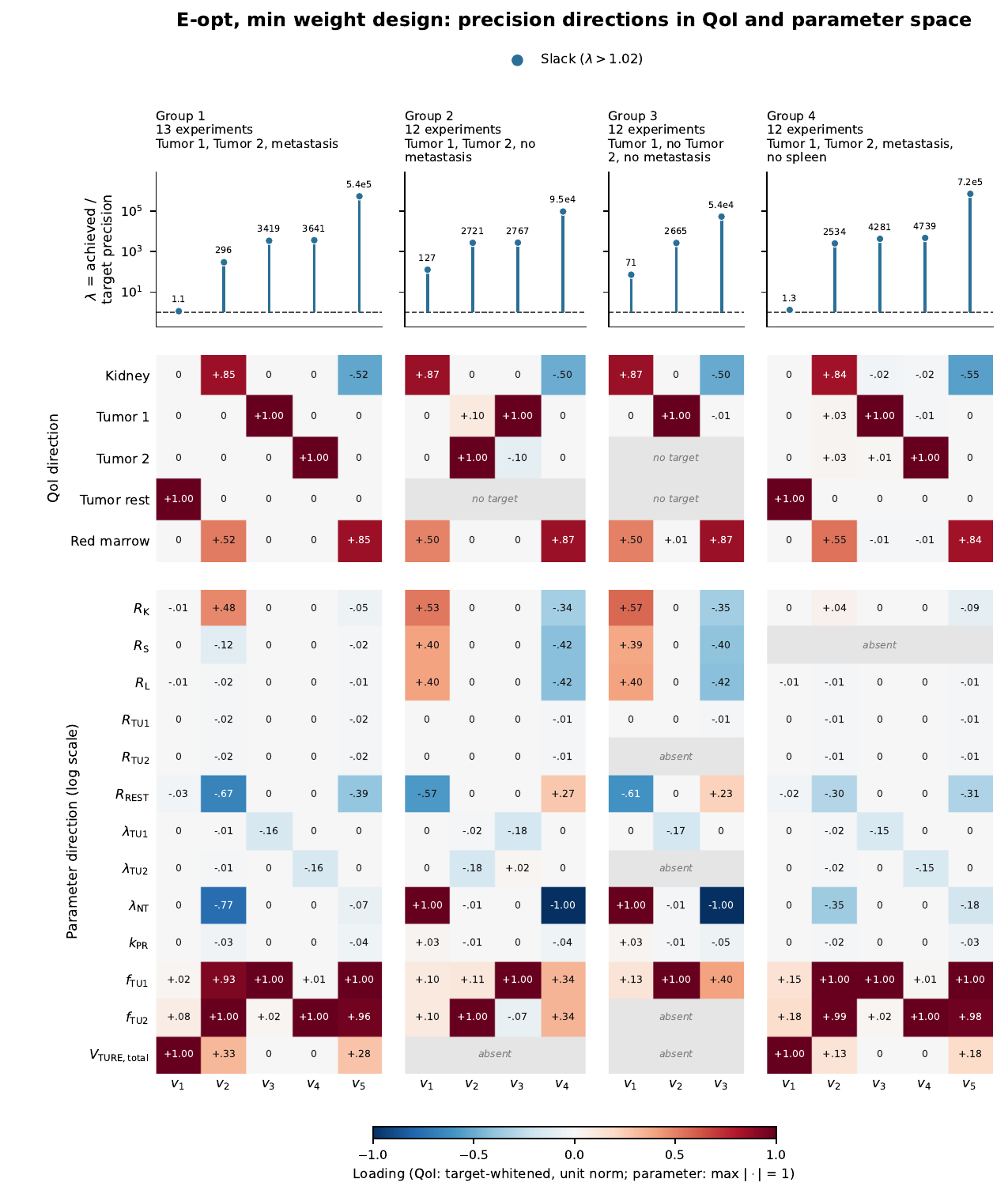}
\caption{QoI and parameter precision directions for the minimal-weight E-optimal design, drawn as in Figure~\ref{fig:directions-H}. Every direction meets target precision. In groups 2 and 3 even the least precise direction exceeds the target by factors of 127 and 71, because constraining every parameter direction spends weight on directions the QoIs barely depend on.}
\label{fig:supp-alphabet-emin-directions}
\end{figure}

\subsection{Conclusion}
We hypothesized that each of the FIM-based criteria would constrain parameters more but would not dominate the QoI FIM, and that E-optimality would require much more precision to constrain parameters to 10\% than information matching required to constrain QoI predictions to 10\%.
This held in both the greedy and relaxed experiments: FIM-based criteria selected experiments that reduced average parameter variance more than information matching, but the selected experiments did not dominate the QoI FIM as the information-matching data FIM did.
To achieve target parameter precision, E-optimality required 1.6--2.3 times the total precision that information matching required to achieve target QoI precision in groups 1 and 4, and over 6{,}000 times as much in groups 2 and 3.
The smaller difference in groups 1 and 4 is likely because information matching already required such a large precision budget to constrain the metastasized cancer exposure QoI.

\begin{figure}[htbp]
\centering
\includegraphics[width=0.95\linewidth]{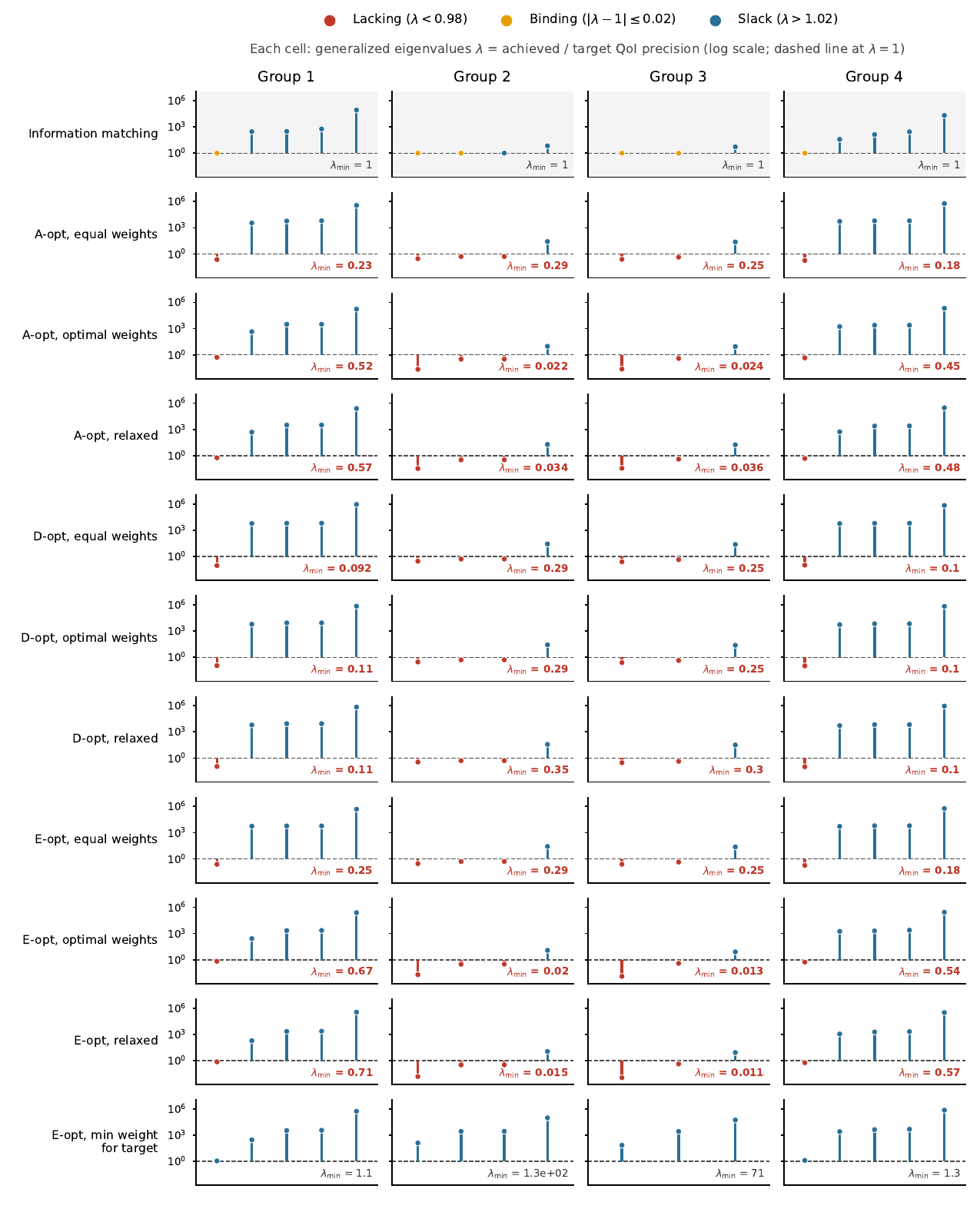}
\caption{Achieved QoI precision of every FIM-based design compared to information matching (shaded row), by group. Each cell shows the generalized eigenvalues $\lambda$ (achieved / target QoI precision) on a log scale, with $\lambda_{\min}$ printed in red when the design falls short. Only information matching and the minimal-weight E-optimal design reach target precision in every direction; every budget-matched A-, D-, and E-optimal design, greedy or relaxed, falls short in every group.}
\label{fig:supp-alphabet-summary}
\end{figure}

\FloatBarrier

\section{Full OED results}
\label{sec:supp-oed-results}

\begin{table}[htbp]
\centering
\caption{Per-group summary of the unreasonable (unbounded-precision) information-matching design (target QoI relative uncertainty: 10\%): number of active experiments, total required precision budget $\sum_m w_m$, and the single largest required weight $\max_m w_m$.}
\label{tab:information-matching-weights-summary}
\begin{tabular}{lrrr}
\toprule
\textbf{Group} & \textbf{\# Active experiments} & $\boldsymbol{\sum w}$ & $\boldsymbol{\max w}$ \\
\midrule
1 & 19 & $9.022\times10^{6}$ & $7.254\times10^{6}$ \\
2 & 12 & 480 & 105 \\
3 & 9 & 306 & 104 \\
4 & 13 & $6.474\times10^{6}$ & $5.640\times10^{6}$ \\
\bottomrule
\end{tabular}
\end{table}

\begin{table}[htbp]
\centering
\caption{Information-matching weights $w$ (inverse-variance) required of each candidate Kletting experiment under the unreasonable (unbounded-precision) design, by group. \textcolor{gray}{Gray --} entries are experiments structurally excluded from that group's design space (Group 3 has no Tumor~2 lesion; Group 4 has no spleen). \texttt{0.0} marks a candidate experiment that was feasible but inactive (unselected) in the optimal design.}
\label{tab:information-matching-weights}
\begin{tabular}{ll rrrr}
\toprule
\textbf{Time} & \textbf{Measurement} & \textbf{Group 1} & \textbf{Group 2} & \textbf{Group 3} & \textbf{Group 4} \\
\midrule
5 min & Serum & $7.254\times10^{6}$ & 0.0 & 0.0 & $5.640\times10^{6}$ \\
15 min & Serum & 0.634 & 0.0 & 0.0 & 0.0 \\
30 min & Serum & 0.0 & 0.0 & 0.0 & 0.0 \\
1 h & Serum & 0.0 & 0.0 & 0.0 & 0.0 \\
2 h & Liver & $2.481\times10^{5}$ & 0.0 & 0.0 & $2.298\times10^{5}$ \\
 & Kidney & $1.567\times10^{5}$ & 0.0 & 0.0 & $1.708\times10^{5}$ \\
 & Spleen & $2.133\times10^{5}$ & 0.0 & 0.0 & \cellcolor{gray!15}\textcolor{gray}{--} \\
 & Tumor 1 & $2.367\times10^{5}$ & 0.0 & 0.0 & 0.0 \\
 & Tumor 2 & $1.184\times10^{5}$ & 0.0 & \cellcolor{gray!15}\textcolor{gray}{--} & 0.0 \\
 & Total body & 0.0 & 0.0 & 0.0 & 0.0 \\
 & Serum & 0.0 & 0.0 & 0.0 & 0.0 \\
\addlinespace[2pt]
4 h & Liver & 0.0 & 0.0 & 0.0 & 0.0 \\
 & Kidney & 0.0 & 0.0 & 0.0 & 0.0 \\
 & Spleen & 0.0 & 0.0 & 0.206 & \cellcolor{gray!15}\textcolor{gray}{--} \\
 & Tumor 1 & 0.791 & 47.0 & 46.4 & 5960 \\
 & Tumor 2 & 0.797 & 46.9 & \cellcolor{gray!15}\textcolor{gray}{--} & 44400 \\
 & Total body & 0.0 & 0.0 & 0.0 & 0.0 \\
 & Serum & 0.0 & 0.0 & 0.0 & 0.0 \\
\addlinespace[2pt]
1 d & Liver & 0.0 & 0.0 & 0.0 & 0.0 \\
 & Kidney & 0.0 & 30.8 & 31.0 & 0.0 \\
 & Spleen & 0.0 & 0.0 & 0.0 & \cellcolor{gray!15}\textcolor{gray}{--} \\
 & Tumor 1 & $2.055\times10^{5}$ & 19.6 & 19.0 & 13000 \\
 & Tumor 2 & $1.028\times10^{5}$ & 19.4 & \cellcolor{gray!15}\textcolor{gray}{--} & 97500 \\
 & Total body & 0.496 & 0.0 & 0.0 & 0.0 \\
 & Serum & $3.087\times10^{5}$ & 0.0 & 0.0 & $2.310\times10^{5}$ \\
\addlinespace[2pt]
2 d & Liver & 0.0 & 0.0 & 0.0 & 0.0 \\
 & Kidney & 0.0 & 0.0 & 0.0 & 0.0 \\
 & Spleen & 0.0 & 0.0 & 0.0 & \cellcolor{gray!15}\textcolor{gray}{--} \\
 & Tumor 1 & 0.0 & 0.0 & 0.0 & 0.0 \\
 & Tumor 2 & 0.0 & 0.0 & \cellcolor{gray!15}\textcolor{gray}{--} & 0.0 \\
 & Total body & 61200 & 5.88 & 4.30 & 0.0 \\
 & Serum & 0.453 & 0.0 & 0.0 & 0.487 \\
\addlinespace[2pt]
3 d & Liver & 0.0 & 0.316 & 0.265 & 0.0 \\
 & Kidney & 0.0 & 99.8 & 99.8 & 12000 \\
 & Spleen & 55800 & 0.242 & 0.0 & \cellcolor{gray!15}\textcolor{gray}{--} \\
 & Tumor 1 & 40000 & 105 & 104 & 2710 \\
 & Tumor 2 & 20000 & 105 & \cellcolor{gray!15}\textcolor{gray}{--} & 19600 \\
 & Total body & 0.0 & 0.0 & 0.0 & 7170 \\
 & Serum & 0.429 & 0.112 & 0.0623 & 0.0 \\
\addlinespace[2pt]
\bottomrule
\end{tabular}
\end{table}

\begin{figure}[htbp]
\centering
\includegraphics[width=\linewidth]{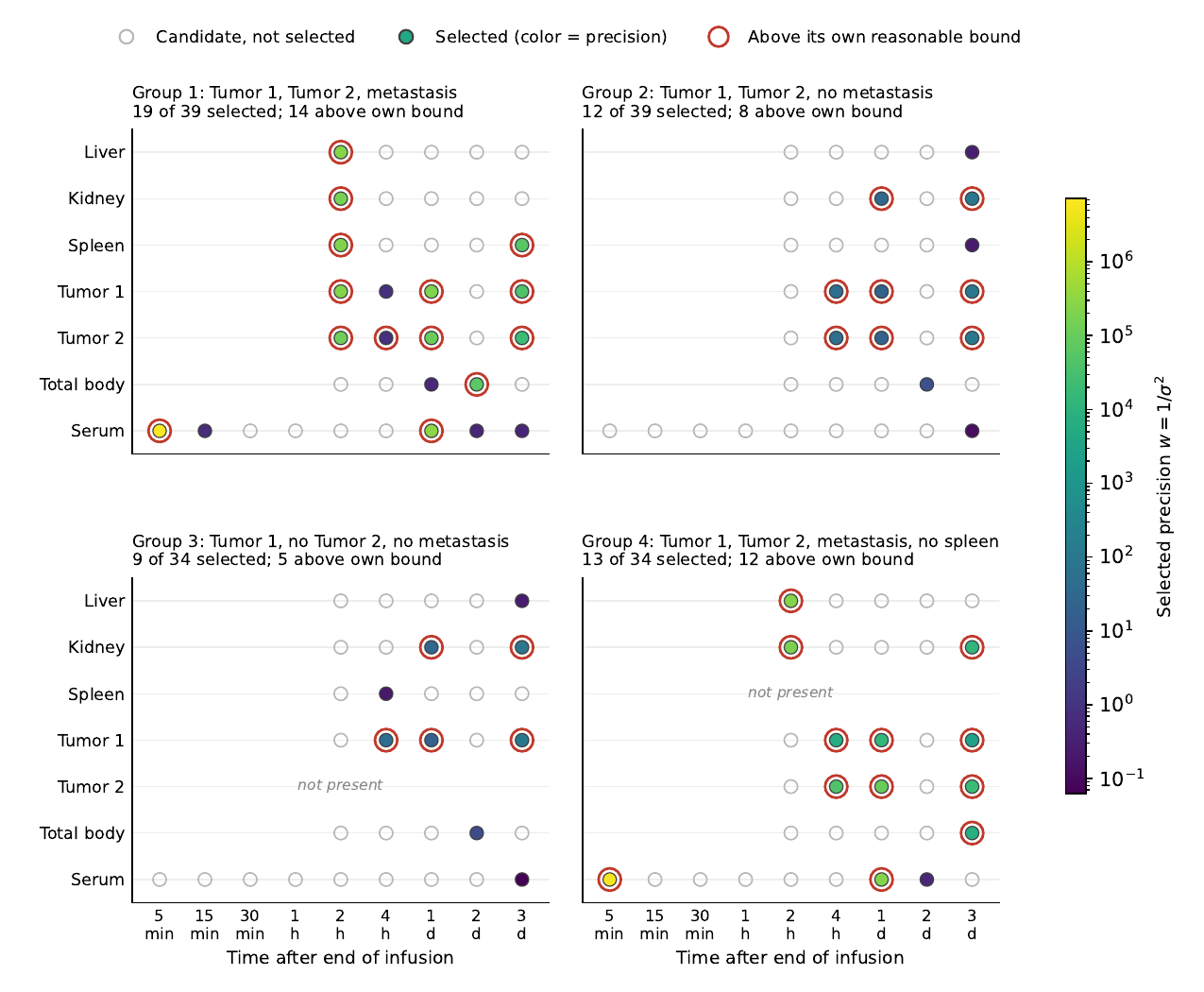}
\caption{Experiments selected by the unreasonable (unbounded-precision) information-matching design on the Kletting schedule, by group (the weights of Table~\ref{tab:information-matching-weights}). Each panel shows a group's candidate experiments by measurement and time after the end of infusion. Open gray circles are candidates that were not selected; filled circles are selected experiments, colored by their required precision $w = 1/\sigma^2$ on a log scale shared by all panels. A red ring marks a selection whose required precision exceeds that experiment's maximum reasonable precision (its weight in $H$). Groups 1 and 4 require precisions of order $10^4$--$10^7$, far beyond reasonable for almost every selection (14 of 19 and 12 of 13). Groups 2 and 3 require far less, but their kidney and tumor scans at 4~h, 1~d and 3~d still exceed what those scans can reasonably achieve.}
\label{fig:supp-unreasonable-selection}
\end{figure}

\FloatBarrier

\section{Metastasized cancer and infeasibility in groups 1 and 4}
\label{sec:supp-metastasis}

As noted in Sections~\ref{sec:results} and~\ref{sec:conclusions} of the main text, in the full OED results (Table~\ref{tab:information-matching-weights}), and in the comparison with FIM-based criteria (Table~\ref{tab:fim-groups} and Section~\ref{sec:supp-fim-comparison}), groups 1 and 4 both require a much larger precision budget than groups 2 and 3 to constrain QoI uncertainties to the target precision.
When we expanded the design space to a much denser schedule of candidate measurements, the design problem became feasible with experimentally reasonable precision for groups 2 and 3, but not for groups 1 and 4.
We hypothesized that this gap was due to the metastasized cancer exposure QoI, which we required groups 1 and 4 to constrain, but not groups 2 and 3.
There is no direct measurement of activity in the metastasized cancer compartment; it can only be inferred from total-body measurements through the dynamics of the measured compartments.
Furthermore, the volume of metastasized cancer is unknown and is fit from data.
We reasoned that these facts together make metastasized cancer exposure nearly impossible to infer from the available data.

To test this hypothesis, we altered our design setup in two ways.
First, we added direct observations of metastasized cancer activity.
Such observations are experimentally infeasible, but they test our hypothesis directly.
Second, in a separate experiment, we fixed the metastasized cancer volume, so that it was no longer inferred from data.
The results of both experiments support our hypothesis (Tables~\ref{tab:supp-metastasis-summary-group1} and~\ref{tab:supp-metastasis-summary-group4}).

On the dense schedule, at maximum reasonable precision, the least precise direction in both groups is almost purely the metastasized cancer volume $V_{\mathrm{TURE,total}}$ in parameter space and the Tumor rest QoI in QoI space (Sec.~\ref{sec:supp-dense-schedule}), consistent with this hypothesis.

\subsection{Direct observation of metastasized cancer}
\label{sec:supp-metastasis-observed}
In the original Kletting et al.\ dataset, five organs (liver, spleen, kidney, tumor 1, tumor 2) and the total body were scanned at five time points.
We added to the design space five observations of metastasized cancer activity, at the same times as the other organ scans, and then re-solved the \textit{unreasonable} information-matching problem, without experimentally feasible precision constraints.
With these observations available, information matching selected subsets for groups 1 and 4 with precision budgets orders of magnitude smaller than before, comparable to (1.2--2.0$\times$) those of the groups without metastasized cancer (Tables~\ref{tab:supp-metastasis-summary-group1} and~\ref{tab:supp-metastasis-summary-group4}).
Tables~\ref{tab:supp-metastasis-weights-group1} and~\ref{tab:supp-metastasis-weights-group4} list the selected experiments and their weights; the design used metastasized cancer observations at three of the five scan times for each group.

\begin{figure}[htbp]
\centering
\includegraphics[width=\linewidth]{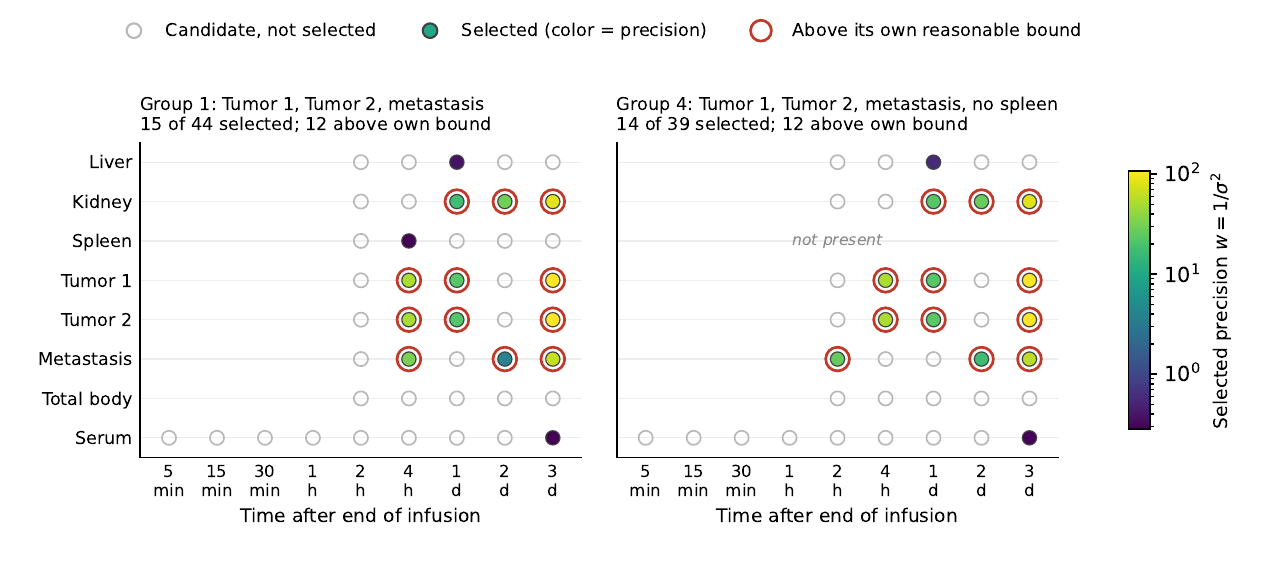}
\caption{Experiments selected by the unreasonable information-matching design for groups 1 and 4 when metastasized cancer can be observed directly, drawn as in Figure~\ref{fig:supp-unreasonable-selection}. Required precisions stay below about $10^{2}$, compared with $10^{4}$--$10^{7}$ in the original design space, but most selections (12 of 15 and 12 of 14) still exceed their reasonable precision.}
\label{fig:supp-observe-selection}
\end{figure}

\begin{figure}[htbp]
\centering
\includegraphics[width=0.9\linewidth]{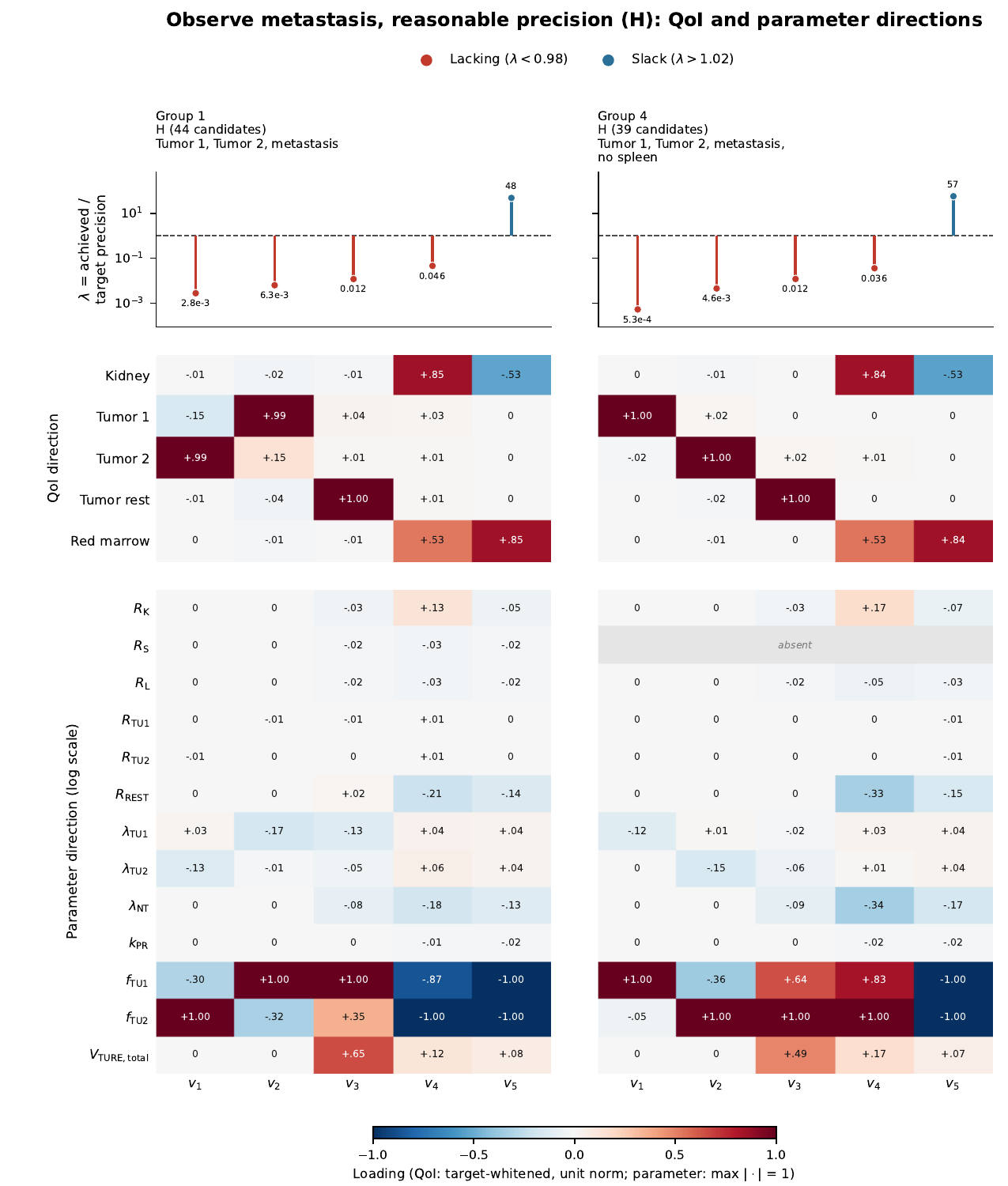}
\caption{QoI and parameter precision directions for $H$, all candidate experiments at reasonable precision, when metastasized cancer can be observed, drawn as in Figure~\ref{fig:directions-H}. Tumor rest improves from $\lambda \approx 4 \times 10^{-5}$ to $0.012$, but four directions remain lacking in each group; the least precise are now Tumor 1 and Tumor 2, aligned with the tumor blood perfusions $f_{\mathrm{TU1}}$ and $f_{\mathrm{TU2}}$.}
\label{fig:supp-observe-directions-H}
\end{figure}

\begin{figure}[htbp]
\centering
\includegraphics[width=0.9\linewidth]{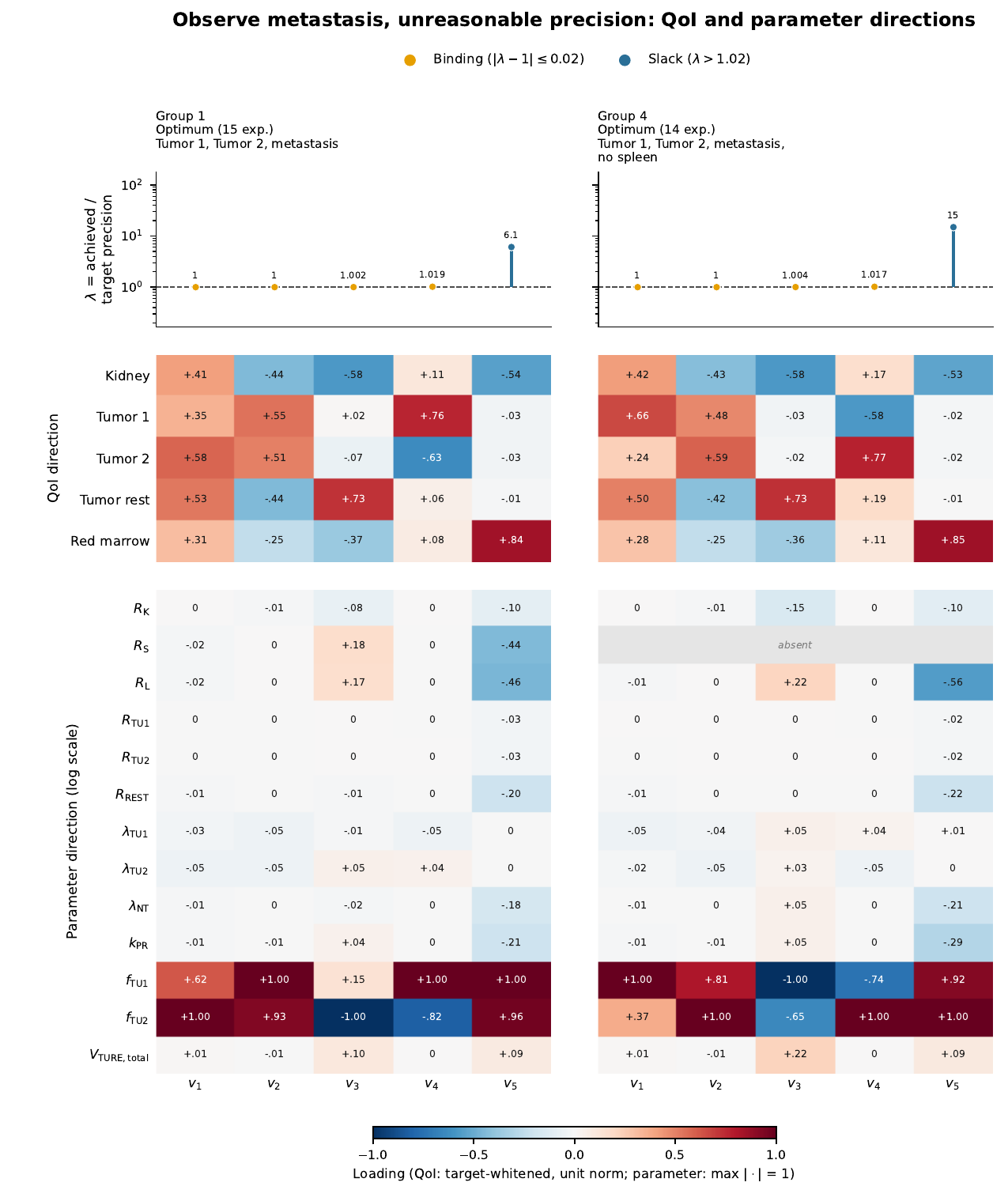}
\caption{QoI and parameter precision directions for the unreasonable information-matching design when metastasized cancer can be observed, drawn as in Figure~\ref{fig:directions-unreasonable}. Four directions bind in each group, each mixing several QoIs, and the remaining direction, dominated by Red marrow, is slack.}
\label{fig:supp-observe-directions-unreasonable}
\end{figure}

\subsection{Fixing metastasized cancer volume}
\label{sec:supp-metastasis-fixed-volume}
In the original setup, the metastasized cancer volume $V_{\mathrm{TURE,total}}$ was inferred from data.
We removed it as a fit parameter, instead fixed it to a population value, and then re-solved the information-matching problem.
Again, with this parameter fixed rather than fit, information matching selected subsets for groups 1 and 4 with precision budgets orders of magnitude smaller than before, comparable to (3.5--7.8$\times$) those of the groups without metastasized cancer (Tables~\ref{tab:supp-metastasis-summary-group1} and~\ref{tab:supp-metastasis-summary-group4}).
The selected experiments and their weights are in Tables~\ref{tab:supp-metastasis-weights-group1} and~\ref{tab:supp-metastasis-weights-group4}.

\begin{figure}[htbp]
\centering
\includegraphics[width=\linewidth]{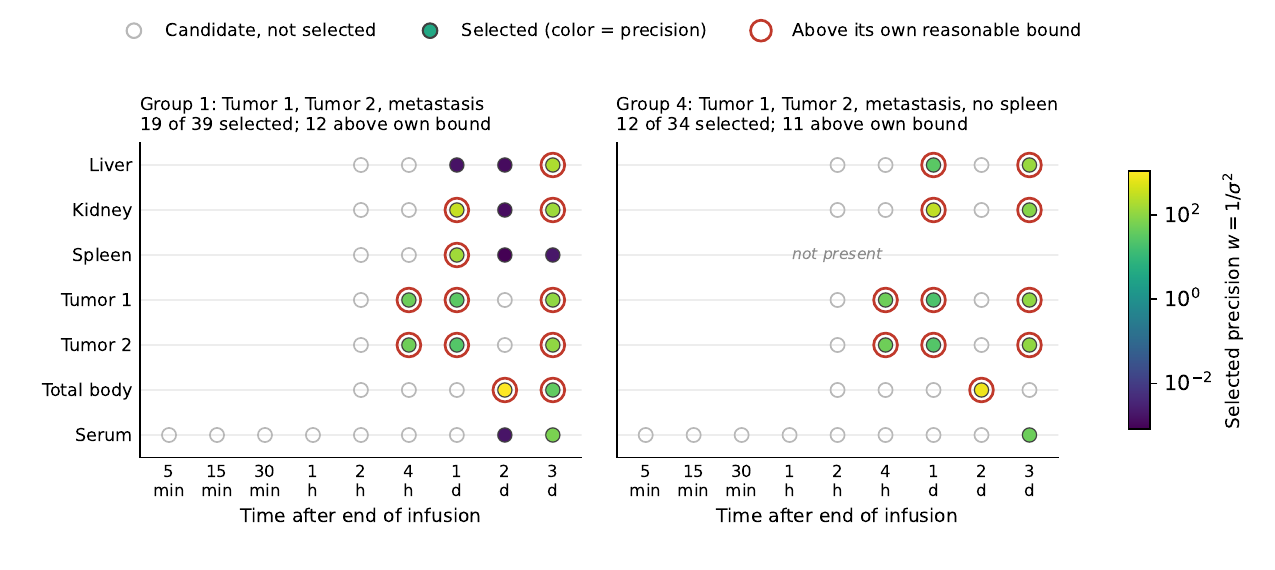}
\caption{Experiments selected by the unreasonable information-matching design for groups 1 and 4 with metastasized cancer volume $V_{\mathrm{TURE,total}}$ fixed, drawn as in Figure~\ref{fig:supp-unreasonable-selection}. Required precisions reach about $10^{3}$, mainly for the 2~d total-body scan, compared with $10^{4}$--$10^{7}$ in the original design; most selections (12 of 19 and 11 of 12) still exceed their reasonable precision.}
\label{fig:supp-fixed-selection}
\end{figure}

\begin{figure}[htbp]
\centering
\includegraphics[width=0.9\linewidth]{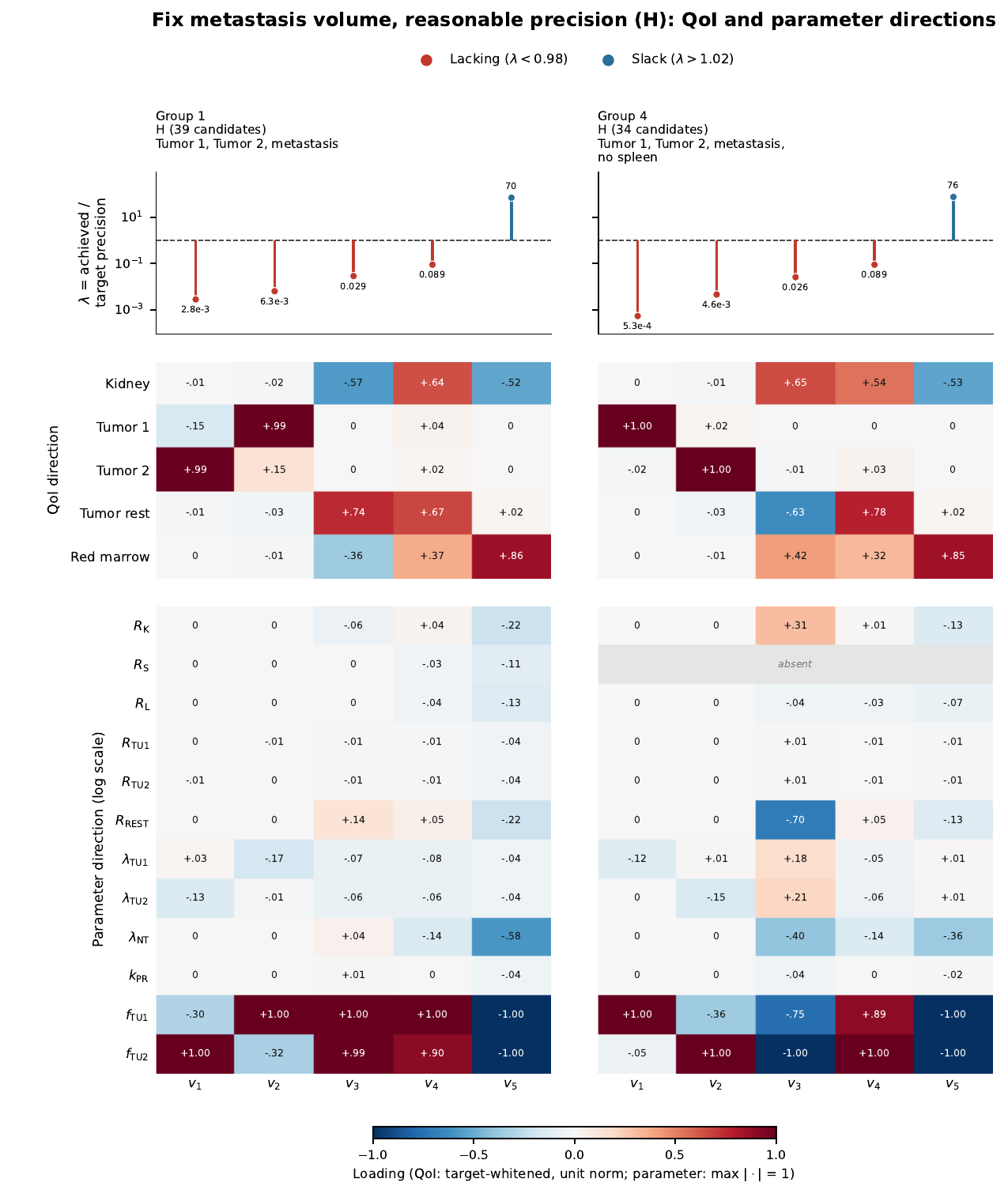}
\caption{QoI and parameter precision directions for $H$, all candidate experiments at reasonable precision, with $V_{\mathrm{TURE,total}}$ fixed, drawn as in Figure~\ref{fig:directions-H}. Tumor rest no longer forms its own lacking direction; it mixes with Kidney ($\lambda \approx 0.03$ and $0.09$). Four directions remain lacking in each group, the least precise again being Tumor 1 and Tumor 2.}
\label{fig:supp-fixed-directions-H}
\end{figure}

\begin{figure}[htbp]
\centering
\includegraphics[width=0.9\linewidth]{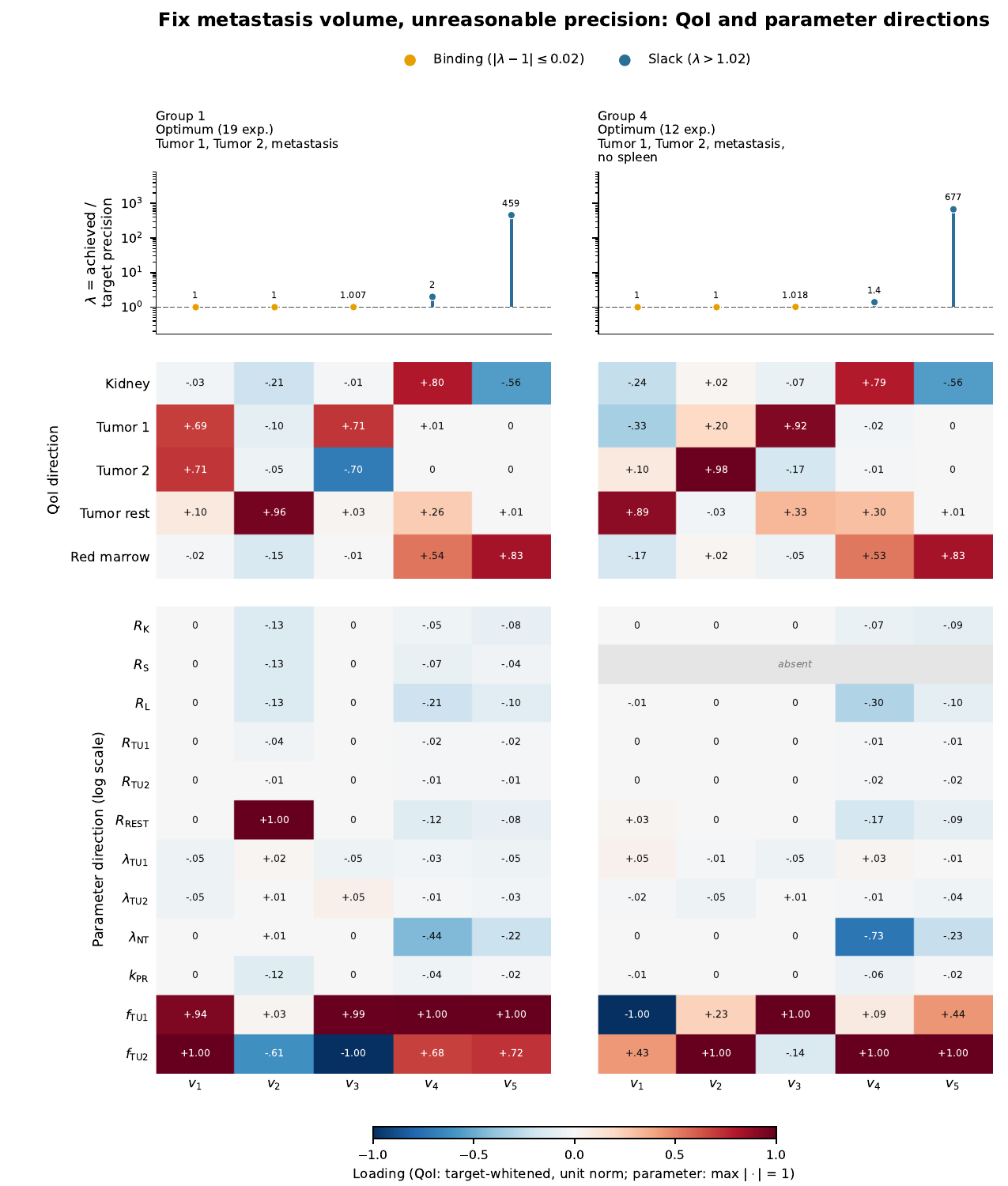}
\caption{QoI and parameter precision directions for the unreasonable information-matching design with $V_{\mathrm{TURE,total}}$ fixed, drawn as in Figure~\ref{fig:directions-unreasonable}. Three directions bind in each group, involving the tumor and Tumor rest QoIs; the Kidney--Red marrow directions are slack.}
\label{fig:supp-fixed-directions-unreasonable}
\end{figure}

\begin{table}[htbp]
\centering
\setlength{\tabcolsep}{3.5pt}
\small
\caption{Group~1: unreasonable (unbounded-precision) information-matching design under each metastasis intervention, 9-time-point schedule, 10\% QoI target. Cardinality is the number of selected experiments; the precision budget is $\sum_m w_m$ ($w_m = 1/\sigma_m^2$). Multipliers are relative to the budgets that Groups~2 and~3 (no metastatic disease) require under the same intervention.}
\label{tab:supp-metastasis-summary-group1}
\begin{tabular}{lrrrr}
\toprule
\textbf{Intervention} & \begin{tabular}[b]{@{}c@{}}\textbf{Cardinality}\end{tabular} & \begin{tabular}[b]{@{}c@{}}\textbf{Budget} \\ \textbf{$\boldsymbol{\sum w}$}\end{tabular} & \begin{tabular}[b]{@{}c@{}}\textbf{$\times$ Group 2} \\ \textbf{budget}\end{tabular} & \begin{tabular}[b]{@{}c@{}}\textbf{$\times$ Group 3} \\ \textbf{budget}\end{tabular} \\
\midrule
Original & 19 & $9.02\times10^{6}$ & $1.88\times10^{4}$ & $2.95\times10^{4}$ \\
Observe metastasis & 15 & 592 & 1.23 & 1.94 \\
Fix metastasis volume & 19 & 2{,}367 & 4.93 & 7.75 \\
\bottomrule
\end{tabular}
\end{table}

\begin{table}[htbp]
\centering
\setlength{\tabcolsep}{3.5pt}
\small
\caption{Group~4: unreasonable (unbounded-precision) information-matching design under each metastasis intervention, 9-time-point schedule, 10\% QoI target. Cardinality is the number of selected experiments; the precision budget is $\sum_m w_m$ ($w_m = 1/\sigma_m^2$). Multipliers are relative to the budgets that Groups~2 and~3 (no metastatic disease) require under the same intervention.}
\label{tab:supp-metastasis-summary-group4}
\begin{tabular}{lrrrr}
\toprule
\textbf{Intervention} & \begin{tabular}[b]{@{}c@{}}\textbf{Cardinality}\end{tabular} & \begin{tabular}[b]{@{}c@{}}\textbf{Budget} \\ \textbf{$\boldsymbol{\sum w}$}\end{tabular} & \begin{tabular}[b]{@{}c@{}}\textbf{$\times$ Group 2} \\ \textbf{budget}\end{tabular} & \begin{tabular}[b]{@{}c@{}}\textbf{$\times$ Group 3} \\ \textbf{budget}\end{tabular} \\
\midrule
Original & 13 & $6.47\times10^{6}$ & $1.35\times10^{4}$ & $2.12\times10^{4}$ \\
Observe metastasis & 14 & 595 & 1.24 & 1.95 \\
Fix metastasis volume & 12 & 1{,}688 & 3.52 & 5.52 \\
\bottomrule
\end{tabular}
\end{table}

\begin{table}[htbp]
\centering
\setlength{\tabcolsep}{3.5pt}
\footnotesize
\caption{Group~1: required precision $w = 1/\sigma^2$ of each candidate experiment in the unreasonable (unbounded-precision) information-matching design, under each metastasis intervention (9-time-point schedule, 10\% QoI target). \textcolor{gray}{Gray --} entries are experiments that intervention cannot take (only \emph{Observe metastasis} scans the metastasis compartment). \texttt{0.0} marks a candidate experiment that was feasible but inactive (unselected) in the optimal design.}
\label{tab:supp-metastasis-weights-group1}
\begin{tabular}{llrrr}
\toprule
\textbf{Time} & \textbf{Measurement} & \begin{tabular}[b]{@{}c@{}}\textbf{Original}\end{tabular} & \begin{tabular}[b]{@{}c@{}}\textbf{Observe} \\ \textbf{metastasis}\end{tabular} & \begin{tabular}[b]{@{}c@{}}\textbf{Fix} \\ \textbf{metastasis} \\ \textbf{volume}\end{tabular} \\
\midrule
5 min & Serum & $7.25\times10^{6}$ & 0.0 & 0.0 \\
\addlinespace[2pt]
15 min & Serum & 0.634 & 0.0 & 0.0 \\
\addlinespace[2pt]
30 min & Serum & 0.0 & 0.0 & 0.0 \\
\addlinespace[2pt]
1 h & Serum & 0.0 & 0.0 & 0.0 \\
\addlinespace[2pt]
2 h & Liver & $2.48\times10^{5}$ & 0.0 & 0.0 \\
 & Kidney & $1.57\times10^{5}$ & 0.0 & 0.0 \\
 & Spleen & $2.13\times10^{5}$ & 0.0 & 0.0 \\
 & Tumor 1 & $2.37\times10^{5}$ & 0.0 & 0.0 \\
 & Tumor 2 & $1.18\times10^{5}$ & 0.0 & 0.0 \\
 & Metastasis & \cellcolor{gray!15}\textcolor{gray}{--} & 0.0 & \cellcolor{gray!15}\textcolor{gray}{--} \\
 & Total body & 0.0 & 0.0 & 0.0 \\
 & Serum & 0.0 & 0.0 & 0.0 \\
\addlinespace[2pt]
4 h & Liver & 0.0 & 0.0 & 0.0 \\
 & Kidney & 0.0 & 0.0 & 0.0 \\
 & Spleen & 0.0 & 0.297 & 0.0 \\
 & Tumor 1 & 0.791 & 50.2 & 47.1 \\
 & Tumor 2 & 0.797 & 49.7 & 48.6 \\
 & Metastasis & \cellcolor{gray!15}\textcolor{gray}{--} & 32.4 & \cellcolor{gray!15}\textcolor{gray}{--} \\
 & Total body & 0.0 & 0.0 & 0.0 \\
 & Serum & 0.0 & 0.0 & 0.0 \\
\addlinespace[2pt]
1 d & Liver & 0.0 & 0.378 & $1.68\times10^{-3}$ \\
 & Kidney & 0.0 & 17.6 & 313 \\
 & Spleen & 0.0 & 0.0 & 151 \\
 & Tumor 1 & $2.06\times10^{5}$ & 22.7 & 29.4 \\
 & Tumor 2 & $1.03\times10^{5}$ & 22.2 & 25.1 \\
 & Metastasis & \cellcolor{gray!15}\textcolor{gray}{--} & 0.0 & \cellcolor{gray!15}\textcolor{gray}{--} \\
 & Total body & 0.496 & 0.0 & 0.0 \\
 & Serum & $3.09\times10^{5}$ & 0.0 & 0.0 \\
\addlinespace[2pt]
2 d & Liver & 0.0 & 0.0 & $1.23\times10^{-3}$ \\
 & Kidney & 0.0 & 29.4 & $1.32\times10^{-3}$ \\
 & Spleen & 0.0 & 0.0 & $8.23\times10^{-4}$ \\
 & Tumor 1 & 0.0 & 0.0 & 0.0 \\
 & Tumor 2 & 0.0 & 0.0 & 0.0 \\
 & Metastasis & \cellcolor{gray!15}\textcolor{gray}{--} & 4.15 & \cellcolor{gray!15}\textcolor{gray}{--} \\
 & Total body & $6.12\times10^{4}$ & 0.0 & 1{,}113 \\
 & Serum & 0.453 & 0.0 & $1.71\times10^{-3}$ \\
\addlinespace[2pt]
3 d & Liver & 0.0 & 0.0 & 193 \\
 & Kidney & 0.0 & 83.5 & 140 \\
 & Spleen & $5.58\times10^{4}$ & 0.0 & $1.98\times10^{-3}$ \\
 & Tumor 1 & $4.00\times10^{4}$ & 108 & 104 \\
 & Tumor 2 & $2.00\times10^{4}$ & 108 & 105 \\
 & Metastasis & \cellcolor{gray!15}\textcolor{gray}{--} & 64.5 & \cellcolor{gray!15}\textcolor{gray}{--} \\
 & Total body & 0.0 & 0.0 & 34.8 \\
 & Serum & 0.429 & 0.283 & 63.7 \\
\bottomrule
\end{tabular}
\end{table}

\begin{table}[htbp]
\centering
\setlength{\tabcolsep}{3.5pt}
\footnotesize
\caption{Group~4: required precision $w = 1/\sigma^2$ of each candidate experiment in the unreasonable (unbounded-precision) information-matching design, under each metastasis intervention (9-time-point schedule, 10\% QoI target). \textcolor{gray}{Gray --} entries are experiments that intervention cannot take (only \emph{Observe metastasis} scans the metastasis compartment). \texttt{0.0} marks a candidate experiment that was feasible but inactive (unselected) in the optimal design. Group~4 has no spleen, so spleen scans are omitted.}
\label{tab:supp-metastasis-weights-group4}
\begin{tabular}{llrrr}
\toprule
\textbf{Time} & \textbf{Measurement} & \begin{tabular}[b]{@{}c@{}}\textbf{Original}\end{tabular} & \begin{tabular}[b]{@{}c@{}}\textbf{Observe} \\ \textbf{metastasis}\end{tabular} & \begin{tabular}[b]{@{}c@{}}\textbf{Fix} \\ \textbf{metastasis} \\ \textbf{volume}\end{tabular} \\
\midrule
5 min & Serum & $5.64\times10^{6}$ & 0.0 & 0.0 \\
\addlinespace[2pt]
15 min & Serum & 0.0 & 0.0 & 0.0 \\
\addlinespace[2pt]
30 min & Serum & 0.0 & 0.0 & 0.0 \\
\addlinespace[2pt]
1 h & Serum & 0.0 & 0.0 & 0.0 \\
\addlinespace[2pt]
2 h & Liver & $2.30\times10^{5}$ & 0.0 & 0.0 \\
 & Kidney & $1.71\times10^{5}$ & 0.0 & 0.0 \\
 & Tumor 1 & 0.0 & 0.0 & 0.0 \\
 & Tumor 2 & 0.0 & 0.0 & 0.0 \\
 & Metastasis & \cellcolor{gray!15}\textcolor{gray}{--} & 26.2 & \cellcolor{gray!15}\textcolor{gray}{--} \\
 & Total body & 0.0 & 0.0 & 0.0 \\
 & Serum & 0.0 & 0.0 & 0.0 \\
\addlinespace[2pt]
4 h & Liver & 0.0 & 0.0 & 0.0 \\
 & Kidney & 0.0 & 0.0 & 0.0 \\
 & Tumor 1 & 5{,}960 & 50.7 & 50.6 \\
 & Tumor 2 & $4.44\times10^{4}$ & 51.5 & 49.4 \\
 & Metastasis & \cellcolor{gray!15}\textcolor{gray}{--} & 0.0 & \cellcolor{gray!15}\textcolor{gray}{--} \\
 & Total body & 0.0 & 0.0 & 0.0 \\
 & Serum & 0.0 & 0.0 & 0.0 \\
\addlinespace[2pt]
1 d & Liver & 0.0 & 0.569 & 30.5 \\
 & Kidney & 0.0 & 22.7 & 284 \\
 & Tumor 1 & $1.30\times10^{4}$ & 22.4 & 20.6 \\
 & Tumor 2 & $9.75\times10^{4}$ & 23.2 & 25.9 \\
 & Metastasis & \cellcolor{gray!15}\textcolor{gray}{--} & 0.0 & \cellcolor{gray!15}\textcolor{gray}{--} \\
 & Total body & 0.0 & 0.0 & 0.0 \\
 & Serum & $2.31\times10^{5}$ & 0.0 & 0.0 \\
\addlinespace[2pt]
2 d & Liver & 0.0 & 0.0 & 0.0 \\
 & Kidney & 0.0 & 27.3 & 0.0 \\
 & Tumor 1 & 0.0 & 0.0 & 0.0 \\
 & Tumor 2 & 0.0 & 0.0 & 0.0 \\
 & Metastasis & \cellcolor{gray!15}\textcolor{gray}{--} & 16.8 & \cellcolor{gray!15}\textcolor{gray}{--} \\
 & Total body & 0.0 & 0.0 & 758 \\
 & Serum & 0.487 & 0.0 & 0.0 \\
\addlinespace[2pt]
3 d & Liver & 0.0 & 0.0 & 125 \\
 & Kidney & $1.20\times10^{4}$ & 80.9 & 83.9 \\
 & Tumor 1 & 2{,}715 & 107 & 109 \\
 & Tumor 2 & $1.96\times10^{4}$ & 107 & 104 \\
 & Metastasis & \cellcolor{gray!15}\textcolor{gray}{--} & 58 & \cellcolor{gray!15}\textcolor{gray}{--} \\
 & Total body & 7{,}175 & 0.0 & 0.0 \\
 & Serum & 0.0 & 0.298 & 45.9 \\
\bottomrule
\end{tabular}
\end{table}

\FloatBarrier

\section{Denser observation schedule}
\label{sec:supp-dense-schedule}
One of our main results is that if we constrain measurement precision to reasonable experimental precision, no subset of the measurements made and reported by Kletting et al.\ suffices to constrain predictions of the QoIs to target precision.
We reran the main experiment with a greatly expanded design space that includes a scan of each region Kletting et al.\ measured (liver, kidney, spleen, tumor 1, tumor 2, and total body) and a serum draw every 15 minutes, from the end of infusion to one week after the start of infusion.
This gives up to seven potential measurements at each of 669 time points: 4{,}683 candidate experiments for groups 1 and 2, and 4{,}014 for groups 3 (no tumor 2) and 4 (no spleen).
This is a very large increase over the maximum of 39 candidate experiments on the Kletting schedule.
By re-solving the information-matching problem, we determine whether some subset of this expanded design space, measured with reasonable precision, constrains QoI uncertainty to the target precision.

We found that for groups 2 and 3, which are the two without metastasized cancer, the expanded design space contained enough information to constrain QoIs to target precision when measuring with experimentally reasonable precision.
The optimization problem was infeasible for groups 1 and 4, and even the data FIM built from all candidate observations at maximum reasonable precision does not dominate the QoI FIM in every direction.

\begin{table}[htbp]
  \centering
  \caption{Information-matched experiment selection on the dense sampling
    schedule (15-min spacing, 51--10071~min). Candidate experiments are
    time point--observable pairs that pass the reasonable-precision filter.
    All groups have Tumor 1.}
  \label{tab:info-matched-dense}
  \begin{tabular}{lcccc}
    \toprule
     & Group 1 & Group 2 & Group 3 & Group 4 \\
    \midrule
    Tumor 2                   & Yes     & Yes     & No      & Yes     \\
    Metastasis                & Yes     & No      & No      & Yes     \\
    Spleen                    & Yes     & Yes     & Yes     & No      \\
    \addlinespace
    Candidate experiments     & 4{,}683 & 4{,}683 & 4{,}014 & 4{,}014 \\
    Selected measurements     & --      & 1{,}157 & 740     & --      \\
    Solver status             & Infeasible & Optimal & Optimal & Infeasible \\
    \bottomrule
  \end{tabular}
\end{table}

\begin{figure}[htbp]
\centering
\includegraphics[width=\linewidth]{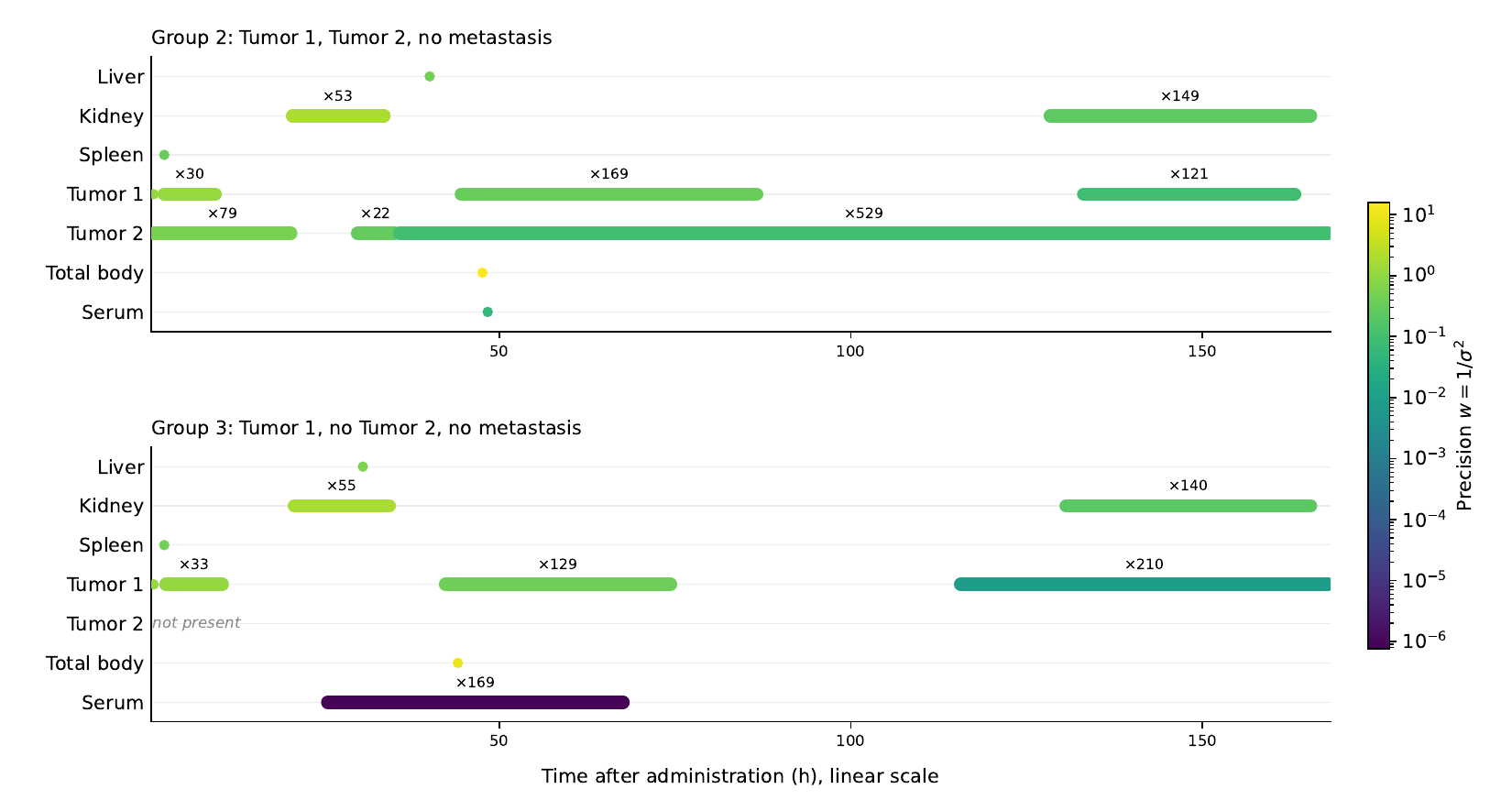}
\caption{Measurements selected by information matching on the dense schedule (15-minute spacing over one week) for groups 2 and 3, at a 10\% target coefficient of variation on each QoI. Each run of back-to-back 15-minute selections of one observable is drawn as a bar labeled with its number of measurements ($\times n$); isolated selections are drawn as dots. Color indicates measurement precision $w = 1/\sigma^2$, the geometric mean over the run for bars. The subsets contain 1{,}157 (group 2) and 740 (group 3) measurements, organized as long sampling windows rather than isolated time points.}
\label{fig:supp-dense-interval-bars}
\end{figure}

\begin{figure}[htbp]
\centering
\includegraphics[width=0.86\linewidth]{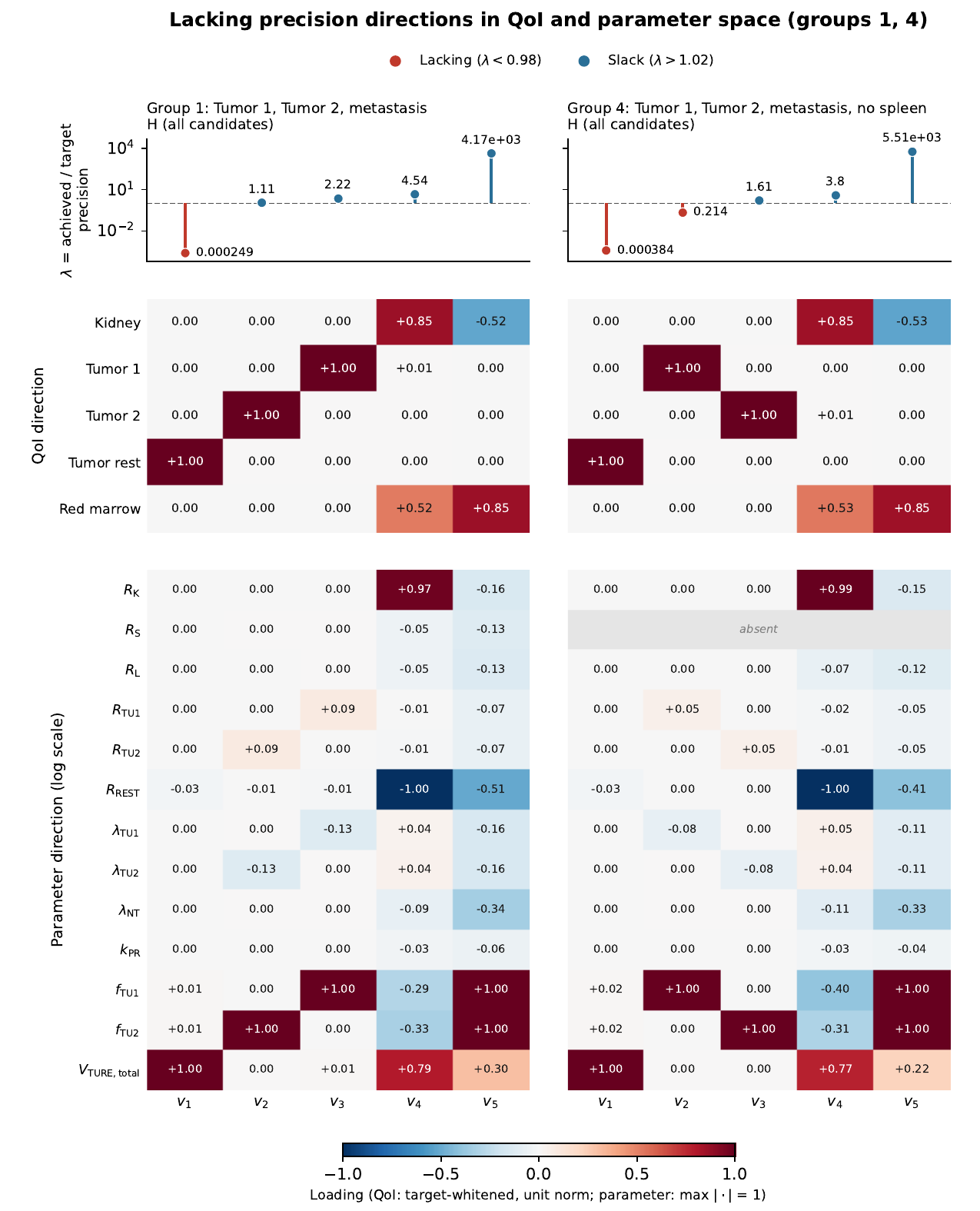}
\caption{Precision directions for groups 1 and 4 on the dense schedule, using the FIM $H$ built from all candidate experiments at maximum reasonable precision, with a 10\% target coefficient of variation on each QoI. Top: generalized eigenvalues $\lambda$ (achieved / target precision); $\lambda < 1$ marks a lacking direction. Middle: QoI loadings of each eigenvector (target-whitened, unit norm). Bottom: corresponding parameter-space directions (log scale, normalized to $\max|\cdot| = 1$); parameters absent from a group are grayed out. Even with every candidate experiment, both groups lack precision along the Tumor rest QoI ($\lambda \approx 2$--$4 \times 10^{-4}$), which corresponds to the tumor-rest volume $V_{\mathrm{TURE,total}}$. Group 4 has a second lacking direction ($\lambda = 0.21$) along the Tumor 1 QoI, corresponding to the tumor 1 blood perfusion $f_{\mathrm{TU1}}$.}
\label{fig:supp-dense-qoi-lacking}
\end{figure}

\begin{figure}[htbp]
\centering
\includegraphics[width=0.88\linewidth]{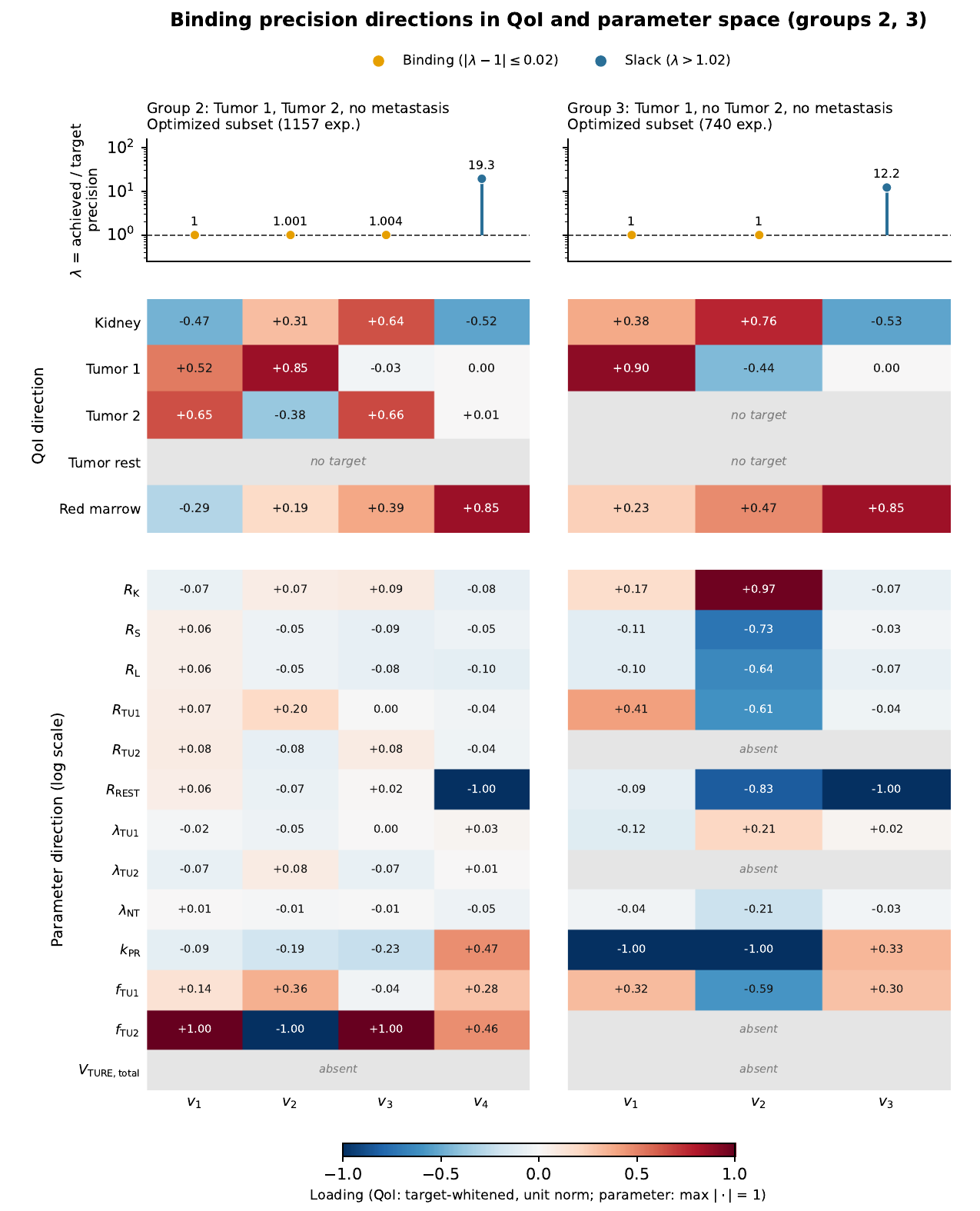}
\caption{Precision directions for groups 2 and 3 on the dense schedule, using the optimal reasonable-precision subsets (1{,}157 and 740 measurements; Figure~\ref{fig:supp-dense-interval-bars}), with a 10\% target coefficient of variation on each QoI. Top: generalized eigenvalues $\lambda$ (achieved / target precision); $|\lambda - 1| \le 0.02$ marks a binding direction. Middle: QoI loadings of each eigenvector (target-whitened, unit norm). Bottom: corresponding parameter-space directions (log scale, normalized to $\max|\cdot| = 1$); parameters absent from a group are grayed out. All directions meet target precision. Group 2 has three binding directions ($\lambda \le 1.004$) and group 3 has two, each mixing several QoIs; each group has one slack direction, dominated by Red marrow ($\lambda = 19.3$ and $12.2$).}
\label{fig:supp-dense-qoi-binding}
\end{figure}

Note that many selected observations cluster at neighboring times, each at maximum reasonable precision; together they effectively sample a single time window with a precision beyond what one reasonable measurement could achieve.

\FloatBarrier

\section{Full validation results}
\label{sec:supp-validation}

\subsection{Achieved versus target QoI precision}
\label{sec:supp-generalized-spectra}
\begin{figure}[htbp]
\centering
\includegraphics[width=0.9\linewidth]{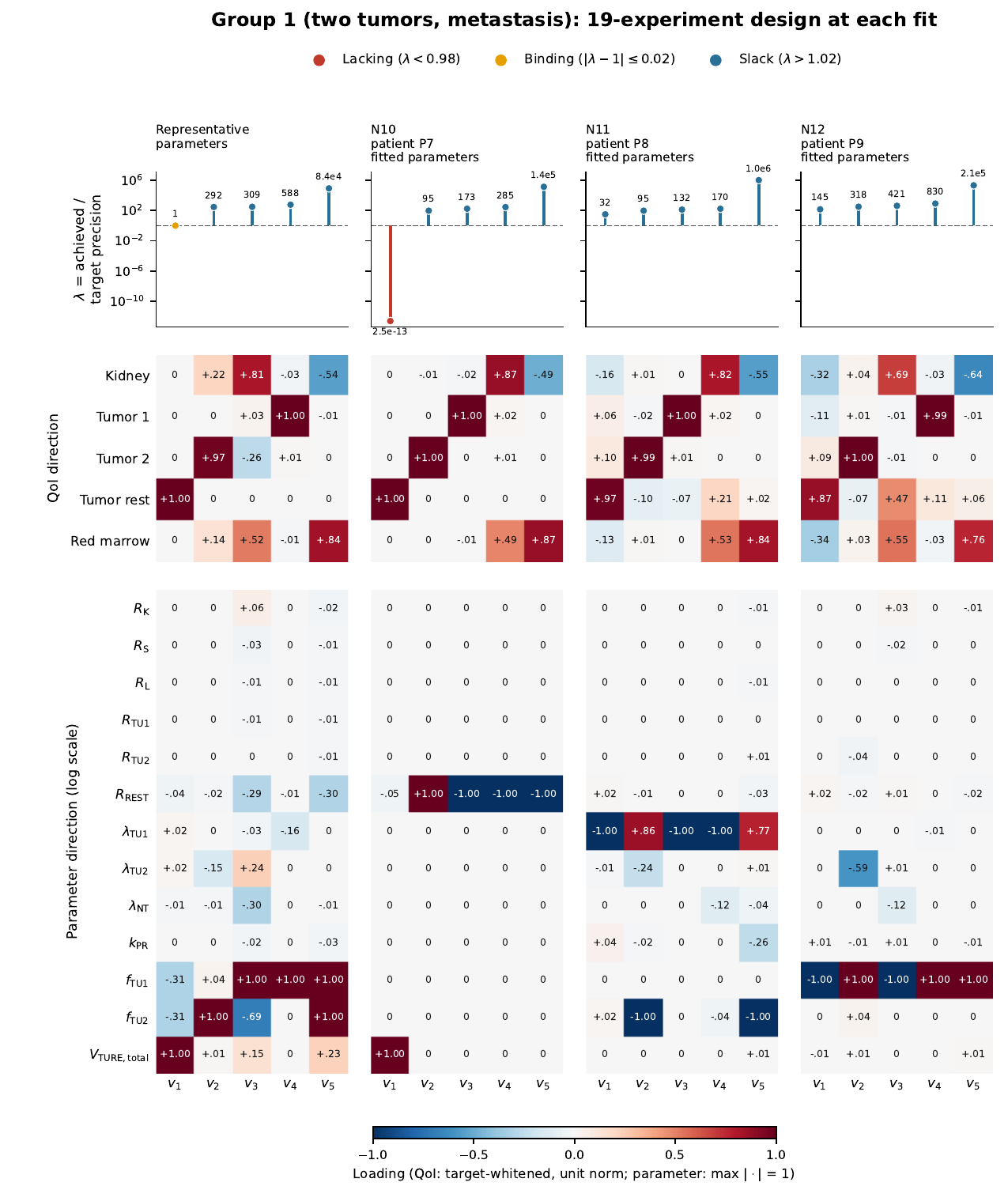}
\caption{Group~1: achieved QoI precision of the unreasonable design at the representative parameters and at the fitted parameters of N10, N11 and N12, drawn as in Figure~\ref{fig:directions-H}. N11 and N12 exceed target precision in every direction ($\lambda_{\min} = 32$ and $145$). N10 lacks precision along Tumor rest ($\lambda < 10^{-12}$): the data carry almost no information about metastasized cancer volume $V_{\mathrm{TURE,total}}$, so the fit drifts to its lower bound, a boundary of the model manifold, where no design chosen at the representative parameters can constrain that QoI. The zero fitted volume reflects the lack of information, not an absence of metastatic disease.}
\label{fig:supp-validation-group1}
\end{figure}

\begin{figure}[htbp]
\centering
\includegraphics[width=0.9\linewidth]{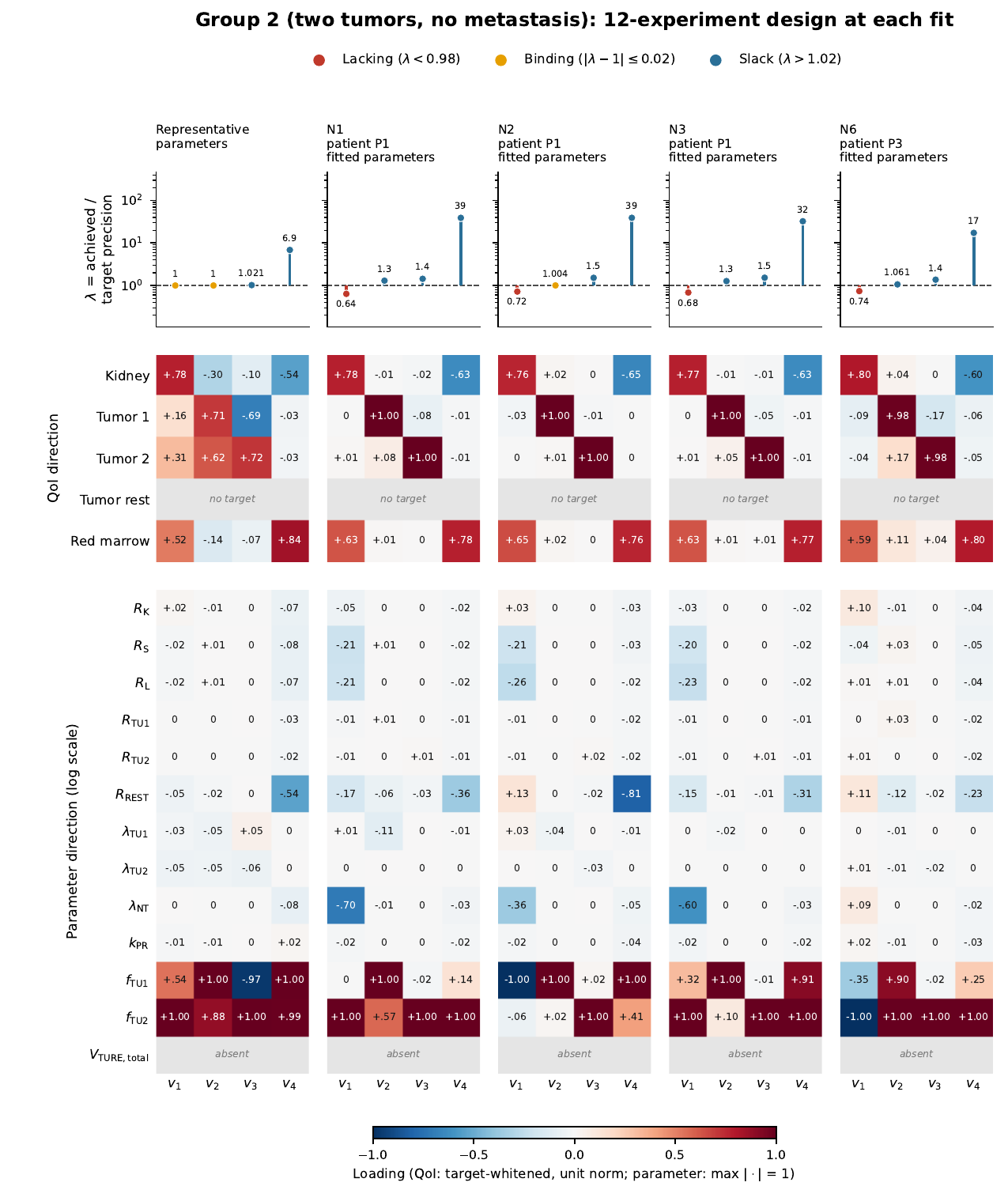}
\caption{Group~2: achieved QoI precision of the unreasonable design at the representative parameters and at the fitted parameters of N1, N2, N3 and N6, drawn as in Figure~\ref{fig:directions-H}. Every dataset slips modestly below target along a Kidney--Red marrow direction ($\lambda_{\min} = 0.64$--$0.74$, a QoI standard deviation 1.16--1.25 times the target); all other directions meet target precision.}
\label{fig:supp-validation-group2}
\end{figure}

\begin{figure}[htbp]
\centering
\includegraphics[width=0.9\linewidth]{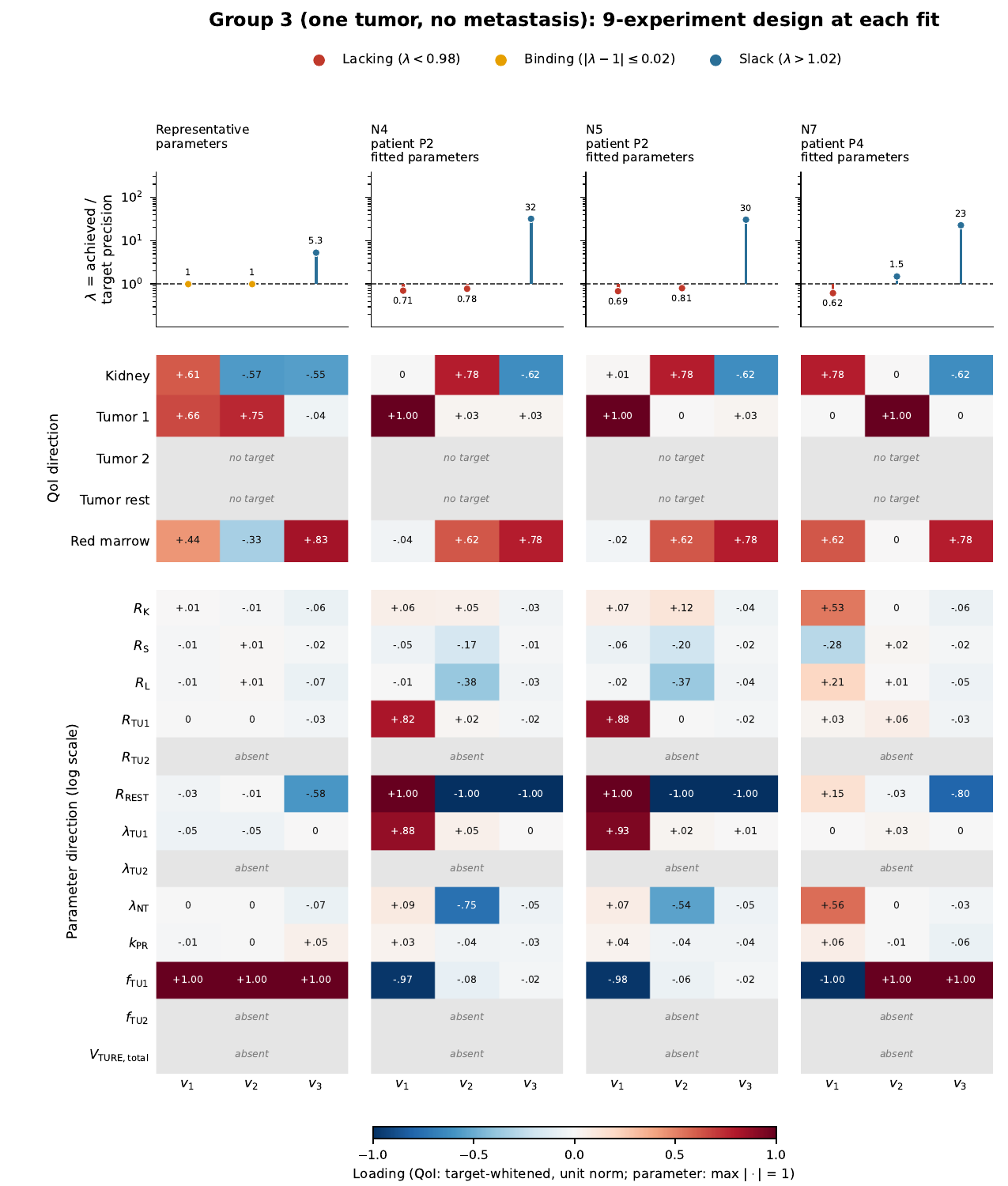}
\caption{Group~3: achieved QoI precision of the unreasonable design at the representative parameters and at the fitted parameters of N4, N5 and N7, drawn as in Figure~\ref{fig:directions-H}. Every dataset slips modestly below target along a Kidney--Red marrow direction, and N4 and N5 also along Tumor~1 ($\lambda_{\min} = 0.62$--$0.71$); the remaining directions meet target precision.}
\label{fig:supp-validation-group3}
\end{figure}

\begin{figure}[htbp]
\centering
\includegraphics[width=0.9\linewidth]{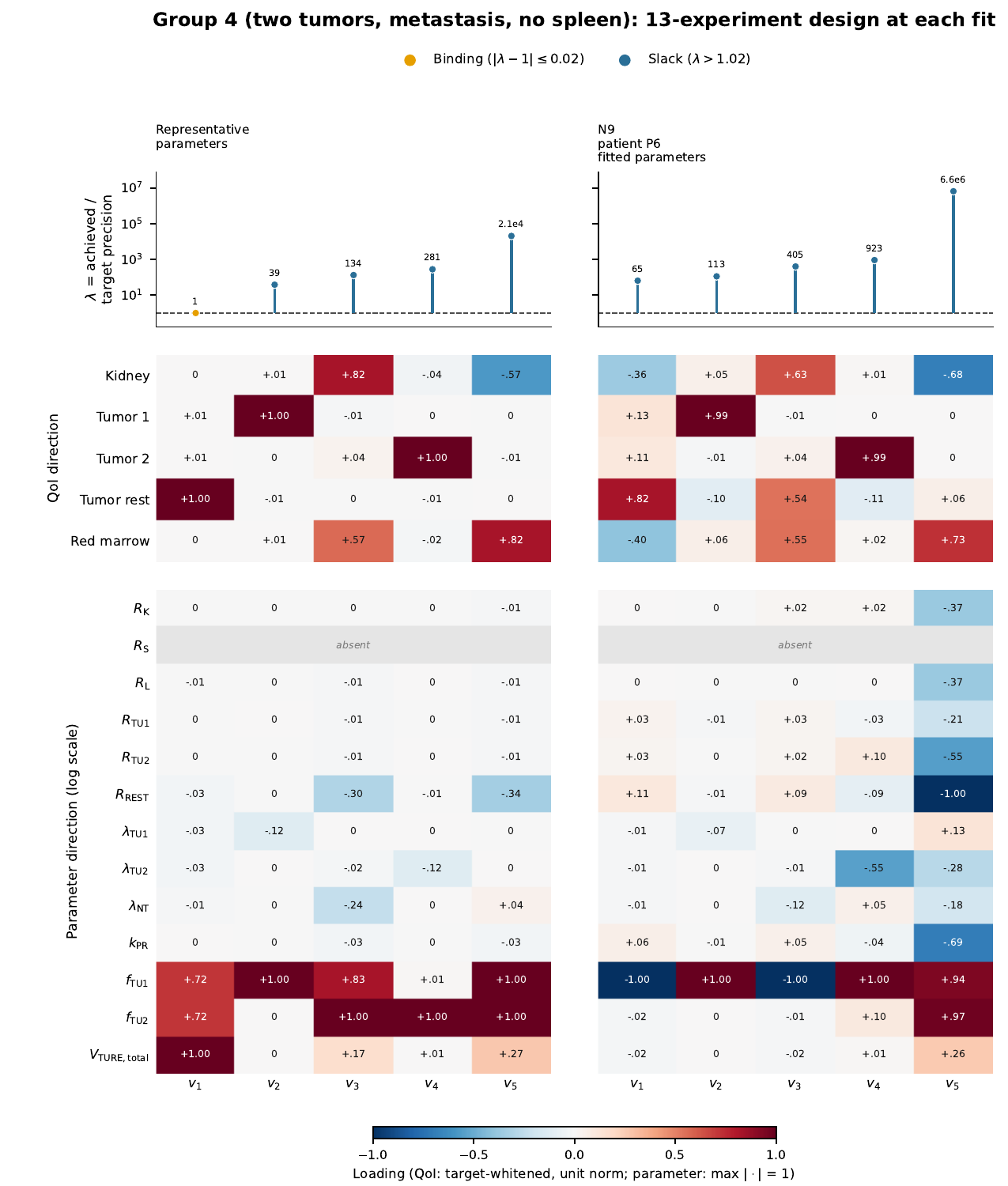}
\caption{Group~4: achieved QoI precision of the unreasonable design at the representative parameters and at the fitted parameters of N9, drawn as in Figure~\ref{fig:directions-H}. N9 exceeds target precision in every direction ($\lambda_{\min} = 65$).}
\label{fig:supp-validation-group4}
\end{figure}

Figures~\ref{fig:supp-validation-group1}--\ref{fig:supp-validation-group4} evaluate each group's unreasonable information-matching design at each dataset's fitted parameters, alongside the group's representative parameters at which the design was computed.

\FloatBarrier

\subsection{Parameter wandering}
\label{sec:supp-wandering}
\begin{figure}[htbp]
\centering
\includegraphics[width=\linewidth]{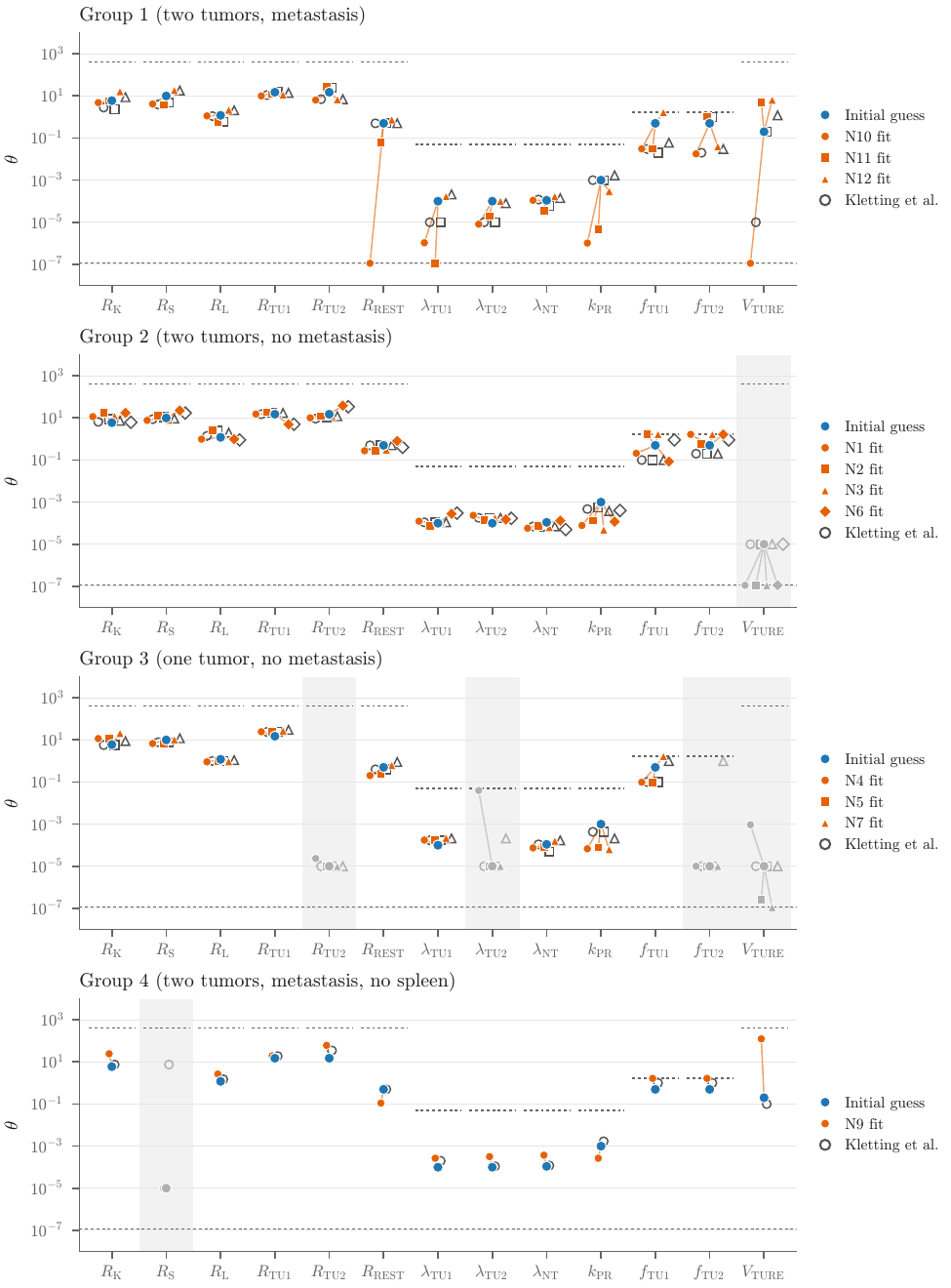}
\caption{Parameter wandering for the fits with the unreasonable design. For each group, blue points are the initial guess (the group's representative parameters, shared by all of its datasets), orange points are each dataset's fitted values, joined to the initial guess, and hollow points are Kletting et al.'s published values for the same dataset (same marker shape, offset slightly right). Dashed lines mark the fitting bounds; the lower bound ($\approx 10^{-7}$) effectively switches a component off. Gray columns are parameters for compartments absent from the group, which the data cannot inform. Parameters are the receptor densities $R$, release rates $\lambda$, serum-protein binding rate $k_{\mathrm{PR}}$, tumor blood perfusions $f$ and metastasized cancer volume $V_{\mathrm{TURE}} = V_{\mathrm{TURE,total}}$. In groups 2 and 3 the live parameters stay close to their initial guesses and to Kletting et al.'s values, with $k_{\mathrm{PR}}$ moving furthest (about one decade). Group 1 wanders most: N10's fit drives rest-of-body receptor density and $V_{\mathrm{TURE,total}}$ to the lower bound (Kletting et al.\ likewise report essentially no metastasized volume for N10), and N11's tumor 1 release rate reaches the lower bound. N9's $V_{\mathrm{TURE,total}}$ rises by almost three decades, about $10^3$ times Kletting et al.'s value.}
\label{fig:supp-parameter-wandering}
\end{figure}

Figure~\ref{fig:supp-parameter-wandering} compares each dataset's fitted parameters with its initial guess and with the per-patient values reported by Kletting et al.

\subsection{Fits with the unreasonable design}
\label{sec:supp-unreasonable-fits}
\begin{figure}[htbp]
\centering
\begin{subfigure}[t]{0.49\textwidth}
\centering
\includegraphics[width=\linewidth]{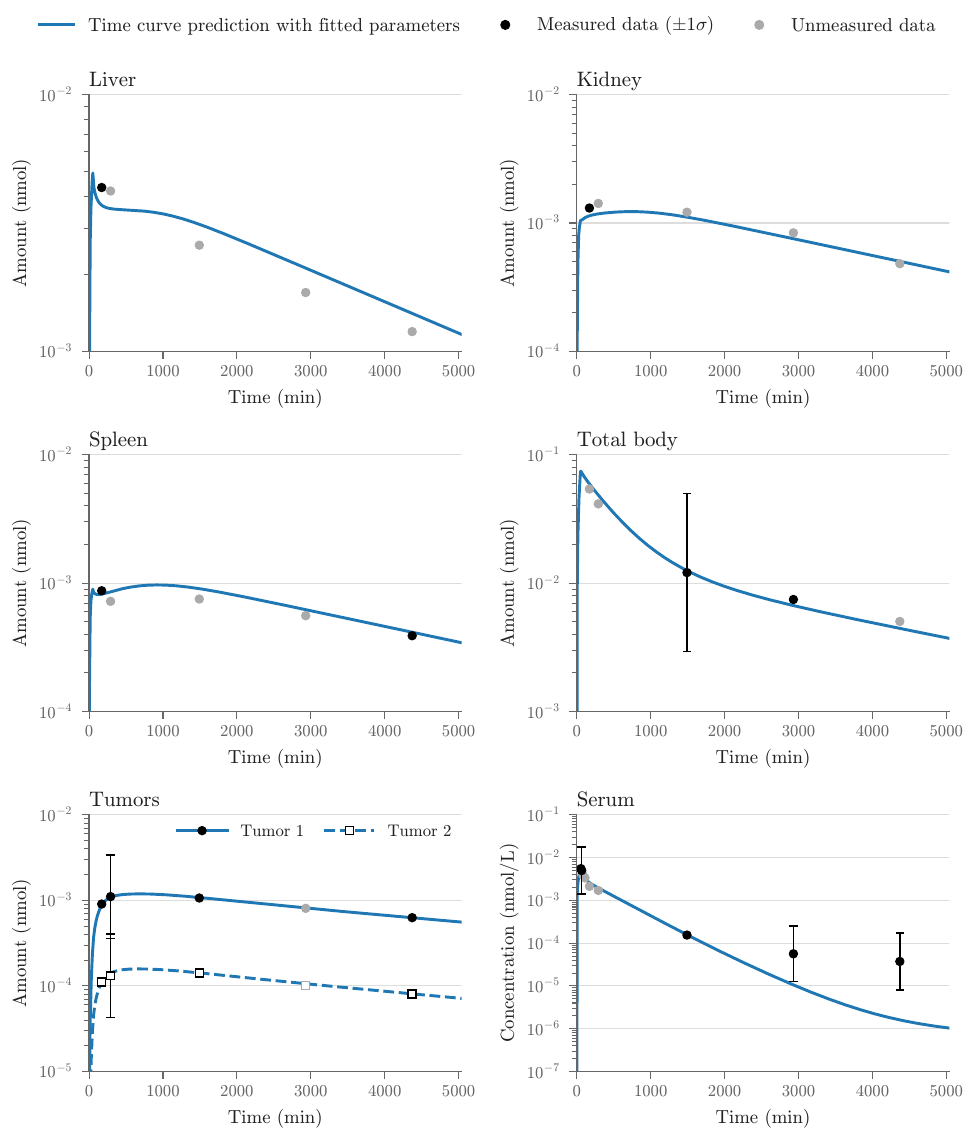}
\caption{N10 (Group~1)}
\label{fig:supp-unreasonable-fit-N10}
\end{subfigure}
\hfill
\begin{subfigure}[t]{0.49\textwidth}
\centering
\includegraphics[width=\linewidth]{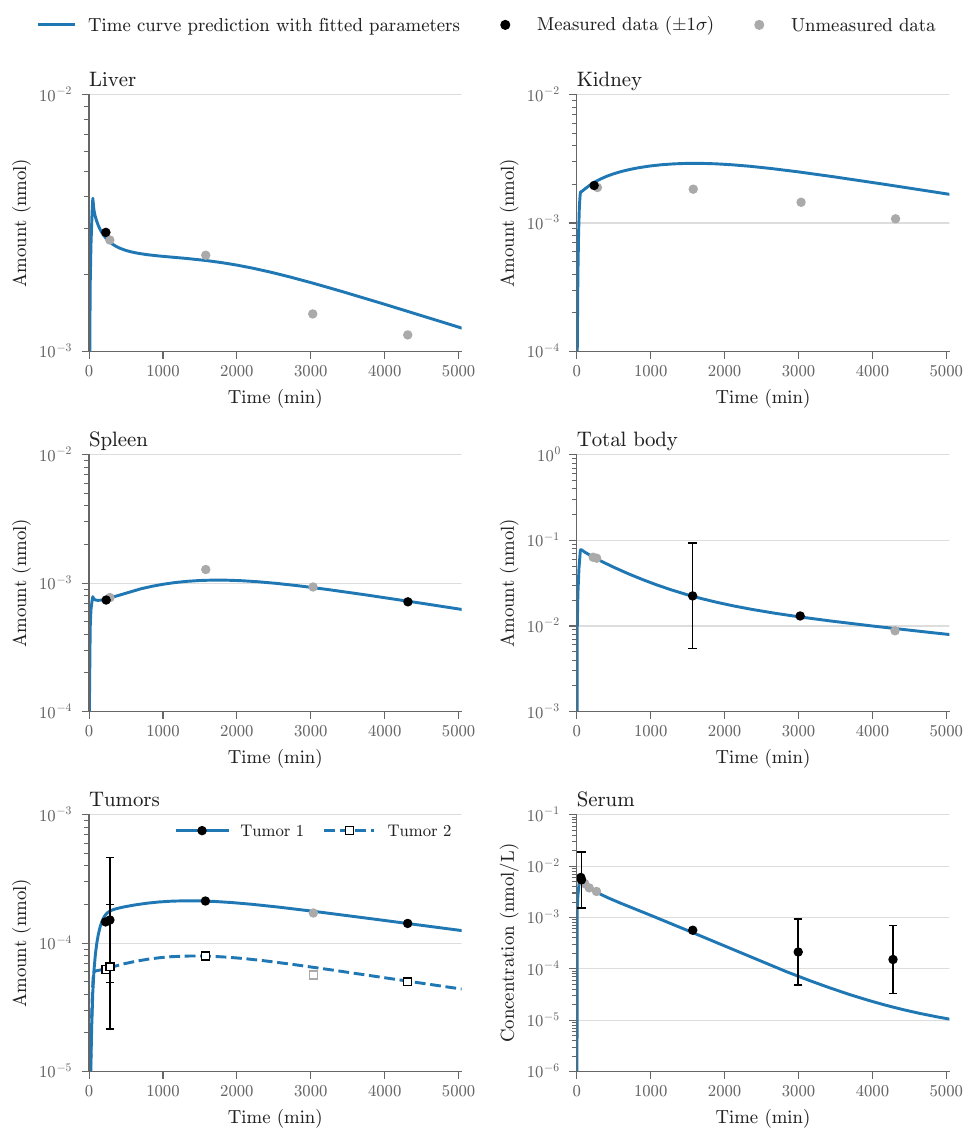}
\caption{N11 (Group~1)}
\label{fig:supp-unreasonable-fit-N11}
\end{subfigure}

\medskip
\begin{subfigure}[t]{0.49\textwidth}
\centering
\includegraphics[width=\linewidth]{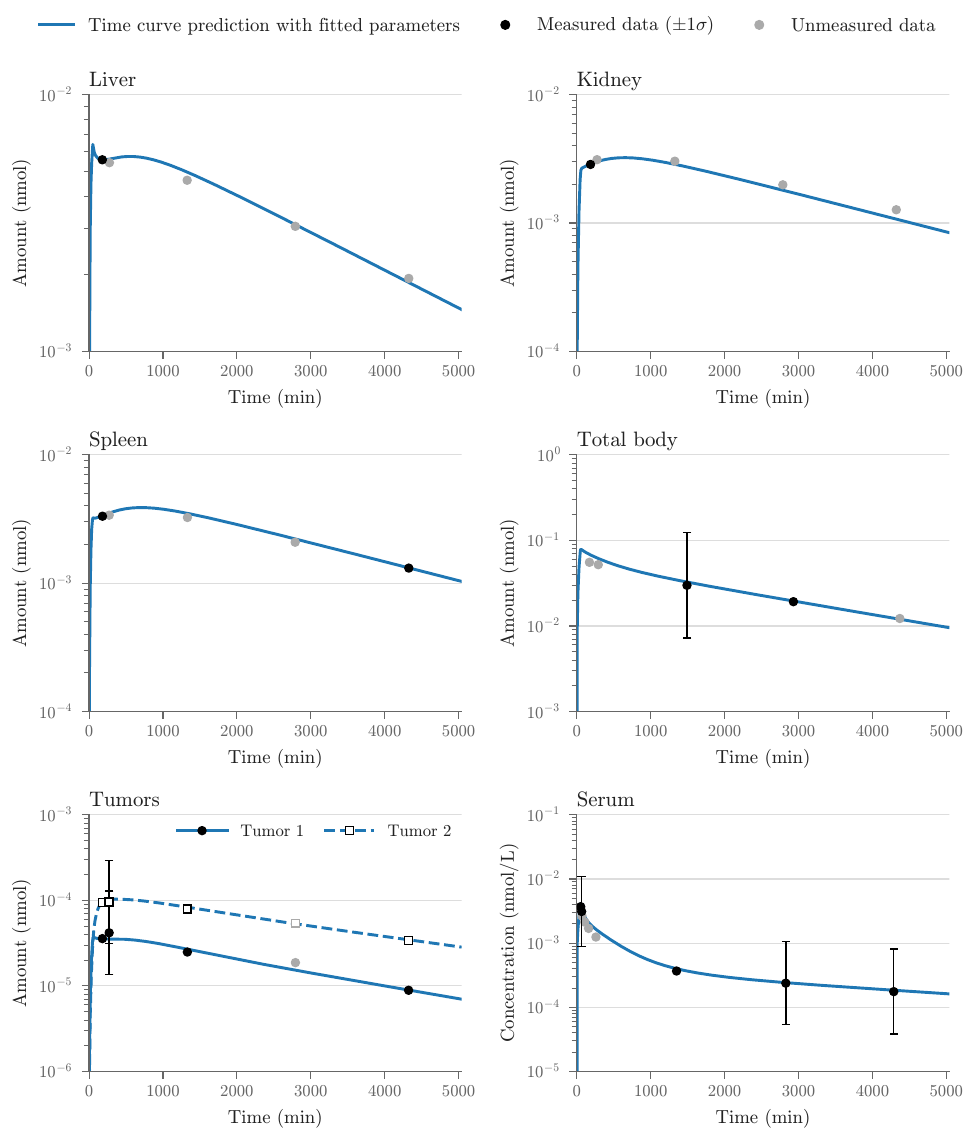}
\caption{N12 (Group~1)}
\label{fig:supp-unreasonable-fit-N12}
\end{subfigure}
\hfill
\begin{subfigure}[t]{0.49\textwidth}
\centering
\includegraphics[width=\linewidth]{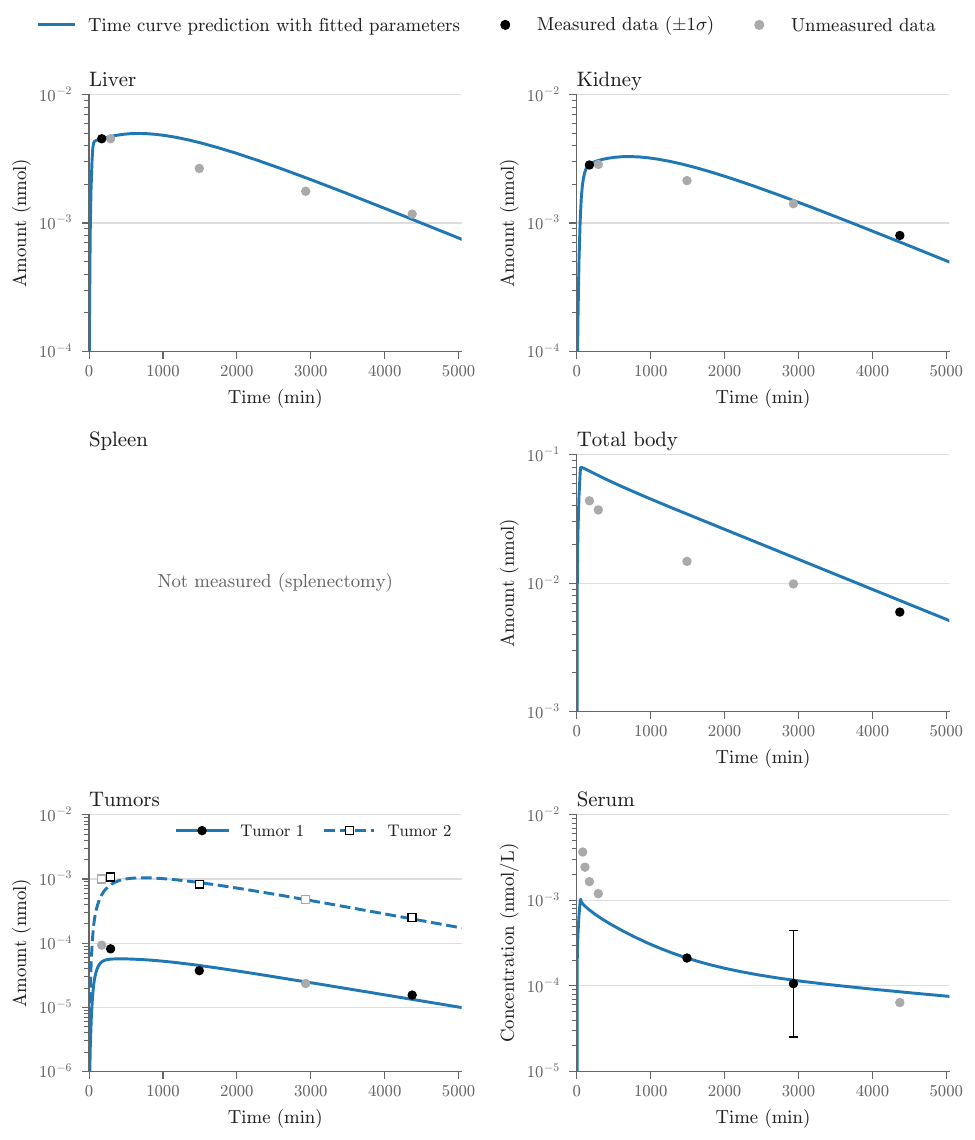}
\caption{N9 (Group~4)}
\label{fig:supp-unreasonable-fit-N9}
\end{subfigure}
\caption{Model fits using the measurements selected by the unreasonable information-matching design, for the Group~1 datasets (a--c; two tumors and metastasis) and the Group~4 dataset (d; two tumors, metastasis, and no spleen). Black points are selected measurements, with error bars of $\pm 1\sigma$ at the design's required precision, $\sigma = 1/\sqrt{w}$ in log space. Gray points are measurements the design did not select.}
\label{fig:supp-unreasonable-fit-groups14}
\end{figure}

\begin{figure}[htbp]
\centering
\begin{subfigure}[t]{0.49\textwidth}
\centering
\includegraphics[width=\linewidth]{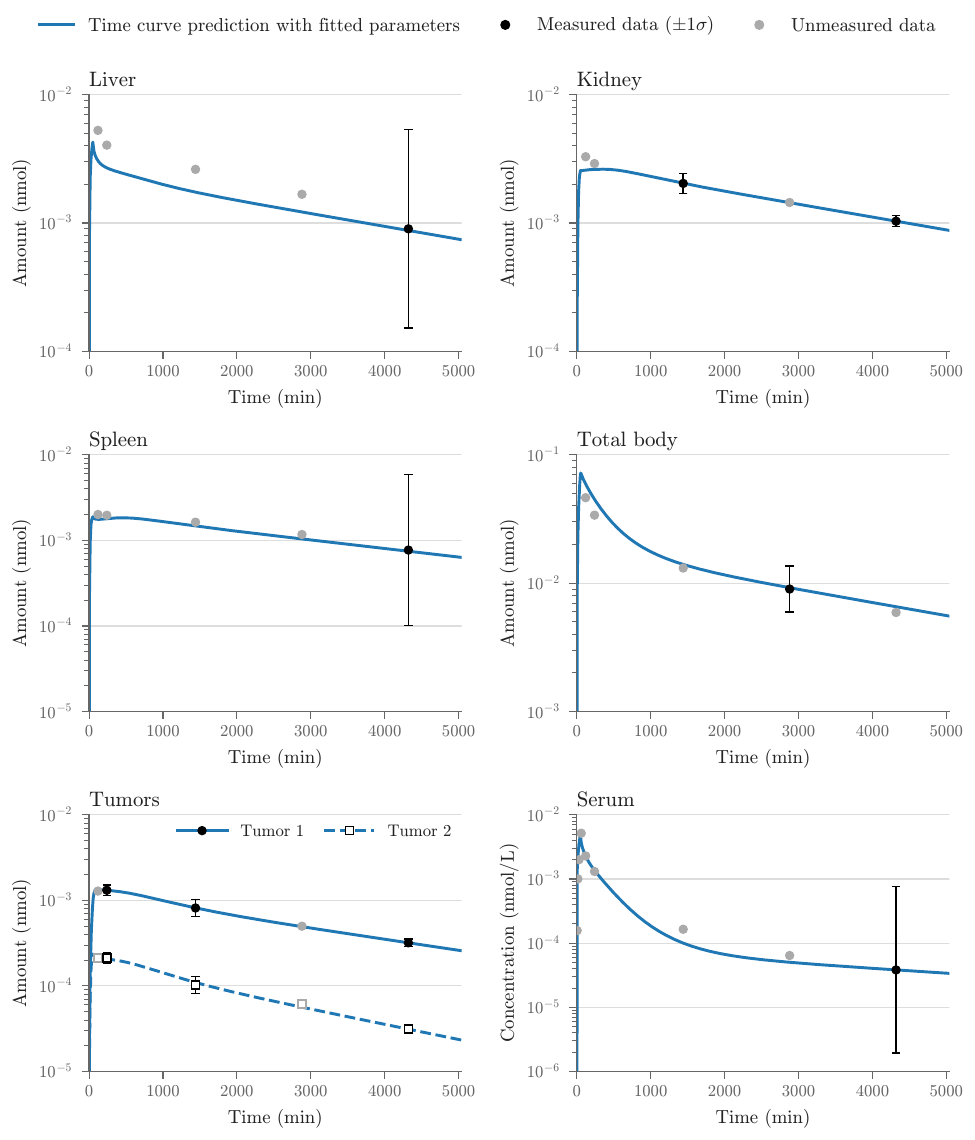}
\caption{N1 (Group~2)}
\label{fig:supp-unreasonable-fit-N1}
\end{subfigure}
\hfill
\begin{subfigure}[t]{0.49\textwidth}
\centering
\includegraphics[width=\linewidth]{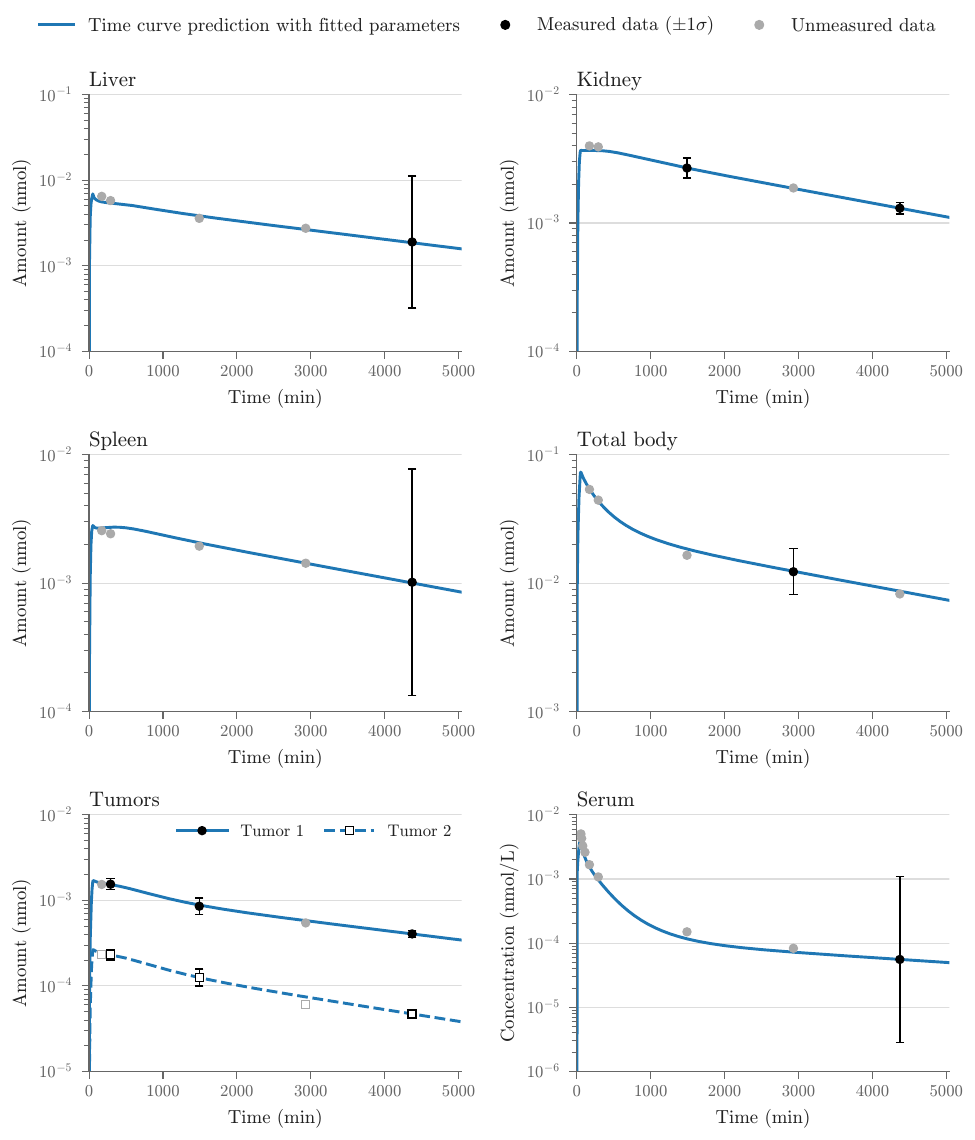}
\caption{N2 (Group~2)}
\label{fig:supp-unreasonable-fit-N2}
\end{subfigure}

\medskip
\begin{subfigure}[t]{0.49\textwidth}
\centering
\includegraphics[width=\linewidth]{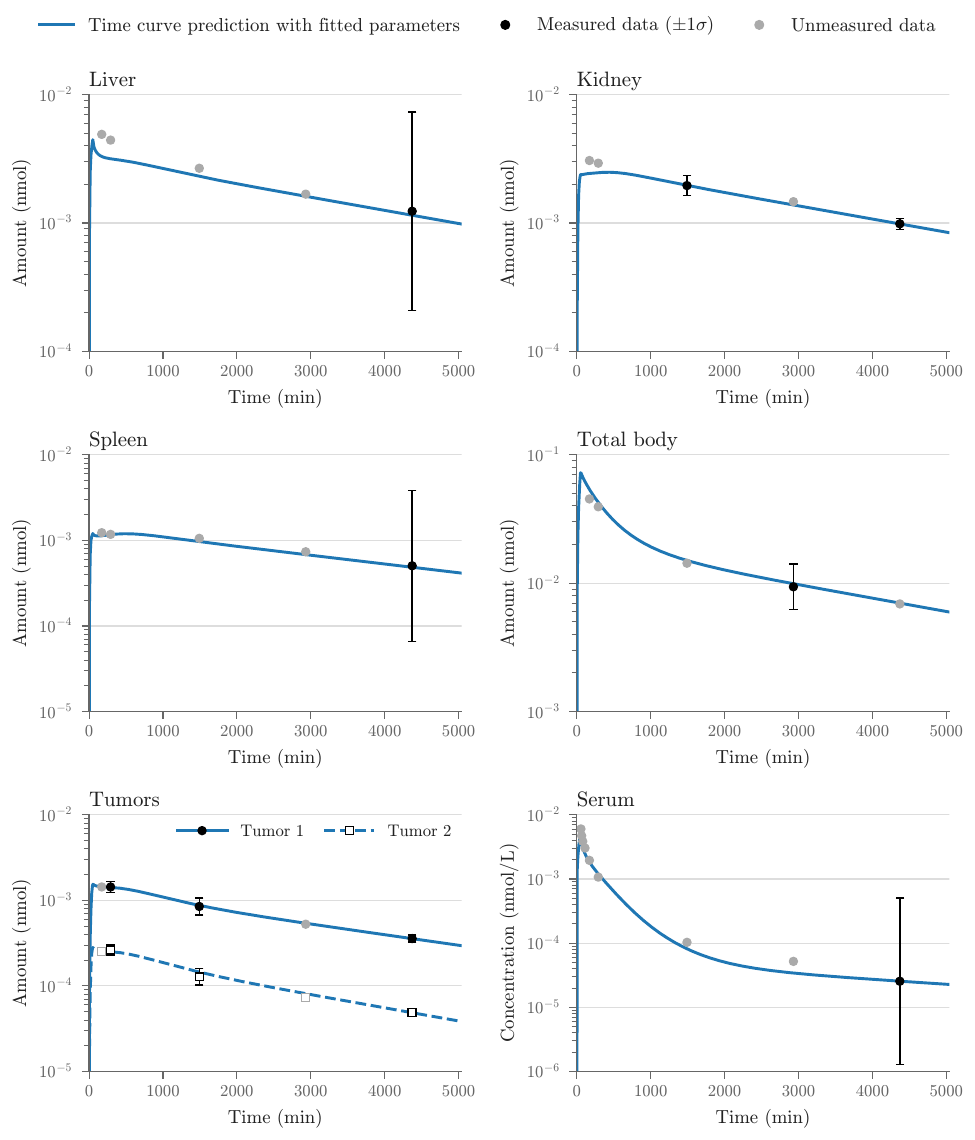}
\caption{N3 (Group~2)}
\label{fig:supp-unreasonable-fit-N3}
\end{subfigure}
\hfill
\begin{subfigure}[t]{0.49\textwidth}
\centering
\includegraphics[width=\linewidth]{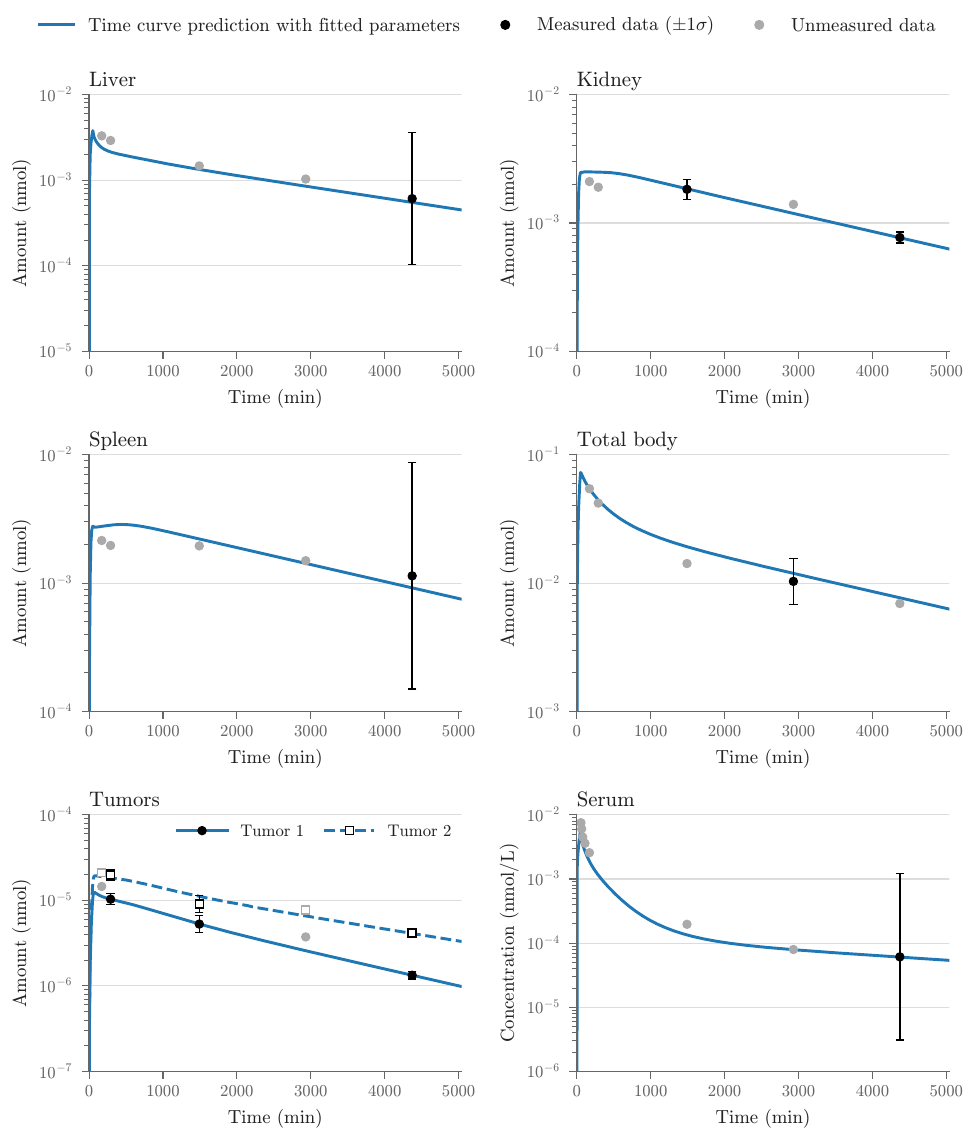}
\caption{N6 (Group~2)}
\label{fig:supp-unreasonable-fit-N6}
\end{subfigure}
\caption{Model fits using the measurements selected by the unreasonable information-matching design, for the Group~2 datasets (two tumors, no metastasis). Black points are selected measurements, with error bars of $\pm 1\sigma$ at the design's required precision, $\sigma = 1/\sqrt{w}$ in log space. Gray points are measurements the design did not select.}
\label{fig:supp-unreasonable-fit-group2}
\end{figure}

\begin{figure}[htbp]
\centering
\begin{subfigure}[t]{0.49\textwidth}
\centering
\includegraphics[width=\linewidth]{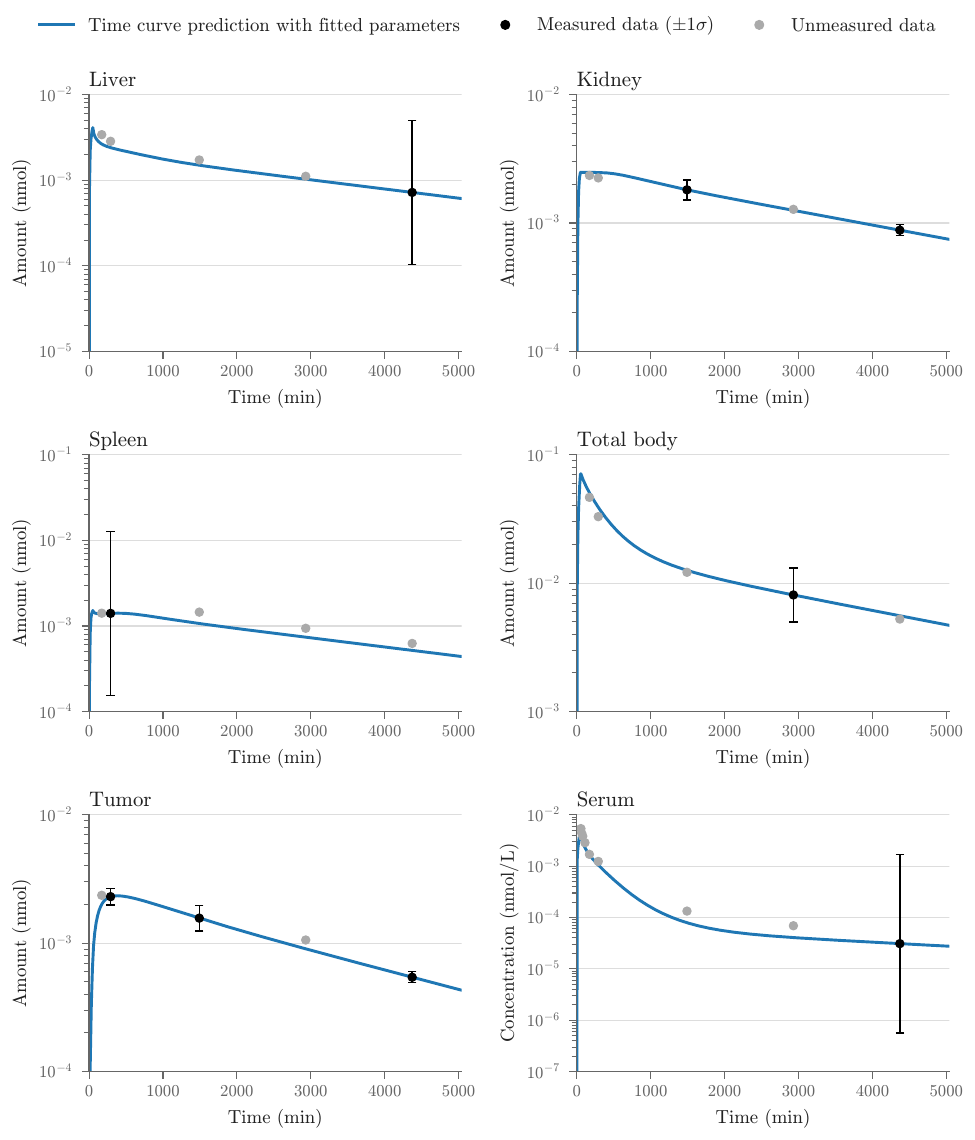}
\caption{N4 (Group~3)}
\label{fig:supp-unreasonable-fit-N4}
\end{subfigure}
\hfill
\begin{subfigure}[t]{0.49\textwidth}
\centering
\includegraphics[width=\linewidth]{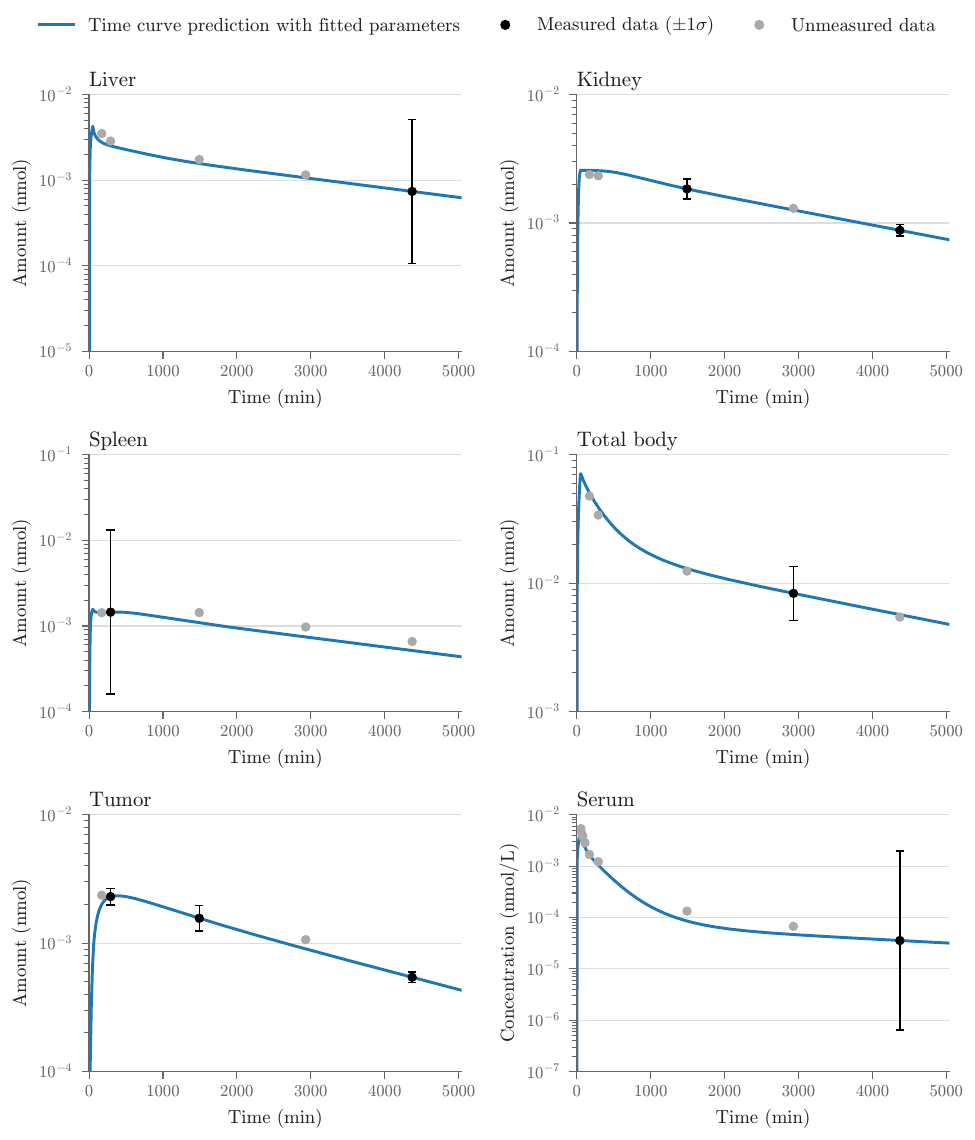}
\caption{N5 (Group~3)}
\label{fig:supp-unreasonable-fit-N5}
\end{subfigure}

\medskip
\begin{subfigure}[t]{0.49\textwidth}
\centering
\includegraphics[width=\linewidth]{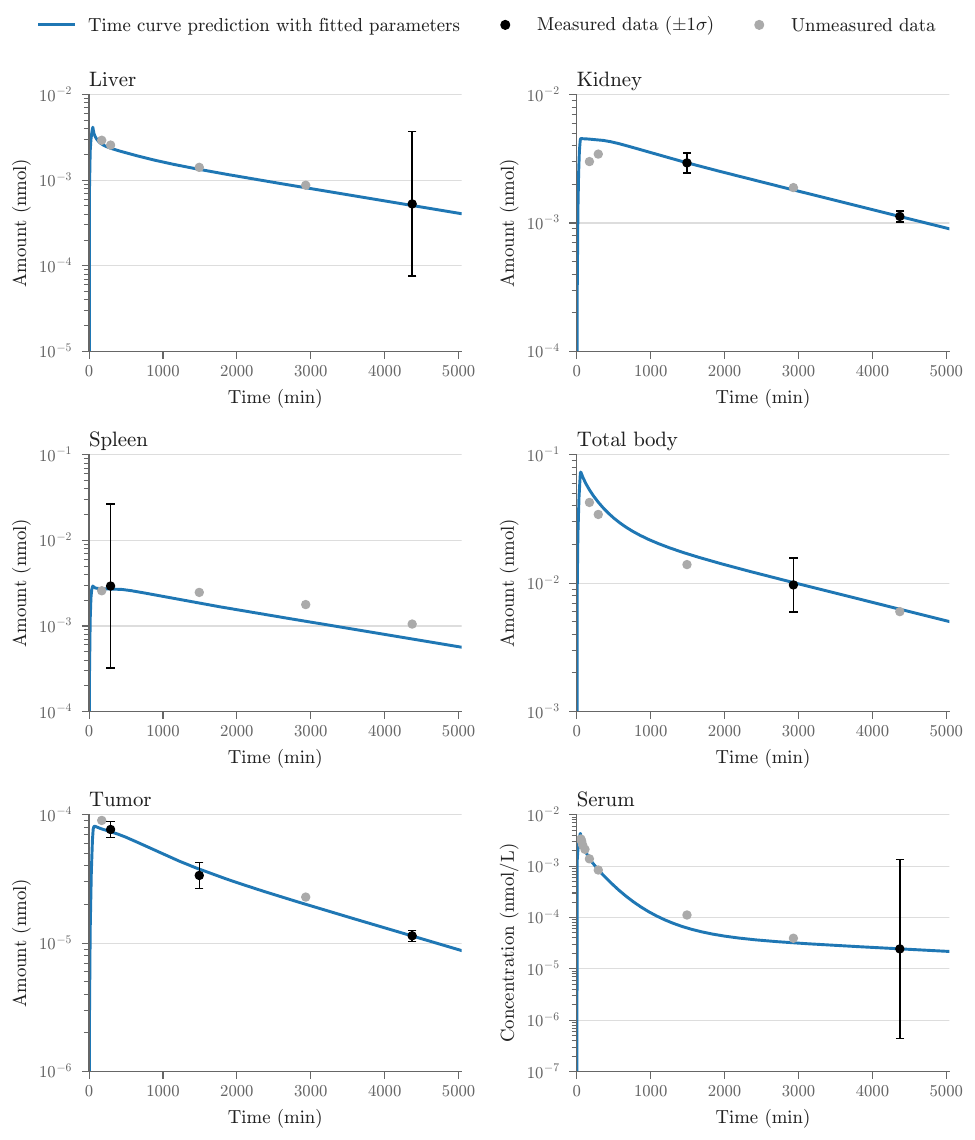}
\caption{N7 (Group~3)}
\label{fig:supp-unreasonable-fit-N7}
\end{subfigure}
\caption{Model fits using the measurements selected by the unreasonable information-matching design, for the Group~3 datasets (one tumor, no metastasis). Black points are selected measurements, with error bars of $\pm 1\sigma$ at the design's required precision, $\sigma = 1/\sqrt{w}$ in log space. Gray points are measurements the design did not select.}
\label{fig:supp-unreasonable-fit-group3}
\end{figure}

Figures~\ref{fig:supp-unreasonable-fit-groups14}--\ref{fig:supp-unreasonable-fit-group3} show model fits for each of the 11 datasets using the measurements selected by the unreasonable information-matching design.

\FloatBarrier

\section{Numerical and fitting details}
\label{sec:supp-numerics}
\textit{Parameterization and sensitivities.} All 13 fitted parameters are estimated in log space.
Predictions and their Jacobians with respect to the log parameters are computed by automatic differentiation in JAX~\cite{bradbury2018jax}; the ODEs are integrated with CVODE from SUNDIALS~\cite{hindmarsh2005sundials}.
The 51-minute infusion is modeled as a smoothed rather than abrupt cutoff so that the predictions are differentiable in time.

\textit{Information-matching solves.} The optimization is solved as a semidefinite program in CVXPY~\cite{diamond2016cvxpy, agrawal2018rewriting} with the Clarabel interior-point solver~\cite{goulart2024clarabel}, falling back to MOSEK~\cite{mosek} if Clarabel reports a numerical error.
Before solving, every candidate FIM and $\mathcal{J}$ are divided by the largest Frobenius norm among them, to keep the problem well scaled; reported weights are on the original scale.
On the Kletting schedule the objective is the $\ell_1$ norm of $w$.
Because an interior-point solver never returns exact zeros, the active set is chosen after solving by adding experiments in decreasing order of weight until the selected subset satisfies $\lambda_{\min}(\mathcal{I} - \mathcal{J}) > -10^{-5}$, so every reported design is verified to dominate $\mathcal{J}$.
On the dense schedule, where neighboring candidates are nearly collinear and the $\ell_1$ optimum is highly degenerate, we use iteratively reweighted $\ell_1$ minimization (up to 14 rounds, each reweighting by $1/(w_m + \delta)$ with $\delta$ set relative to the largest current weight) and repeat the solve with four small tie-breaking perturbations (fractions 0.01, 0.1, 0.3 and 0.6), keeping the sparsest dominating design.

\textit{FIM-based comparison designs.} Greedy A-, D- and E-optimal selection scores candidates first by the rank of the resulting FIM and then by its log pseudo-determinant until the FIM is full rank on the live parameters, and by the criterion itself afterwards.
Weight allocations over a fixed or full candidate set are solved with Clarabel, MOSEK, and SCS~\cite{odonoghue2016conic} in turn, keeping whichever solution scores best on the criterion; when no solver improves on the equal split, the equal split is kept.

\textit{Achieved precision.} $W$ and its generalized eigenpairs are computed without forming or inverting the design FIM, using the generalized singular value decomposition in QR form~\cite{vanloan1976generalizing, paige1981towards}.
With $A = \mathrm{diag}(\sqrt{w})\,G$ the whitened data Jacobian, where the rows of $G$ are the gradients $\mathbf{a}_m^\top$ of the design's experiments, so that $\mathcal{I} = A^\top A$, and $A = QR$ its QR factorization, the singular value decomposition $\Sigma^{-1/2} J_{\mathbf{g}} R^{-1} = U \,\mathrm{diag}(s)\, V^\top$ (formed by a triangular solve) gives $\lambda_j = 1/s_j^2$, target-whitened QoI directions $u_j$, and parameter directions $R^{-1} V_j$.
Only the condition number of $A$ enters, rather than that of $\mathcal{I} = A^\top A$, its square~\cite{golub1965numerical}; a parameter direction the data do not inform yields $\lambda \approx 0$ without regularization.
As checks, the closed form $W = (J_{\mathbf{g}} \mathcal{I}^{-1} J_{\mathbf{g}}^\top)^{-1}$ agrees to a relative $10^{-11}$ or better in $\lambda$ for every design shown except where $\mathcal{I}$ is numerically singular, and the maximum-trace semidefinite program agrees to solver tolerance (three significant figures).

\textit{Fitting.} Fits use bounded trust-region reflective least squares (SciPy's \texttt{trf} method~\cite{virtanen2020scipy}), started from the representative parameters of the dataset's group.
Bounds in log space are $[-16, 6]$ for receptor densities and the tumor-rest volume, $[-16, -3]$ for release and protein-binding rates (so at most $0.05$ per minute, comparable to the model's fixed dissociation rate), and $[-16, 0.5]$ for tumor blood perfusions.
The lower bound of $-16$ (about $10^{-7}$) effectively switches a component off.
Each dataset is fit to the measurements selected by its group's design, weighted by the design weights.

\end{document}